\documentclass[a4paper,
 superscriptaddress,
 amsmath,amssymb,
 twocolumn,
 aps,
 prx,
 longbibliography,
 floatfix,
 notitlepage,
 showpacs,
 noeprint,
]{revtex4-2}

\usepackage{braket}
\usepackage[colorlinks=true,citecolor=blue]{hyperref}
\usepackage[normalem]{ulem}
\usepackage[english]{babel}
\usepackage{amsmath,amssymb,bm}
\usepackage{xcolor,graphicx}
\usepackage{overpic}
\newcommand{\panellabel}[1]{\makebox[0pt][r]{\fontfamily{phv}\fontsize{12.2bp}{14bp}\selectfont #1}}%
\usepackage{graphicx}

\begin{document}
\title{Heat and work in cavity optomechanics}

\author{Davide Stirpe}
\affiliation{Department of Science and Industry Systems, University of South-Eastern Norway, PO Box 235, Kongsberg, Norway}
\author{Francesco Massel}
\affiliation{Department of Science and Industry Systems, University of South-Eastern Norway, PO Box 235, Kongsberg, Norway}
\affiliation{Department of Physics, University of Oslo, Oslo N-0316, Norway}
\email{francesco.massel@usn.no}

\begin{abstract}
  Sideband cooling is usually described by treating the driven cavity as an
  effective cold bath for a mechanical resonator, 
  a description that does not specify which thermodynamic resources 
  allow the cavity to maintain the
  resonator below the temperature of its surroundings.
  In this article, we introduce a
  spectral framework for systems weakly coupled to stationary Gaussian baths, 
  which uses the
  Kubo--Martin--Schwinger condition to define an equilibrium reference and
  determines, from the bath spectra alone,
  how much of the exchanged energy is carried as heat and how much is available as
  work. Applied to sideband cooling in optomechanics, 
  it shows that the cavity acts as the working medium of a refrigerator, pumping heat
  from the mechanical mode to the warmer electromagnetic background. 
  The heat and work currents determine the refrigerator's coefficient of performance
  and entropy production. For a coherent drive, the net power drawn from the
  tone supplies work. For thermal noise filtered around the red sideband, the
  temperature difference between the noise source and the electromagnetic
  background sets the fraction of the drive power available as work.
  This explains how microwave noise from a source much hotter than the
  mechanical resonator can sustain refrigeration ("cooling by heating"), as recently observed experimentally.
\end{abstract}

\maketitle

\section{Introduction
  \label{sec:intro}}

Classical thermodynamics describes how macroscopic and mesoscopic systems exchange
energy with their surroundings~\cite{callen_thermodynamics_2006}. However, extending its
concepts to the micro- and nanoscale requires a consistent treatment of quantum
effects~\cite{batalhao2019characterizing}, and has motivated the development of
quantum
thermodynamics~\cite{binder2018thermodynamics,dhar2008heat,yangPhononHeatTransport2020,skrzypczyk2014work,ahmadi2023contribution,talkner2020colloquium,peliti2021stochastic,vinjanampathy2016quantum,giazotto2006opportunities,millen2016perspective,strasberg2022quantum,deffnerQuantumThermodynamicsIntroduction2019}.
One of its central questions, the separation between heat and work, remains
delicate and often
ambiguous~\cite{binder2018thermodynamics,skrzypczyk2014work,talkner2020colloquium}.

In standard quantum thermodynamics approaches, 
work is typically associated with an explicit time 
dependence of the system Hamiltonian through externally 
controlled semiclassical parameters~\cite{strasberg2022quantum,deffnerQuantumThermodynamicsIntroduction2019}. 
However, in master-equation treatments, phenomenological approximations may 
lead to apparent inconsistencies, such as heat currents flowing against 
temperature gradients, which can signal the presence of hidden work required 
to sustain the nonequilibrium process~\cite{de2018reconciliation,vaaranta_heat_2026}. 
Likewise, engineered reservoirs used to manipulate the dynamics of 
quantum thermal machines may themselves carry a nonthermal energetic 
cost that must be included for a consistent thermodynamic 
description~\cite{weber_thermodynamic_2023}. More generally, 
when an external resource keeps a system away from equilibrium, 
reduced descriptions can fail to identify the full energetic cost of 
the process \cite{barra2015thermodynamic}. Heat and work should therefore be identified directly from 
the statistical properties of the physical processes mediating the energy exchange.
\begin{figure}[h!]
    \includegraphics[width = 0.7\columnwidth]{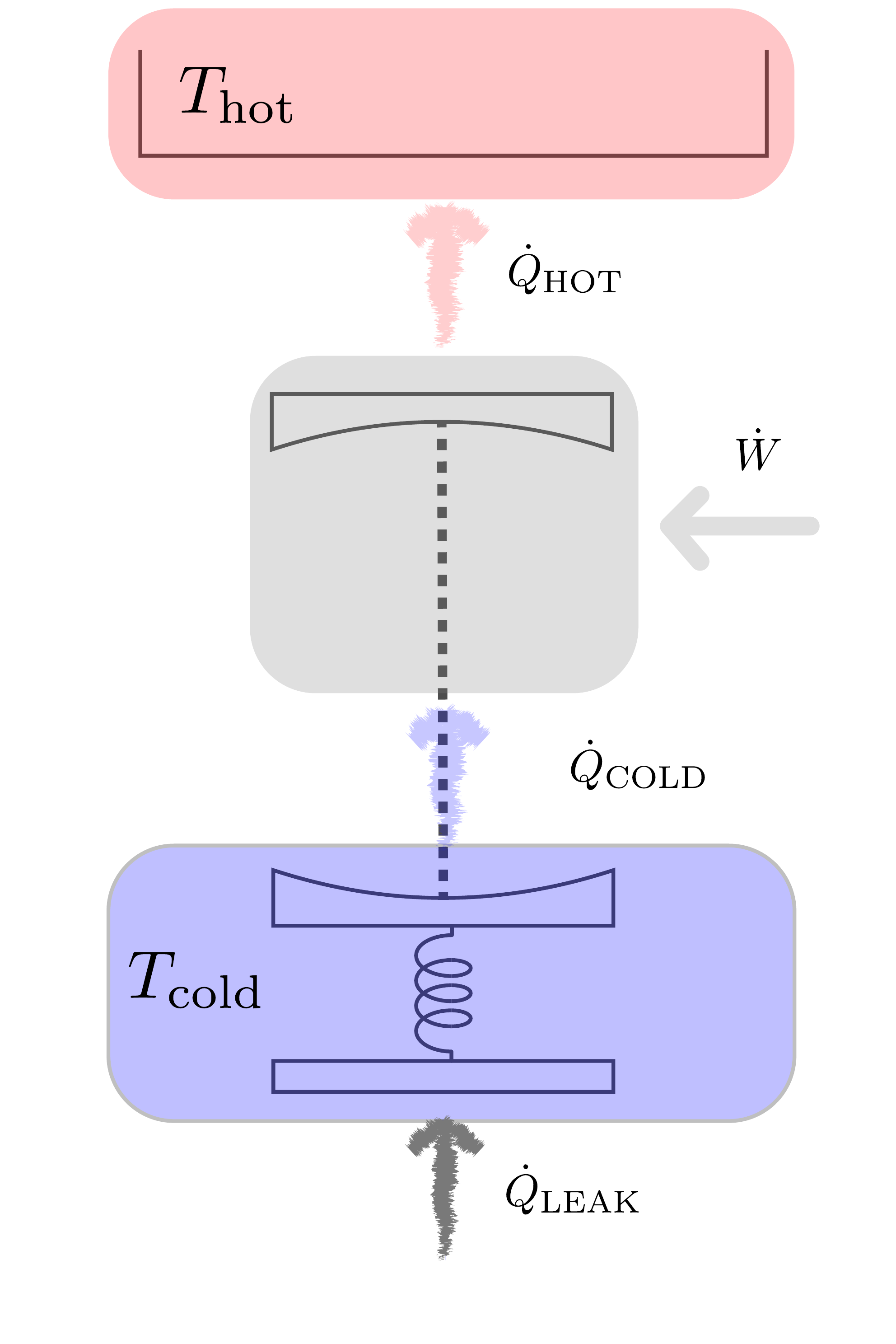}
    \caption{Optomechanical sideband cooling as refrigeration. The cavity extracts heat at a rate $\dot Q_\mathrm{COLD}$ from the mechanical resonator at $T_\mathrm{cold}$. For the coherent drive shown, pump depletion supplies work at a rate $\dot W$, and the cavity rejects heat to the electromagnetic background at $T_\mathrm{hot}$ at a rate  $\dot Q_\mathrm{HOT}=\dot Q_\mathrm{COLD}+\dot W$. In a microwave optomechanical setup, $T_\mathrm{hot}$ can be the base temperature of the dilution refrigerator. The environment also supplies heat to the mechanics through its intrinsic bath. In steady state, this heat leak balances the heat extracted by the cavity, $\dot Q_\mathrm{LEAK}=\dot Q_\mathrm{COLD}$.}
    \label{fig:1}
\end{figure}
For instance, the coherent and fluctuating components of the field emitted by a coherently driven cavity have been
identified as work and heat, respectively~\cite{yuge2017radiation}.
In repeated-interaction models, a
stream of independently prepared systems can act as a work reservoir
when it transfers energy with negligible entropy change~\cite{strasberg2017quantum}.
These results suggest characterizing the drive through the energy and
entropy it exchanges with the system.

In this article, we suggest a spectral approach to the question
relying on the Kubo--Martin--Schwinger (KMS) 
condition \cite{haag1967equilibrium,breuer2002theory}, 
which
characterizes thermal equilibrium. 
Our approach is related to earlier work on frequency-dependent bath
temperatures~\cite{alicki2015nonequilibrium} and entropy currents in
nonthermal reservoirs~\cite{deghi2020entropy}. Here we decompose the bath
spectrum into an equilibrium reference satisfying the KMS condition at the
background temperature and a residual contribution describing the departure
from equilibrium.
The equilibrium contribution fixes the reference temperature, while the
residual identifies the nonthermal resource.
To quantify the portion of exchanged power available as work, 
we use the bath spectrum to assess the entropy current, 
which in turn determines the heat current at the specified reference temperature.
This approach applies in general to autonomous systems, in which the
stationary properties of nonequilibrium baths are carried by their measurable spectra.

Among open quantum platforms,
cavity optomechanical systems 
are well suited to test this approach.
In these devices, radiation pressure couples an optical cavity mode to a mechanical 
resonator~\cite{walls2008quantum,aspelmeyer2010quantum}, allowing cooling,
squeezing, amplification, and entanglement generation
\cite{teufel2011sideband,genes2008ground,pirkkalainen2015squeezing,massel2011microwave,wang2014nonlinear,ockeloen2018stabilized}.  
Here we focus on sideband cooling. In the usual weak-coupling description,
the driven cavity acts as an effective cold bath for the mechanical
mode~\cite{marquardt2007quantum,aspelmeyerCavityOptomechanics2014,bowen2015quantum},
with the drive controlling the heat flow to this bath as a valve~\cite{monsel2021heatvalve}.
This picture does not identify the thermodynamic resources that keep the mechanical resonator colder than its surroundings.
The question is sharper when the drive is itself thermal noise.
Following the proposal by Mari and Eisert~\cite{mari2012cooling}, Wang et al.
cooled a mechanical resonator by injecting microwave noise around the red
mechanical sideband of a cavity~\cite{wang2024ground}. This raises the question of how a noise source
much hotter than the resonator can sustain refrigeration.

Here we show that, under both coherent and filtered thermal driving, the
cavity acts as the working medium of a refrigerator, drawing on the free
energy of the drive to pump heat from the cooled mechanical mode to the
warmer electromagnetic background (Fig.~\ref{fig:1}).
As in an ordinary refrigerator, the same environment (e.g., the base stage
of the dilution refrigerator in the microwave experiment of
Ref.~\cite{wang2024ground}) can supply the heat that leaks into the cooled
system and receive the heat it rejects.
In steady state, the heat entering the mechanical mode from its intrinsic
bath balances the heat extracted by the cavity.
From the drive energy balance and sideband scattering, we determine both
the heat extracted from the mechanics and the power drawn from the drive.

More specifically, we consider three driving configurations.
First, a coherent red-sideband drive supplies the work required for
refrigeration through pump depletion. Second, for thermal noise filtered
around the red sideband, we show that the depleted radiation carries entropy.
The temperature difference between the noise source and the optical background
then sets the fraction of the depleted power available as work.
The third configuration uses an unfiltered thermal drive that satisfies the
KMS condition at a single temperature, so any resulting cooling is due solely
to heat conduction.

For the first two configurations, we characterize refrigeration by its cooling
power, entropy production, and coefficient of performance (COP). At equal power drawn from the drive, less work is available
from the filtered drive because its source has a finite temperature. This gives
a tighter bound on cooling per unit drive power~\cite{kosloff2013quantum}. Per
unit available work, the two drives share the same Carnot bound, and the
distance from it is set by Stokes scattering and by the entropy per quantum
exchanged with the baths. Good sideband resolution, which suppresses Stokes
scattering, and coherent driving bring the COP closer to reversibility, whereas
a finite noise bandwidth acts as a poorer sideband resolution.

The rest of the article is organized as follows. Section~\ref{sec:frame}
develops the general spectral framework for exchanged power and its
thermodynamic decomposition. Section~\ref{sec:model} introduces the
optomechanical system and applies the framework to coherent, unfiltered thermal,
and filtered thermal driving in
Secs.~\ref{sec:analysis}--\ref{sec:filtered_thermal}. Section
\ref{sec:cooling_efficiency} investigates the performance of
sideband cooling, using the heat--work decomposition from our framework. Finally,
Sec.~\ref{sec:conclusion} summarizes the main results and outlines possible
extensions.

\section{Spectral framework for power, heat, and work}
\label{sec:frame}

\subsection{Exchanged power from correlation spectra}
\label{sec:exchanged_power}

Consider a harmonic oscillator with Hamiltonian
\begin{equation}
 H_S=\omega_0a^\dagger a,
 \label{eq:generic_oscillator}
\end{equation}
weakly coupled to a stationary bath through
\begin{equation}
 H_{\mathrm{int}}=-A(a,a^\dagger)B,
 \label{eq:generic_force_coupling}
\end{equation}
where $A$ and $B$ are Hermitian system and bath operators, respectively.
We set $\hbar=1$. For stationary fluctuations, we define the
unsymmetrized spectrum
\begin{equation}
 S_{BB}(\omega)=\int_{-\infty}^{\infty}d\tau\,
 e^{i\omega\tau}\langle B(\tau)B(0)\rangle,
 \label{eq:force_spectrum}
\end{equation}
and analogously $S_{AA}$. Positive bath frequencies describe processes
in which the bath absorbs energy, whereas negative frequencies describe
emission.

In the weak-coupling limit, we evaluate the exchanged power to second order
in $H_{\mathrm{int}}$ using a stationary product reference state.
We compute the oscillator and bath correlation spectra with their mutual
coupling switched off. The overlap of these spectra selects pairs of
transitions with equal and opposite energy changes, yielding the
excitation current density
\begin{equation}
    j(\omega)=S_{AA}(\omega)  S_{BB}(-\omega)
    - S_{AA}(-\omega) S_{BB}(\omega)
    \label{Eq:exc_current}
\end{equation}
for $\omega >0$.
Weighting each transition by the energy transferred 
to the oscillator, the power per mode yields $p(\omega) = \omega\, j(\omega)$, 
whose integral gives the  total power
(see Supplemental Material)
\begin{equation}
 P=\int_{0}^{\infty}\frac{d\omega}{2\pi}\,
 \,p(\omega),
 \label{Eq:general_power}
\end{equation}
where $P>0$ corresponds to a flux into the subsystem associated with $A$.
Exchanging $A$ and $B$ reverses the sign of Eq.~\eqref{Eq:general_power}, which
therefore does not prescribe which subsystem is the system and which the
environment. For several independent baths the contributions add, and
stationarity reads $\sum_iP_i=0$.

For linear coupling $A=A_0(a+a^\dagger)$, with real $A_0$, the
oscillator's spectrum in the narrow-line limit is
$
 S_{AA}(\omega)=2\pi A_0^2\left[
 (n+1)\delta(\omega-\omega_0)+n\delta(\omega+\omega_0)\right],
$
where $n=\langle a^\dagger a\rangle$. The two peaks select the bath
spectrum at the system transition frequencies. Substitution into
Eqs.~\eqref{Eq:exc_current}--\eqref{Eq:general_power} gives \cite{clerkIntroductionQuantumNoise2010}
\begin{equation}
 P=\omega_0 J, \qquad J = A_0^2\left[
 (n+1)S_{BB}(-\omega_0)-nS_{BB}(\omega_0)\right].
 \label{eq:generic_power_sampled}
\end{equation}
This approximation requires the bath spectrum to vary little across
the system linewidth. Defining the single-quantum transition-rate
coefficients
\begin{equation}
 \Gamma_\downarrow=A_0^2S_{BB}(\omega_0),\qquad
 \Gamma_\uparrow=A_0^2S_{BB}(-\omega_0),
 \label{eq:generic_transition_rates}
\end{equation}
we obtain
\begin{equation}
 P=\omega_0[(n+1)\Gamma_\uparrow-n\Gamma_\downarrow].
 \label{eq:generic_rate_power}
\end{equation}
The factors $n$ and $n+1$ give the downward and upward event rates,
respectively.

\subsection{Thermal reference and heat--work decomposition}
\label{sec:kms_decomposition}

The spectral expression determines the exchanged power but does not, by
itself, identify heat and work. 
Here, we propose a criterion for this
distinction based on the entropy accompanying 
the exchanges and the KMS condition.

For an equilibrium bath at inverse temperature $\beta=(k_BT)^{-1}$,
the ratio between its emission and absorption spectra,
$r(\omega) = S_{BB}(-\omega) / S_{BB}(\omega)$,
satisfies
\begin{align}
  r^\mathrm{KMS}(\omega) &= e^{-\beta\omega}
 \label{eq:kms_condition}
\end{align}
at every frequency. For a general stationary bath
Eq.~\eqref{eq:kms_condition} is not necessarily fulfilled. 
In general, we can write a relation formally analogous to~Eq.~\eqref{eq:kms_condition}, 
introducing a frequency-dependent (inverse) temperature 
$\beta(\omega)=\left( k_B \mathcal T(\omega) \right)^{-1}$
\begin{equation}
 r(\omega)\equiv e^{-\beta(\omega)\omega}.
 \label{eq:spectral_temperature}
\end{equation}

A bath violating Eq.~\eqref{eq:kms_condition} is out of equilibrium and
provides nonthermal resources.
We separate its spectrum,
\begin{equation}
    S_{BB}(\omega)=S_{BB}^{\mathrm{KMS}}(\omega)+\Delta S_{BB}(\omega),
    \label{eq:spectrum_decomposition}
\end{equation}
into the KMS reference $S_{BB}^\mathrm{KMS}(\omega)$, set by the 
equilibrium background at temperature $T$, and the residual $\Delta S_{BB}(\omega)$,
the nonthermal contribution.
Here, $T$ is taken as the temperature of the equilibrium background
that receives the exchanged heat.

To identify heat and work contributions
from the power the bath exchanges with the oscillator,
we need to account for the spectral contributions yielding entropy.
For the examples considered in the next sections, we take the bath to be in a stationary Gaussian state with
phase-insensitive fluctuations and operator $B$ linear in its normal modes,
so that the bath mode at $\omega$ is thermal at the spectral
temperature $\mathcal T(\omega)$.
Therefore, we use the von Neumann (vN) entropy, whose per-mode contribution is
computed via the spectral temperature defined 
through Eq.~\eqref{eq:spectral_temperature},
\begin{equation}
    \dot{s}(\omega) = j(\omega)\frac{\omega}{\mathcal T(\omega)} 
    \label{Eq:entropy_per_mode_current}
\end{equation}
to first order in the change of the bath state, consistently with
weak coupling (see Ref.~\cite{schnakenberg_network_1976} and Supplemental Material).

We then define the per-mode free-energy current delivered by the bath,
relative to the reference temperature $T$,
as the excess of the exchanged power over the energy
carried by the entropy current,
\begin{equation}
    \dot{f}(\omega) = p(\omega) - T \dot s(\omega) = j(\omega)\,\omega\left[1-\frac{T}{\mathcal T(\omega)}\right],
    \label{Eq:exergy_per_mode_current}
\end{equation}
where the factor in brackets is fixed by the two temperatures~\cite{esposito2011second}.
Integrating over frequency gives the free-energy and heat currents
relative to the background,
\begin{equation}
    \begin{aligned}
        \dot{\mathcal F} &= \int_0^\infty \frac{d\omega}{2\pi}\,\dot f(\omega),\\
        \dot Q &= T\dot{\mathcal S}
        = T\int_0^\infty \frac{d\omega}{2\pi}\,\dot s(\omega),
    \end{aligned}
    \label{eq:heat_work_definition}
\end{equation}
with $P=\dot{\mathcal F}+\dot Q$.
The distinction between work and free energy follows from the isothermal
second law. For a system in contact with a single bath at fixed
temperature, the work performed on the system satisfies $W\geq\Delta F$,
with equality for a reversible process~\cite{strasberg2017quantum}.
Hence $\dot{\mathcal F}$ is the maximum power that can be converted into work
relative to $T$, and it is work only when the exchange carries no entropy.

The separation of heat and free energy provided by Eq.~\eqref{eq:heat_work_definition}
allows us to characterize the thermodynamic resource
provided by a \emph{physical bath}. 
If the bath spectrum satisfies the KMS condition at $T$ at every frequency,
$\mathcal T(\omega)=T$ and $P=\dot Q=T\dot{\mathcal S}$, 
no work resource is accessible and the
bath then acts as a single heat reservoir. 
The violation of the KMS condition at the reference temperature $T$
signals the presence of a free-energy contribution to the exchanged power,
where the factor
$[1-T/\mathcal T (\omega)]$ gives the fraction of
the power exchanged at $\omega$ available as work.

Our approach can also be applied to a displaced thermal bath,
since a coherent displacement carries no entropy,
consistent with a diverging spectral temperature at its frequency (see Supplemental Material).
Its free energy is therefore pure work, and its
residual forms a work reservoir in that same physical bath. 
A thermal band hotter than the KMS reference 
supplies available work relative to $T$, while the rest of its power is heat at $T$.

\subsection{Input--output energy currents}
\label{sec:inpu_coherent_fields}
When the bath is a propagating field, input--output theory expresses
the same exchanged power as the difference between incident and
outgoing energy fluxes. Evaluated within the same coupling model and
approximations, the two expressions coincide.

We establish this connection for a port coupled linearly to the
oscillator, with damping rate $\gamma$, using the formulation employed
below to evaluate the optical energy currents. The rotating-wave and
Markov approximations give
the input--output relation~\cite{gardiner2004quantum}
\begin{equation}
 a_{\mathrm{out}}=a_{\mathrm{in}}-\sqrt{\gamma}\,a.
 \label{eq:io_langevin}
\end{equation}
Let $S_{\mathrm{in}}(\omega)$ and $S_{\mathrm{out}}(\omega)$ be the
normally ordered input and output spectra at physical frequency
$\omega>0$. 
The balance spectrum 
\begin{equation}
    \delta S(\omega)=S_{\mathrm{out}}(\omega)-S_{\mathrm{in}}(\omega),
    \label{Eq:balance_spectrum}
\end{equation}
determines the net flux of excitation 
from the bath to the oscillator, $j(\omega) = -\delta S(\omega)$. 
It follows that 
the input--output energy balance is equivalent to Eq.~\eqref{Eq:general_power}, 
\begin{equation}
 P=P_{\mathrm{in}}-P_{\mathrm{out}}
 =-\int_0^\infty\frac{d\omega}{2\pi}\,\omega\delta S(\omega).
 \label{eq:P_inout}
\end{equation}

We identify the thermodynamic reservoirs from the incident bath spectrum.
With an equilibrium background at inverse temperature $\beta$, we write
\begin{equation}
 S_{\mathrm{in}}(\omega)
 =\underbrace{n_\beta(\omega)}_{S_{\mathrm{in}}^{\mathrm{KMS}}(\omega)}
 +\Delta S_{\mathrm{in}}(\omega),
 \label{eq:io_input_split}
\end{equation}
where $n_\beta(\omega)=[e^{\beta\omega}-1]^{-1}$.
We resolve the free-energy and heat currents using the spectral temperature
$\mathcal T_\mathrm{in}(\omega)$ set by the asymmetry ratio of the
input spectrum,
$r_\mathrm{in}(\omega)=n_\mathrm{in}(\omega)/[n_\mathrm{in}(\omega)+1]$,
with $n_\mathrm{in}(\omega)=S_\mathrm{in}(\omega)$,
according to Sec.~\ref{sec:kms_decomposition}:
the equilibrium reference $S^\mathrm{KMS}_\mathrm{in}(\omega)$ fixes
the temperature $T$ of the heat reservoir, while the residual
$\Delta S_\mathrm{in}(\omega)$ yields an energy exchange which
is split into free energy and heat according to $\mathcal T_\mathrm{in}(\omega)$.

With $j(\omega)=-\delta S(\omega)$, Eq.~\eqref{eq:heat_work_definition} gives
\begin{equation}
    \begin{aligned}
    \dot{\mathcal F} &= -\int_0^\infty \dfrac{d\omega}{2\pi} \omega\,\delta S(\omega)\left[1-\frac{T}{\mathcal T_\mathrm{in}(\omega)}\right],\\
    \dot Q &= -T \int_0^\infty \dfrac{d\omega}{2\pi} \omega\,\delta S(\omega)\,\frac{1}{\mathcal T_\mathrm{in}(\omega)}.
    \end{aligned}
    \label{eq:io_heat_work_density}
\end{equation}
Under the Gaussian and weak-coupling assumptions above, the incident
spectral temperature and the measured change in the field spectrum
therefore determine the two currents at the port.

For a piecewise-constant spectral temperature $\mathcal{T}_\mathrm{in}(\omega)$,
we define 
the frequency bands $D_k = \{\omega>0:\mathcal T_\mathrm{in}(\omega) = T_k\}$,
with $T_k$ the constant spectral temperature within the band,
whose total delivered power is
\begin{equation}
    P_k = - \int_{D_k} \dfrac{d\omega}{2\pi}\, \omega\, \delta S(\omega).
    \label{eq:band_power}
\end{equation}
Then the free-energy and heat currents in Eq.~\eqref{eq:io_heat_work_density} become
\begin{align}
    \dot{\mathcal F} &= \sum_k \left(1-\dfrac{T}{T_k}\right)P_k,\label{eq:band_work}\\
    \dot{Q} &= P - \dot{\mathcal F} = T\sum_k \dfrac{P_k}{T_k}.\label{eq:band_heat}
\end{align}
A band at the reference temperature contributes only heat. At a different
temperature, its free-energy contribution is fixed by $T/T_k$.

The weights in Eq.~\eqref{eq:io_heat_work_density} are fixed by the incident 
spectral temperature at the frequency of the exchange, whatever the 
origin of the outgoing excitations. This amounts to assuming that each 
outgoing excitation is received by the 
source of the band containing its frequency, at temperature $T_k$. 

When the oscillator receives the heat currents $\dot Q_i$ from
heat reservoirs at temperatures $T_i$ of other baths, the stationary entropy
production, to first order in the vN entropy change, is given by (see Supplemental Material)
\begin{equation}
    \dot\Sigma=-\sum_k\frac{P_k}{T_k}-\sum_i\frac{\dot Q_i}{T_i}\geq0.
    \label{eq:band_second_law}
\end{equation}
It depends only on the bath and band temperatures, 
and not on the KMS
reference $T$, which only sets the heat and work labels.

\section{Optomechanical system}
\label{sec:model}
In the following, we apply the formalism discussed above to an optomechanical
system and identify the reservoirs and energy currents that allow us to describe
the driven system as a thermal machine. This description allows us to relate the
cooling efficiency to the physical parameters of the system. In our analysis, we
consider three driving configurations, namely coherent driving, unfiltered
thermal driving, and filtered thermal driving.

The setup depicted in Fig.~\ref{fig:1} consists of a cavity
mode $a$ and a mechanical mode $b$, coupled by radiation pressure,
\begin{equation}
 H_{\mathrm{sys}}=\omega_c a^\dagger a+\omega_m b^\dagger b
 +g_0a^\dagger a(b+b^\dagger),
 \label{eq:1}
\end{equation}
where $g_0$ is the single-photon coupling. The mechanics couples to its
intrinsic bath at $T_b$, with damping $\gamma$, while the cavity couples to an
optical bath with equilibrium background at $T_c$ through a port of
linewidth $\kappa$.

The bath occupations are
\begin{equation}
 n_m^b=[e^{\beta_b\omega_m}-1]^{-1},\qquad
 n_c^b(\omega)=[e^{\beta_c\omega}-1]^{-1},
\end{equation}
where $\beta_{b,c}=(k_BT_{b,c})^{-1}$ and
$n_c^b\equiv n_c^b(\omega_c)$. Although a typical experimental setup
has $T_b=T_c$, we allow the two bath temperatures to differ.

\subsection{Coherent driving
  \label{sec:analysis}} Firstly, we consider a conventional coherent optical
drive near the cavity red mechanical sideband,
$\omega_d\simeq\omega_c-\omega_m$. In the frame rotating at $\omega_d$, the
incident field is
\begin{equation}
    a_{\mathrm{in}}(t)=\alpha_{\mathrm{in}}+\xi_{\mathrm{in}}(t),
    \qquad
    \Braket{\xi_{\mathrm{in}}(t)}=0,
    \label{eq:coherent_input_decomposition}
\end{equation}
where $\xi_{\mathrm{in}}$ is the equilibrium noise at $T_c$.
In our thermodynamic characterization, the cavity $\mathcal C$ is treated as 
the main oscillator, or working medium, and is coupled
to the optical bath and the mechanical mode $\mathcal M$, acting as
two separate physical baths in our description. The mechanical mode is further 
coupled to its intrinsic mechanical bath $\mathrm B_m$.

\begin{figure*}[htb!]
    \includegraphics[width=0.75\textwidth]{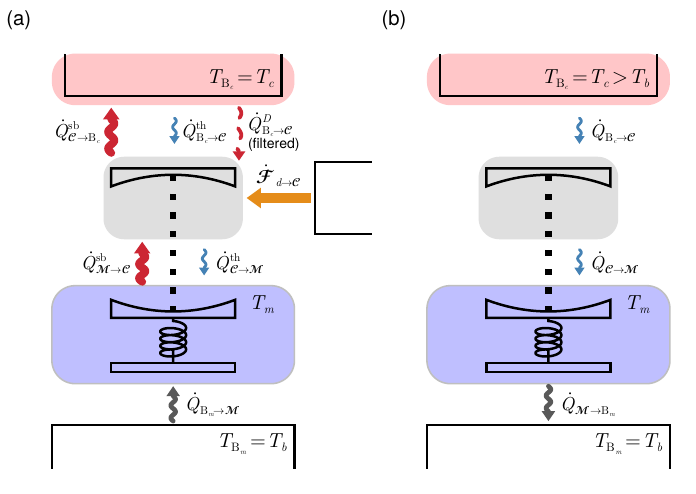}
    \caption{Reservoirs and energy currents of the optomechanical setup. Wavy arrows
    denote heat and the straight arrow the free-energy current
    $\dot{\mathcal F}_{d\to\mathcal C}$. Arrows point in the direction of positive currents.
    The straight arrow gives the work $\dot W_{d\to\mathcal C}$ supplied by the coherent
    drive or the work $\dot W_{\rm av}$ available from the filtered drive relative to $T_c$.
    (a) Coherent and filtered thermal drive: the optical bath contains the drive
    reservoir $d$ and the heat reservoir $\mathrm B_c$. The dashed arrow
    is present only for filtered driving.
    (b) Unfiltered thermal drive, drawn for $T_b<T_m<T_c$: there is no work reservoir.}
    \label{fig:2}
\end{figure*}

We first consider the energy exchange between the mechanical mode and
its intrinsic bath $\mathrm B_m$. Since the latter 
is thermal at its temperature $T_b$,
its KMS spectrum gives the heat current (see Supplemental Material)
\begin{equation}
 \dot Q_{\mathrm B_m\to\mathcal M}=\omega_m\gamma(n_m^b-n_m),
 \label{eq:intrinsic_mechanical_bath_heat}
\end{equation}
where the subscript $A\to B$ denotes a net current, positive from $A$
to $B$.

We next consider the power exchange between the mechanical system and
the cavity. In the regime considered here, the stationary mechanical state obtained
from the coupled quantum Langevin equations is approximately thermal,
as in the standard treatment of sideband cooling~\cite{marquardt2007quantum}.
In the narrow-line limit, the corresponding displacement spectrum $S_{xx}$, with
$x=b+b^\dagger$, satisfies KMS at $T_m$ on the lines $\pm\omega_m$ (see Supplemental Material),
and the mechanical contribution is therefore
entirely heat.

Applying Eq.~\eqref{Eq:general_power} with
$A=a^\dagger a$ and $B=-g_0x$ gives
\begin{equation}
 \dot Q_{\mathcal M\to\mathcal C}\;(\equiv P_{\mathcal M\to\mathcal C})
 =g_0^2\int_{-\infty}^{\infty}\frac{d\nu}{2\pi}\,\nu\,
 S_{a^\dagger a,a^\dagger a}^{\mathrm{coh}}(\nu)\,S_{xx}(-\nu),
 \label{eq:cavity_side_power}
\end{equation}
where $S_{xx}$ is the mechanical displacement spectrum
and $S_{a^\dagger a,a^\dagger a}^{\mathrm{coh}}$ is the
cavity photon-number fluctuation spectrum for the coherent driving.
The latter includes the
coherent drive and thermal optical fluctuations, and is calculated in
the Supplemental Material.

When the cavity correlation time is short compared with mechanical
relaxation, the transition rates defined in
Eq.~\eqref{eq:generic_transition_rates} become $\Gamma_{\downarrow,\uparrow}^{\mathrm{opt}}
 =g_0^2S_{a^\dagger a,a^\dagger a}^{\mathrm{coh}}(\pm\omega_m)$. Writing
$\Gamma_{\mathrm{opt}}=\Gamma_\downarrow^{\mathrm{opt}}
-\Gamma_\uparrow^{\mathrm{opt}}$ and
$n_{\mathrm{ba},\mathrm{opt}}=\Gamma_\uparrow^{\mathrm{opt}}/\Gamma_{\mathrm{opt}}$,
Eq.~\eqref{eq:cavity_side_power} gives
\begin{equation}
 \dot Q_{\mathcal M\to\mathcal C}
 =\omega_m\Gamma_{\mathrm{opt}}(n_m-n_{\mathrm{ba},\mathrm{opt}}).
 \label{eq:coherent_work_power}
\end{equation}
For $\Gamma_{\mathrm{opt}}>0$ and $n_m>n_{\mathrm{ba},\mathrm{opt}}$, this current
is positive. Since $a^\dagger a$ is quadratic in the optical field,
$n_{\mathrm{ba},\mathrm{opt}}$ is an effective occupation, induced by the optical backaction, that governs the
mechanical dynamics, and not the occupation of an optical reservoir
(Sec.~\ref{sec:kms_decomposition}).

In stationary conditions, the two currents balance,
$\dot Q_{\mathrm B_m\to\mathcal M}=\dot Q_{\mathcal M\to\mathcal C}$.
Together with Eqs.~\eqref{eq:intrinsic_mechanical_bath_heat} and
\eqref{eq:coherent_work_power}, this determines the stationary mechanical
occupation
$n_m = (\gamma n_m^b + \Gamma_\mathrm{opt}n_{\mathrm{ba},\mathrm{opt}})/(\gamma + \Gamma_\mathrm{opt})$~\cite{marquardt2007quantum},
which is identified with the thermal phonon occupation 
$n_m=[e^{\beta_m\omega_m}-1]^{-1}$ in the 
narrow-line limit.

We can distinguish two contributions to the heat current $\dot Q_{\mathcal M \to \mathcal C}$,
namely sideband scattering ($\dot Q_{\mathcal M\to\mathcal C}^{\mathrm{sb}}$) and
thermal-background conduction ($\dot Q_{\mathcal C\to\mathcal M}^{\mathrm{th}}$),
\begin{equation}
 \dot Q_{\mathcal M\to\mathcal C}
 =\dot Q_{\mathcal M\to\mathcal C}^{\mathrm{sb}}
 -\dot Q_{\mathcal C\to\mathcal M}^{\mathrm{th}}.
 \label{eq:coherent_mechanical_current_check}
\end{equation}
The first contribution originates
from mixing the coherent amplitude with optical fluctuations.
The second term indicates the thermal-background conduction, 
generated by the
fluctuations of the thermal photon population itself at
the equilibrium reference at $T_c$ (see Supplemental Material).
The sideband contribution is given by
\begin{equation}
 \dot Q_{\mathcal M\to\mathcal C}^{\mathrm{sb}}
 =\omega_m(J_--J_+),
 \label{eq:coherent_mechanical_sideband_heat}
\end{equation}
where the net anti-Stokes and Stokes photon currents ($J_\pm$) are defined as
\begin{subequations}\label{eq:coherent_net_sideband_currents}
\begin{align}
 J_-&=|G|^2\kappa|\chi_c(\omega_m)|^2(n_m-n_c^b),\\
 J_+&=|G|^2\kappa|\chi_c(-\omega_m)|^2(n_m+n_c^b+1).
\end{align}
\end{subequations}
Here $G=g_0\langle a\rangle$,
$\chi_c(\omega)=[\kappa/2-i(\omega+\Delta)]^{-1}$, and the cavity-bath photon
occupation $n_c^b\equiv n_c^b(\omega_c)$ is approximated as equal at the two
sidebands.
The anti-Stokes current $J_-\propto (n_m-n_c^b)$ describes
drive-enabled heat transfer governed by the population difference
between the mechanical and cavity reservoirs. By contrast,
$J_+\propto (n_m+n_c^b+1)$ describes net phonon--photon pair creation
(see the Supplemental Material for further details).
The thermal-background conduction term is given by
\begin{equation}
 \dot Q_{\mathcal C\to\mathcal M}^{\mathrm{th}}
 =\omega_m\gamma_{\mathrm{eq}}(n_c^b(\omega_m)-n_m),
 \label{eq:coherent_equilibrium_population_current}
\end{equation}
where $n_c^b(\omega_m)=[e^{\beta_c\omega_m}-1]^{-1}$ is the
optical-background equilibrium occupation at the mechanical frequency, and
\begin{equation}
 \gamma_{\mathrm{eq}}=g_0^2
 [S_{a^\dagger a,a^\dagger a}^{\mathrm{KMS}}(\omega_m)-S_{a^\dagger a,a^\dagger a}^{\mathrm{KMS}}(-\omega_m)]
 \label{eq:coherent_equilibrium_rates}
\end{equation}
is the mechanical damping induced by equilibrium photon-number fluctuations
at $T_c$, with $S_{a^\dagger a,a^\dagger a}^{\mathrm{KMS}}$ the photon-number
spectrum of the undriven cavity fed by the
input $n_c^b(\omega)$ satisfying the KMS condition at $T_c$
(see Supplemental Material). To this order,
$\gamma_{\mathrm{eq}}$ is independent of the coherent drive amplitude,
although the thermal-background current depends on the drive through $n_m$.

For a coherent intracavity population much larger than the thermal
population, $|\alpha|^2\gg n_c^b$, we neglect thermal-background conduction
(see Supplemental Material)
and write
\begin{equation}
 \dot Q_{\mathcal M\to\mathcal C}
 \simeq\omega_m\Gamma_{\mathrm{opt}}(n_m-n_{\mathrm{ba},\mathrm{opt}}),
 \label{eq:coherent_drive_dominated_heat_current}
\end{equation}
where, from here on, $\Gamma_{\mathrm{opt}}$ and $n_{\mathrm{ba},\mathrm{opt}}$
denote the sideband rates alone, defined by
$\omega_m(J_--J_+)$ in Eq.~\eqref{eq:coherent_mechanical_sideband_heat},
without $\gamma_{\mathrm{eq}}$.
At red-sideband resonance, $\Delta=-\omega_m$,
\begin{align}
 \Gamma_{\mathrm{opt}}
 &\simeq\frac{4|G|^2}{\kappa\left[1+\kappa^2/(16\omega_m^2)\right]},\\
 n_{\mathrm{ba},\mathrm{opt}}
 &\simeq n_c^b+(2n_c^b+1)\frac{\kappa^2}{16\omega_m^2}.
 \label{eq:coherent_explicit_parameters}
\end{align}
For negligible optical thermal occupation, $n_c^b\simeq0$, the latter
reduces to $n_{\mathrm{ba},\mathrm{opt}}\simeq n^{(0)}_{\mathrm{ba},\mathrm{opt}}=(\kappa/4\omega_m)^2$, recovering the
standard sideband-cooling limit~\cite{marquardt2007quantum}.

\begin{figure*}[htb!]
    \centering
    \resizebox{\textwidth}{!}{%
      \begin{overpic}[abs,unit=1bp]{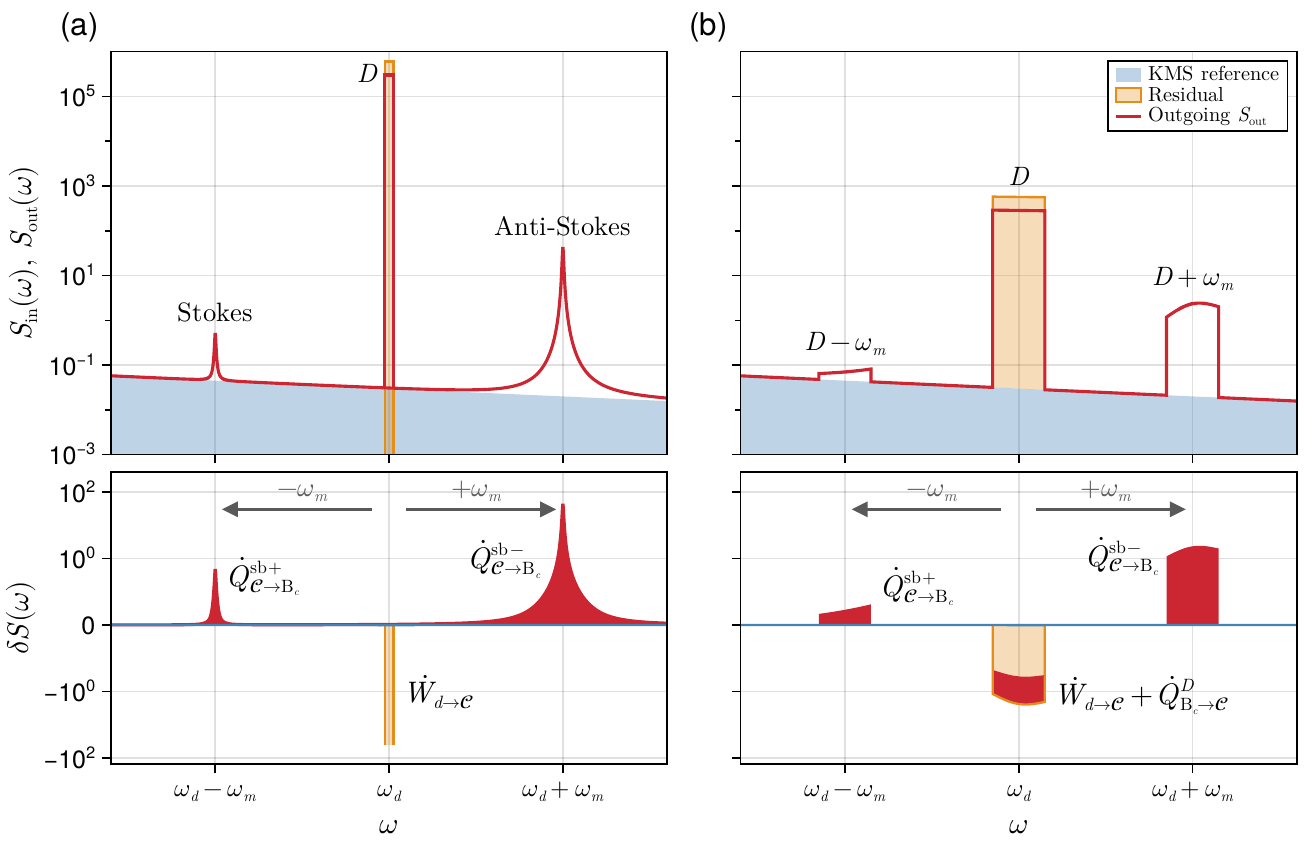}%
        \put(505,60){\color{white}\rule{37bp}{24bp}}%
        \put(505,72.6406){\color{black!12}\rule{37bp}{0.75bp}}%
        \put(539.9,66.73){\llap{\fontsize{14.25bp}{17bp}\selectfont$\dot W_{\mathrm{av}}$}}%
      \end{overpic}}
    \caption{Input and output spectra for (a) coherent and (b) filtered thermal driving at
    $\omega_d=\omega_c-\omega_m$, with $\omega_c=10\,\omega_m$, $\kappa=0.4\,\omega_m$ and $\sigma=0.3\,\omega_m$.
    Top: input spectrum, split into the KMS reference $n_c^b(\omega)$ at $T_c$ and the residual in
    the drive band $D$ (the coherent peak in (a), the excess noise of width $\sigma$ in (b)), and
    output spectrum $S_{\mathrm{out}}$.
    Bottom: balance spectrum $\delta S=S_{\mathrm{out}}-S_{\mathrm{in}}$, whose energy-weighted integral
    over each band gives the free-energy and heat currents (Eqs.~\eqref{eq:band_work}--\eqref{eq:band_heat}).
    The depletion in $D$ gives the work $\dot W_{d\to\mathcal C}$ in (a), and both the available work $\dot W_{\rm av}$ and the heat
    $\dot Q^{D}_{\mathrm B_c\to\mathcal C}$ in (b). The anti-Stokes and Stokes bands give
    $\dot Q^{\mathrm{sb}-}_{\mathcal C\to\mathrm B_c}$ and $\dot Q^{\mathrm{sb}+}_{\mathcal C\to\mathrm B_c}$.}
    \label{fig:3}
\end{figure*}

We now turn to the cavity dynamics.
In the frame rotating at $\omega_d$, where a photon at frequency $\omega$ has energy $\omega_d+\omega$,
the normally ordered spectrum of the full incident optical bath is
\begin{equation}
 S_{\mathrm{in}}(\omega)
 =\underbrace{n_c^b(\omega_d+\omega)}_{S_{\mathrm{in}}^{\mathrm{KMS}}(\omega)}
 +\underbrace{2\pi|\alpha_{\mathrm{in}}|^2\delta(\omega)}_{\Delta S_{\mathrm{in}}(\omega)}.
 \label{eq:coherent_bath_input_spectrum}
\end{equation}
The first term represents the reference KMS spectrum at the background temperature $T_c$,
identifying the heat reservoir $\mathrm B_c$, 
whereas the residual gives the coherent peak within the band $D=\{0\}$ (at the physical frequency $\omega_d$), 
forming the work reservoir $d$ associated with the spectral temperature $\mathcal T \to \infty$.
Since every outgoing photon is received by
the reservoir corresponding to the band of its frequency (Sec.~\ref{sec:inpu_coherent_fields}),
we separate the output spectrum into two components.
The component returning to $d$ is given by the outgoing coherent peak
$S_{\mathrm{out}}^{d}(\omega) = 2\pi|\alpha_{\mathrm{out}}|^2\delta(\omega)$,
where $\alpha_\mathrm{out}$ is the coherent amplitude of the outgoing field.
The outgoing fluctuations, including the generated sidebands,
are received by $\mathrm B_c$,
$S_{\mathrm{out}}^{\mathrm B_c}(\omega) = S_{\mathrm{out}}(\omega) - S_{\mathrm{out}}^{d}(\omega)$.

Therefore, the balance spectrum becomes $\delta S = \delta S^d + \delta S^{\mathrm B_c}$,
where 
\begin{equation}
    \delta S^d = S^d_\mathrm{out} -\Delta S_\mathrm{in}
\end{equation}
gives the drive depletion, and
\begin{equation}
    \delta S^{\mathrm B_c} = S_{\mathrm{out}}^{\mathrm B_c} - S_{\mathrm{in}}^{\mathrm{KMS}}
    \label{Eq:balance_spectrum_Bc}
\end{equation}
is transferred to
$\mathrm B_c$ (Fig.~\ref{fig:3}).

We first evaluate the coherent drive depletion. 
Since the spectral temperature of the drive band diverges, 
Eq.~\eqref{eq:band_work} gives $\dot W_{d\to\mathcal C}=P_D$, with $P_D$ the power of the band $D$ in Eq.~\eqref{eq:band_power}: 
all the energy depleted from the coherent peak is work, without any entropy current. 
Its energy-weighted spectral integral gives the work current supplied to the cavity
\begin{equation}
\begin{split}
    \dot{W}_{d\to \mathcal{C}} 
    &= -\int_{-\omega_d}^\infty \dfrac{d\omega}{2\pi} (\omega_d+\omega)\, \delta S^d(\omega)\\
    &= \omega_d \big(|\alpha_{\mathrm{in}}|^2-|\alpha_{\mathrm{out}}|^2\big),
\end{split}
    \label{eq:io_coherent_work}
\end{equation}
where the input and output coherent amplitude are related through the 
input--output relation 
\begin{equation}
 \alpha_{\mathrm{out}}=\alpha_{\mathrm{in}}-\sqrt{\kappa}\,\alpha,
 \label{Eq:io_coherent}
\end{equation}
and $\alpha = \braket{a}$ is the intracavity coherent amplitude.
The balance $|\alpha_{\mathrm{in}}|^2-|\alpha_{\mathrm{out}}|^2$ 
accounts for the pump depletion due to the optomechanical interaction, 
and can be determined by expanding $\alpha=\alpha_0+\delta\alpha$,
where $\alpha_0=\sqrt\kappa\chi_c(0)\alpha_{\mathrm{in}}$ is its value
in the absence of optomechanical backaction and $\delta\alpha$ is the
interaction-induced correction. The operator $a_{\delta}=a-\alpha$
describes the quantum fluctuations about this coherent amplitude, with
$\langle a_{\delta}\rangle=0$.
As shown in the Supplemental Material,
the stationary cavity equation yields
\begin{equation}
 \delta\alpha=-ig_0\chi_c(0)
 \langle a_{\delta}(b+b^\dagger)\rangle.
 \label{eq:coherent_mean_field_correction}
\end{equation}
Using the single-port input--output relation Eq.~\eqref{Eq:io_coherent},
and retaining terms linear in $\delta\alpha$, the net work 
in Eq.~\eqref{eq:io_coherent_work} becomes
\begin{align}
 \dot W_{d\to\mathcal C}=\omega_d(J_-+J_+),
 \label{eq:coherent_finite_temperature_work}
\end{align}
with $G=g_0\alpha_0$ to the retained order. The drive photon depletion rate
$\dot W_{d\to\mathcal C}/\omega_d$ thus equals $J_-+J_+$, expressing conservation of optical
photon number.
Mechanical phonons supply or absorb the corresponding energy difference,
as described by the mechanical heat current evaluated in
Eq.~\eqref{eq:coherent_work_power}.

Next, we evaluate the heat exchanged with the thermal cavity reservoir 
through the balance spectrum in Eq.~\eqref{Eq:balance_spectrum_Bc}.
As in Eq.~\eqref{eq:coherent_mechanical_current_check}, we separate
the net current
into sideband scattering and thermal-background conduction
\begin{equation}
    \begin{split}
 \dot Q_{\mathcal C\to\mathrm B_c}
 &= \int_{-\omega_d}^\infty \dfrac{d\omega}{2\pi} (\omega_d+\omega)\, \delta S^{\mathrm B_c}(\omega)\\
 &= \dot Q_{\mathcal C\to\mathrm B_c}^{\mathrm{sb}} -\dot Q_{\mathrm B_c\to\mathcal C}^{\mathrm{th}}.
    \end{split}
 \label{eq:coherent_current_decompositions}
\end{equation}
Both contributions follow from the input--output calculation
(see Supplemental Material). For the sideband contribution, this gives
\begin{equation}
 \dot Q_{\mathcal C\to\mathrm B_c}^{\mathrm{sb}}
 =(\omega_d+\omega_m)J_-+(\omega_d-\omega_m)J_+,
 \label{eq:coherent_reservoir_currents}
\end{equation}
where $J_\pm$ are the same photon currents defined in
Eq.~\eqref{eq:coherent_net_sideband_currents}.
At $\omega_d=\omega_c-\omega_m$, the anti-Stokes photons are emitted
at the cavity resonance, whereas the Stokes photons lie $2\omega_m$
below it and their scattering coefficient is suppressed in the
resolved-sideband regime (Fig.~\ref{fig:3}).

For the thermal background, the reference input--output calculation gives,
in stationary conditions,
\begin{equation}
\dot Q_{\mathrm B_c\to\mathcal C}^{\mathrm{th}}
=\omega_m\gamma_{\mathrm{eq}}[n_c^b(\omega_m)-n_m],
\label{eq:coherent_thermal_cavity_current}
\end{equation}
to the retained order (see Supplemental Material).
This current is equal to
$\dot Q_{\mathcal C\to\mathcal M}^{\mathrm{th}}$,
yielding heat conduction between the optical thermal
reservoir and the mechanical mode, mediated by the cavity.

Combining the net currents gives
\begin{equation}
 \dot W_{d\to\mathcal C}
 +\dot Q_{\mathcal M\to\mathcal C}
 -\dot Q_{\mathcal C\to\mathrm B_c}=0,
 \label{eq:coherent_pump_assisted_balance}
\end{equation}
which expresses the stationary energy balance for the cavity (see Supplemental Material).

For negligible optical thermal occupation and negligible Stokes scattering,
the currents reduce to
\begin{align}
 \dot W_{d\to\mathcal C}&\simeq\omega_dJ_-,\qquad
 \dot Q_{\mathcal C\to\mathrm B_c}\simeq\omega_cJ_-,\nonumber\\
 \dot Q_{\mathcal M\to\mathcal C}&\simeq\omega_mJ_-,
 \label{eq:coherent_ideal_energy_currents}
\end{align}
and the balance becomes $(\omega_d+\omega_m-\omega_c)J_-=0$, which supports
the usual interpretation of cooling in terms of anti-Stokes scattering: the
energy of an emitted anti-Stokes photon is supplied by a drive photon and a
mechanical phonon. The finite Stokes contribution and
equilibrium-background conduction alter this ideal anti-Stokes picture
and affect the cooling efficiency.

Our thermodynamic description gives that the optical bath 
provides the cavity with the drive reservoir $d$
and the hot heat reservoir $\mathrm B_c$,
whereas the cooled mechanical mode $\mathcal M$ represents the cold heat reservoir, 
as depicted in Fig.~\ref{fig:2}. 
This classification allows us to describe red-detuned sideband
cooling as the operation of a refrigerator powered by the coherent
drive.

\subsection{Unfiltered thermal driving
\label{sec:thermal_analysis}}

We next replace the coherent pump with a stationary, zero-mean
field produced by a thermal-noise source. We take this
field to be the cavity's only optical environment,
thermal at temperature $T_c$, independent of $T_b$.
The source input satisfies $\braket{a_{\mathrm{in}}(t)}=0$
does not generate the coherent intracavity amplitude required for the
standard linearization of the optomechanical interaction.
Its fluctuations are given by
\begin{align}
    \braket{
        a_{\mathrm{in}}^\dagger(\omega)
        a_{\mathrm{in}}(\omega')
    }
    &=
    2\pi\, n_{\mathrm{bg}}(\omega)\delta(\omega-\omega'),
    \nonumber\\
    \braket{
        a_{\mathrm{in}}(\omega)
        a_{\mathrm{in}}^\dagger(\omega')
    }
    &=
    2\pi\left[n_{\mathrm{bg}}(\omega)+1\right]
    \delta(\omega-\omega'),
    \label{eq:12}
\end{align}
where frequencies are measured relative to the cavity resonance and
$n_{\mathrm{bg}}(\omega)=[e^{\beta_c(\omega_c+\omega)}-1]^{-1}$ denotes the occupation at the corresponding laboratory
frequency $\omega_c+\omega$. In this frame,
$\chi_c(\omega)=(\kappa/2-i\omega)^{-1}$.
The input spectrum is therefore given by
\begin{equation}
    S_\mathrm{in}(\omega) = n_\mathrm{in}(\omega) = n_{\mathrm{bg}}(\omega).
    \label{Eq:input_spectra_unfilt}
\end{equation}

In the absence of a coherent displacement, the
mechanics couples to the full intracavity photon-number fluctuations through
$g_0a^\dagger a(b+b^\dagger)$, and
their spectrum determines the mechanical transition rates 
(see Supplemental Material).
The results for the unfiltered thermal case are recovered 
from the preceding analysis by
setting $\alpha=0$, and therefore only
thermal-background conduction remains, 
with the current $\dot Q_{\mathcal M\to\mathcal C}=-\dot Q^{\rm th}_{\mathcal C\to\mathcal M}$ 
of Eq.~\eqref{eq:coherent_equilibrium_population_current}.
Since $\mathcal T_{\mathrm{in}}(\omega)=T_c$ at every frequency, the
input satisfies KMS at the reference temperature, there is no work,
and the whole exchange is heat:
the input spectrum then forms
a single band at $T_c$, and the optical bath contains only a heat reservoir,
with no work reservoir $d$ (Fig.~\ref{fig:2}(b)).

The stationary current is therefore driven solely by the temperature difference
between the two baths and vanishes when $T_c=T_b$.
For $T_c>T_b$, $\dot Q_{\mathcal M\to\mathcal C}$ is negative, so that heat flows
from the optical bath through the cavity
into the mechanical mode, which is heated to $T_b<T_m<T_c$ (Fig.~\ref{fig:2}(b)):
the optical bath and the mechanical mode represent the hot and cold reservoir, respectively.
For $T_c<T_b$ the currents reverse,
and the mechanics is cooled, but not below $T_c$.

\subsection{Filtered thermal driving}
\label{sec:filtered_thermal}
In this case, the input from the optical bath is a zero-mean field
consisting of a thermal background at $T_c$ and band-limited excess
noise. Within a window centered at the red mechanical sideband,
$\omega_d=\omega_c-\omega_m$, the excess raises the occupation to that
of a thermal source at $T_d>T_c$. 
In the cavity rotating frame, the incident occupation is
\begin{equation}
 n_{\mathrm{in}}(\omega)=n_{\mathrm{bg}}(\omega)
 +W_\sigma(\omega)[n_d(\omega)-n_{\mathrm{bg}}(\omega)],
 \label{eq:filtered_baseline_excess}
\end{equation}
where $n_d(\omega)=[e^{\beta_d(\omega_c+\omega)}-1]^{-1}$ is the occupation of the source at $T_d$.
The second term is the excess occupation confined to the 
window $W_\sigma(\omega)=\Theta(\sigma/2-|\omega+\omega_m|)$, 
with full width $\sigma<\omega_m$
(Fig.~\ref{fig:3}). 
The background $n_{\mathrm{bg}}(\omega)$ fixes the reference KMS temperature
$T_c$, whereas the complete spectrum $n_\mathrm{in}(\omega)$ 
violates the KMS condition. According to Sec.~\ref{sec:inpu_coherent_fields}, 
the temperature difference between the drive band and $\mathrm B_c$ makes part of the depleted power available as work.
As for coherent driving,
the mechanical mode $\mathcal M$ is thermal at its 
KMS temperature $T_m$ and it delivers pure heat to the cavity.

We first determine the heat current exchanged between
the mechanics and the cavity.
It follows from the phonon transition rates induced by 
the photon-number fluctuation spectrum (see Supplemental Material),
\begin{multline}
 S_{a^\dagger a,a^\dagger a}^{\sigma}(\omega)
 =\kappa^2\int\frac{d\Omega}{2\pi}
 |\chi_c(\Omega)|^2|\chi_c(\Omega+\omega)|^2\\
 \times n_{\mathrm{in}}(\Omega)
 [1+n_{\mathrm{in}}(\Omega+\omega)].
 \label{eq:filtered_number_spectrum}
\end{multline}
They are given by 
$\Gamma_{\downarrow,\uparrow}^{\sigma} =g_0^2S_{a^\dagger a,a^\dagger a}^{\sigma}(\pm\omega_m)$,
which define the optically induced damping $\Gamma_\sigma=\Gamma_\downarrow^{\sigma}-\Gamma_\uparrow^{\sigma}$
and the effective occupation $n_{\mathrm{ba},\sigma}=\Gamma_\uparrow^{\sigma}/\Gamma_\sigma$.
Together with the intrinsic damping $\gamma$, the optical interaction sets
the total mechanical occupation
$n_m = (\gamma n_m^b + \Gamma_\sigma n_{\mathrm{ba},\sigma})/\gamma_\mathrm{eff}$, with 
$\gamma_\mathrm{eff} = \gamma + \Gamma_\sigma$.
In our analysis, we assume $\gamma_{\mathrm{eff}}>0$ and
$\gamma_{\mathrm{eff}}\ll\sigma,\kappa,\omega_m-\sigma$. 
The first condition ensures stability, and $\gamma_{\mathrm{eff}}\ll\sigma$
ensures rapid noise fluctuations compared with mechanical relaxation, following
Wang et al.~\cite{wang2024ground}, while the remaining inequalities ensure a
short cavity correlation time and well-separated drive and shifted scattering
windows on the scale of the mechanical linewidth. These conditions allow the same stationary thermal-state treatment of the
mechanics as for coherent driving.

Using the transition rates above, we can therefore express the heat
current from the mechanical mode to the cavity as
\begin{equation}
 \dot Q_{\mathcal M\to\mathcal C}^{\sigma}
 =\omega_m\Gamma_\sigma(n_m-n_{\mathrm{ba},\sigma}).
 \label{eq:filtered_mechanical_balance}
\end{equation}
We then separate the excess-noise-induced sideband
scattering from the thermal-background conduction term,
\begin{equation}
 \dot Q_{\mathcal M\to\mathcal C}^{\sigma}
 =\dot Q_{\mathcal M\to\mathcal C}^{\mathrm{sb},\sigma}
 -\dot Q_{\mathcal C\to\mathcal M}^{\mathrm{th},\sigma}.
 \label{eq:filtered_mechanical_current_split}
\end{equation}
The latter is the thermal-background conduction of
Eq.~\eqref{eq:coherent_equilibrium_population_current}, with the same
$\gamma_{\mathrm{eq}}$, while the sideband contribution is
\begin{equation}
 \dot Q_{\mathcal M\to\mathcal C}^{\mathrm{sb},\sigma}
 =\omega_m[J_-^{\sigma}-J_+^{\sigma}],
 \label{eq:filtered_mechanical_sideband_heat}
\end{equation}
where $J_-^{\sigma}$ and $J_+^{\sigma}$ are the net anti-Stokes
and Stokes photon currents adapted to the case of a filtered thermal drive
and evaluated below.

We next consider the exchange with the optical bath 
through input--output balance. 
The input spectrum can be split into KMS reference 
and residual components
$S_{\mathrm{in}}(\omega) = S_{\mathrm{in}}^{\mathrm{KMS}}(\omega) + \Delta S_\mathrm{in}(\omega)$,
with 
\begin{subequations}
    \begin{align}
     S_{\mathrm{in}}^{\mathrm{KMS}}(\omega)&=n_{\mathrm{bg}}(\omega),
     \label{eq:filtered_reference_current}\\
     \Delta S_{\mathrm{in}}(\omega)
     &=W_\sigma(\omega)[n_d(\omega)-n_{\mathrm{bg}}(\omega)].
    \end{align}
\end{subequations}
The residual component's support defines the drive band $D$, 
following from the window filtering.
The KMS component fixes the reference temperature $T_c$
and defines the background band $B$, the complement of $D$, where $\mathcal T_\mathrm{in}=T_c$. 

By computing the output spectrum $S_\mathrm{out}(\omega)$, 
we then split the balance spectrum as $\delta S = \delta S^\Delta + \delta S^\mathrm{KMS}$, with 
\begin{align}
    \delta S^\Delta(\omega) &= \Delta S_\mathrm{out}(\omega) - \Delta S_\mathrm{in}(\omega),\\
    \delta S^\mathrm{KMS}(\omega) &= \delta S(\omega) - \delta S^\Delta(\omega),
\end{align}
where $\Delta S_\mathrm{out}=S_\mathrm{out}-S_\mathrm{out}^\mathrm{KMS}$, and
$S_\mathrm{out}^\mathrm{KMS}$ is the output spectrum for the reference input
$S_\mathrm{in}^\mathrm{KMS}$ alone, with the mechanics held in its actual
stationary state. 
Hence $\delta S^\mathrm{KMS}=S_\mathrm{out}^\mathrm{KMS}-S_\mathrm{in}^\mathrm{KMS}$.
Since the mechanical scattering shifts photon frequencies by $\pm \omega_m$, 
the component $\delta S^\Delta(\omega)$ has support $D\cup\bar{D}$, with 
$\bar D = (D + \omega_m)\cup (D-\omega_m)$. 
Here $\bar D\subset B$, since $\sigma<\omega_m$.
As discussed in Sec.~\ref{sec:inpu_coherent_fields},
the energy delivered by the different output bands has to 
be accounted for by considering the input band receiving the energy emitted by the
cavity. 
It follows that the energy exchanged by the full $\delta S$ through the drive band $D$,
including its reference part $\delta S^\mathrm{KMS}$,
is split into available work and heat, according to Eqs.~\eqref{eq:band_work}--\eqref{eq:band_heat}
with the input spectral temperature $\mathcal{T} = T_d$.
The contribution given by the sidebands through $\bar D$ 
is received by the background band $B$ at the KMS temperature $T_c$, 
giving pure heat exchange, as does the background scattering
$\delta S^\mathrm{KMS}$ outside $D$.

The total energy supplied by the band $D$ follows from Eq.~\eqref{eq:band_power}
and is given by 
\begin{equation}
\begin{split}
    P_D
    &=-\int_D\frac{d\omega}{2\pi}(\omega_c+\omega)
    \delta S(\omega)\\
    &=P_D^{\Delta,\sigma}+P_{\mathrm{ref},D},
\end{split}
\label{eq:filtered_actual_source_power}
\end{equation}
which contains the depletion of the excess drive noise and
the reference scattering correction, respectively given by
\begin{subequations}
    \begin{align}
        P_D^{\Delta,\sigma}
        &=-\int_D\frac{d\omega}{2\pi}(\omega_c+\omega)
        \delta S^\Delta(\omega),\label{eq:filtered_drive_heat_work}\\
        P_{\mathrm{ref},D}&=-\int_D\frac{d\omega}{2\pi}(\omega_c+\omega)
     \delta S^{\mathrm{KMS}}(\omega).
    \end{align}
\end{subequations}
Since the spectral temperature $\mathcal T_{\mathrm{in}}=T_d$ in the drive band $D$,
Eqs.~\eqref{eq:band_work} and \eqref{eq:band_heat} give
\begin{equation}
\begin{aligned}
 \dot W_{\rm av}\equiv\dot{\mathcal F}_{d\to\mathcal C}^{\sigma}
 &=\left(1-\frac{T_c}{T_d}\right)P_D,\\
 \dot Q^{D}_{\mathrm B_c\to\mathcal C}\equiv T_c\dot{\mathcal S}^{D}_{\mathrm B_c\to\mathcal C} &=\frac{T_c}{T_d}P_D.
\end{aligned}
 \label{eq:filtered_consumed_free_energy}
\end{equation}
The corresponding free-energy current $\dot W_{\rm av}$ is the maximum work
obtainable from the depleted power relative to the optical background at $T_c$.
The remaining contribution, $T_c P_D/T_d$, is the energy associated with
the entropy current at the reference temperature, 
with $P_D/T_d$ as the loss of entropy current of the hot source.

Sustained cooling requires an external resource to maintain the spectral
imbalance of the incident field. Here, the source at $T_d$ populates the
drive band through a frequency-selective coupling, while the background
at $T_c$ populates the other modes. A passive filter coupled to a single
equilibrium bath preserves the KMS ratio wherever it transmits. In this
setup, the source--background temperature difference provides the available
work, and the filter selects the frequencies at which the cavity can draw
on it. Equation~\eqref{eq:filtered_consumed_free_energy} quantifies the
resource drawn at the cavity port. The cost of maintaining the incident
spectrum depends on the source and its preparation apparatus.

To evaluate $P_D^{\Delta,\sigma}$, we take the excess occupation
$\Delta n(\Omega)=n_d(\Omega)-n_{\mathrm{bg}}(\Omega)$ constant across the drive
window, $\Delta n=\Delta n(-\omega_m)$, and set
$n_{\mathrm{bg}}(\Omega\pm\omega_m)\simeq n_c^b$, which is accurate for a strong
excess drive, narrow windows and a small optical background.

In the resolved-sideband regime, retaining the leading anti-Stokes
and Stokes contributions then gives
(see Supplemental Material for the derivation and validity conditions)
\begin{equation}
\begin{aligned}
 P_D^{\Delta,\sigma}
 &\simeq\frac{2\omega_dg_0^2\kappa\Delta n}{\pi\omega_m^2}
 \biggl[(n_m-n_c^b)\arctan\frac{\sigma}{\kappa}\\
 &\hspace{28mm}
 +(n_m+n_c^b+1)\frac{\kappa\sigma}{16\omega_m^2}\biggr].
\end{aligned}
 \label{eq:filtered_approximate_drive_band_powers}
\end{equation}
For negligible optical background and Stokes scattering,
\begin{equation}
 P_D^{\Delta,\sigma}\simeq
 \frac{2\omega_dg_0^2\kappa \Delta n\, n_m}{\pi\omega_m^2}
 \arctan\frac{\sigma}{\kappa}.
 \label{eq:filtered_antistokes_drive_band_powers}
\end{equation}
When $|P_{\mathrm{ref},D}|\ll|P_D^{\Delta,\sigma}|$,
we can approximately replace $P_D$ by $P_D^{\Delta,\sigma}$, 
and use Eq.~\eqref{eq:filtered_consumed_free_energy} to estimate the available-work current. 
Near $T_d=T_c$, the full
Bose occupations and the reference-band current must instead be kept.
To connect with the noise-driven cooling result of
Wang et al.~\cite{wang2024ground}, we express the damping in terms of
the incident excess photon flux $F_0\simeq\sigma\Delta n/(2\pi)$.
In the resolved-sideband, anti-Stokes-dominated regime, this gives
\begin{equation}
 \Gamma_\sigma\simeq\gamma_{\mathrm{eq}}
 +\frac{4g_0^2F_0}{\omega_m^2}\frac{\kappa}{\sigma}
 \arctan\frac{\sigma}{\kappa}.
 \label{eq:filtered_noise_damping}
\end{equation}
The second term is their noise-induced damping, while
$\gamma_{\mathrm{eq}}$ accounts for the equilibrium optical background
retained here.

Furthermore, for negligible optical background and nearly constant excess occupation
across the drive window, the resolved-sideband regime
$\kappa,\sigma\ll\omega_m$ gives the effective occupation
\begin{equation}
 n^{(0)}_{\mathrm{ba},\sigma}\simeq
 \frac{\kappa\sigma}{16\omega_m^2\arctan(\sigma/\kappa)},
 \label{eq:filtered_noise_occupation}
\end{equation}
which, for $\sigma\ll\kappa$, reduces to
$(\kappa/4\omega_m)^2$, as in coherent sideband cooling.

Next, we consider the power exchanged with the thermal background band,
which is the net energy received outside $D$. Its decomposition is
\begin{equation}\label{eq:filtered_current_decompositions}
    \begin{split}
        \dot Q_{\mathcal C\to\mathrm B_c}^{\sigma} =& \int_B \dfrac{d\omega}{2\pi} (\omega_c + \omega)\delta S (\omega)\\ 
        &=\dot Q_{\mathcal C\to\mathrm B_c}^{\mathrm{sb},\sigma} -\dot Q_{\mathrm B_c\to\mathcal C}^{\mathrm{th},\sigma}+P_{\mathrm{ref},D}.
    \end{split}
\end{equation}
The last term removes the drive-window reference contribution from
the full-spectrum thermal-reference current (see Supplemental Material). 
The sideband contribution yields
\begin{equation}
\begin{aligned}
 \dot Q_{\mathcal C\to\mathrm B_c}^{\mathrm{sb},\sigma}
 &=\int_{\bar D}\frac{d\omega}{2\pi}(\omega_c+\omega)
 \delta S^\Delta(\omega)\\
 &\simeq(\omega_d+\omega_m)J_-^{\sigma}
 +(\omega_d-\omega_m)J_+^{\sigma},
\end{aligned}
 \label{eq:filtered_cavity_heat}
\end{equation}
and represents a heat current,
since it is received by the background band at the KMS reference temperature $T_c$.
The net anti-Stokes and Stokes photon currents in
Eq.~\eqref{eq:filtered_cavity_heat} are
\begin{subequations}\label{eq:filtered_antistokes_current}
\begin{align}
 J_-^{\sigma}
 &=\int_D\frac{d\Omega}{2\pi}K(\Omega)\Delta n(\Omega)
 [n_m-n_{\mathrm{bg}}(\Omega+\omega_m)],\\
 J_+^{\sigma}
 &=\int_D\frac{d\Omega}{2\pi}K(\Omega-\omega_m)\Delta n(\Omega)
 [n_m+n_{\mathrm{bg}}(\Omega-\omega_m) +1],
\end{align}
\end{subequations}
with the scattering kernel
\begin{equation}
 K(\Omega)=g_0^2\kappa^2|\chi_c(\Omega)|^2
 |\chi_c(\Omega+\omega_m)|^2.
 \label{eq:filtered_scattering_kernel}
\end{equation}
These currents describe net emission in bands centered at $\omega_d+\omega_m$ and
$\omega_d-\omega_m$, respectively, above the equilibrium-background
contribution. Their integrals cover the full sideband widths and retain
the frequency dependence of the cavity response.
Since $\sigma$ is small compared with the optical sideband frequencies,
the photon-energy weights in the second line of
Eq.~\eqref{eq:filtered_cavity_heat} are approximated by their central
values $\omega_d+\omega_m$ and $\omega_d-\omega_m$.

We now turn to the second term on the right-hand side of
Eq.~\eqref{eq:filtered_current_decompositions}, which accounts for the
thermal-reference background current
$\dot Q_{\mathrm B_c\to\mathcal C}^{\mathrm{th},\sigma}$. 
Following Eq.~\eqref{eq:P_inout}, integrating the reference spectral correction over
the optical coupling band gives
\begin{equation}
\begin{aligned}
 \dot Q_{\mathrm B_c\to\mathcal C}^{\mathrm{th},\sigma}
 &=-\int\frac{d\omega}{2\pi}(\omega_c+\omega)
 \delta S^{\mathrm{KMS}}(\omega)\\
 &=\omega_m\gamma_{\mathrm{eq}}[n_c^b(\omega_m)-n_m].
\end{aligned}
 \label{eq:filtered_equilibrium_heat_balance}
\end{equation}
This reference calculation keeps the full Bose frequency dependence, so that
the current vanishes at $T_m=T_c$.

Combining the results given in Eqs.~\eqref{eq:filtered_mechanical_balance}, 
\eqref{eq:filtered_actual_source_power} and
\eqref{eq:filtered_current_decompositions}, we obtain the overall
stationary cavity balance,
\begin{equation}
 P_D
 +\dot Q_{\mathcal M\to\mathcal C}^{\sigma}
 -\dot Q_{\mathcal C\to\mathrm B_c}^{\sigma}=0.
 \label{eq:filtered_cavity_balance}
\end{equation}
With $P_D=\dot W_{\rm av}
+\dot Q^{D}_{\mathrm B_c\to\mathcal C}$, the depleted drive band contributes
the available work $\dot W_{\rm av}$ and the heat
$\dot Q^{D}_{\mathrm B_c\to\mathcal C}$, which leaves the cavity together with
the heat extracted from the mechanics as
$\dot Q_{\mathcal C\to\mathrm B_c}^{\sigma}$.
The input--output spectra, including 
drive depletion, anti-Stokes and Stokes scattering,
give the optical side of this balance,
$P_{\mathrm{out}}-P_{\mathrm{in}}=\omega_m[J_-^{\sigma}-J_+^{\sigma}]
-\dot Q_{\mathcal C\to\mathcal M}^{\mathrm{th},\sigma}$, which coincides with the
mechanical heat current $\dot Q_{\mathcal M\to\mathcal C}^{\sigma}$ of
Eq.~\eqref{eq:filtered_mechanical_balance} obtained from the phonon rates,
within the weak-coupling, narrow-mechanical-line approximation (see
Supplemental Material).

\paragraph{Comparison between coherent and filtered thermal driving}
The narrowband correspondence with coherent driving arises because, when the drive window is much narrower than $\kappa$,
the cavity responds nearly equally to all frequencies within it, so the
scattering strength is set by the total excess intracavity drive
population,
\begin{equation}
 n_{c,\mathrm{drive}}
 =\kappa\int_D\frac{d\Omega}{2\pi}
 |\chi_c(\Omega)|^2\Delta n(\Omega).
 \label{eq:filtered_intracavity_drive_population}
\end{equation}
For $\gamma_{\mathrm{eff}}\ll\sigma\ll\kappa,\omega_m$, the excess-noise-induced sideband
rates and depletion energy coincide with those of a coherent drive
with $|\alpha|^2=n_{c,\mathrm{drive}}$ and the same thermal background
(see Ref.~\cite{wang2024ground}). At fixed $n_{c,\mathrm{drive}}$,
the limit $\sigma\to0$ requires $\Delta n\to\infty$, i.e.,
$T_d\to\infty$, so that $1-T_c/T_d\to1$ and the available-work current from
the filtered drive tends to the work supplied by the coherent drive.
The limit is taken with $\sigma\gg\gamma_\mathrm{eff}$: for $\sigma\lesssim\gamma_\mathrm{eff}$ the noise varies slowly on the mechanical time scale, the rate description fails, and cooling is suppressed~\cite{wang2024ground}.

\begin{figure*}[htb!]
      \begin{overpic}[width=0.48\textwidth,percent]{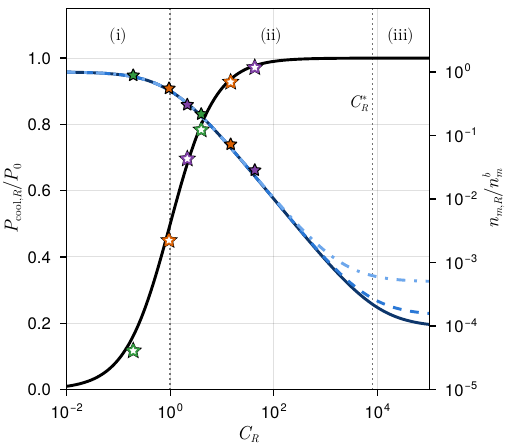}
        \put(10.95,88.3){\panellabel{(a)}}
      \end{overpic}\hfill
      \begin{overpic}[width=0.48\textwidth,percent]{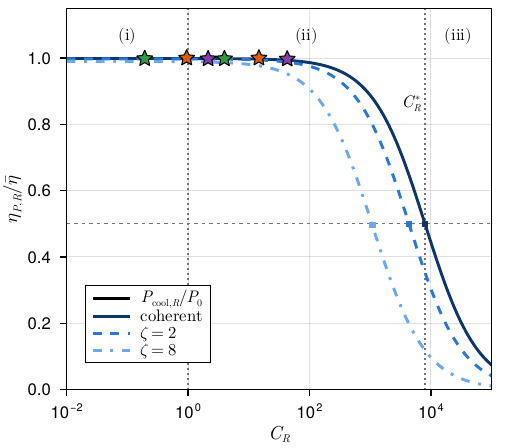}
        \put(10.95,88.3){\panellabel{(b)}}
      \end{overpic}
      \caption{Cooling power, mechanical population and cooling coefficient versus the cooperativity $C_R=\Gamma_R/\gamma$, for
        the coherent drive (solid) and the filtered drive with relative bandwidth $\zeta=\sigma/\kappa=2$ (dashed) and 8 (dash-dotted);
        the legend of (b) applies to both panels.
        (a) $P_{\mathrm{cool},R}/P_0$, with $P_0=\omega_m\gamma n_m^b$ the thermal load (black, left axis, the same for all drives) and $n_{m,R}/n_m^b$
        (right axis).
        (b) Cooling power per unit drive power, $\eta_{P,R}/\bar\eta$, with $\bar\eta=\omega_m/\omega_d$ the ideal anti-Stokes COP.
        Squares mark $C_R=C_R^*$, where $\eta_{P,R}=\bar\eta/2$ (dashed line), and dotted lines
        separate the regimes (i) $C_R\ll1$, (ii) $1\ll C_R\ll C_R^*$ and (iii) $C_R\gg C_R^*$.
        Stars: data of Refs.~\cite{teufel2011sideband} (orange), \cite{wang2024ground} (green) and
        \cite{chan2011laser} (purple), filled for $n_m/n_m^b$ and open for $P_{\mathrm{cool}}/P_0$; in
        (b), estimates from Eq.~\eqref{eq:cool_eta} with their own parameters (see Supplemental Material).
        Parameters: sideband parameter $\epsilon=\kappa/(4\omega_m)=0.025$, $n_m^b=10$,
        $n_c^b\simeq3.4\times10^{-4}$ and $\kappa/\gamma=10^6$; the axis ends at $C_R=0.1\,\kappa/\gamma$,
        to keep $\gamma_\mathrm{eff}\ll\kappa$.}
    \label{fig:4}
  \end{figure*}

We note that spectral filtering is essential to the cooling with a hot noise source
demonstrated in Ref.~\cite{wang2024ground}. An unfiltered equilibrium
source at $T_d>T_b$ would heat the mechanics.
Filtering instead confines
the added noise to the red sideband, favoring phonon-removing anti-Stokes
processes and allowing $n_{\mathrm{ba},\sigma}<n_m^b$ even for $T_d\gg T_b$.
Thus ``cooling by heating'' relies on the nonthermal spectral preparation,
rather than on the high source temperature alone.
Counting the full drive-band power as heat drawn from the source at
$T_d$ gives the equivalent description of an absorption refrigerator
operating between $T_m$, $T_c$ and $T_d$, 
with the same entropy production, Eq.~\eqref{eq:band_second_law}.
For positive optical damping and $n_{\mathrm{ba},\sigma}<n_m^b$, the resulting stationary temperature is
$T_m<T_b$, while finite Stokes scattering and background heat exchange
degrade the cooling (see Sec.~\ref{sec:cooling_efficiency}).

\section{Cooling efficiency and entropy}
\label{sec:cooling_efficiency}

In this section, the subscript $R=\mathrm{opt},\mathrm{th},\sigma$ denotes coherent,
unfiltered thermal, and filtered thermal driving, respectively.
For $R=\mathrm{opt},\sigma$, we neglect thermal-background conduction,
and $\Gamma_R$ and $n_{\mathrm{ba},R}$ denote the sideband rates alone, without
$\gamma_{\mathrm{eq}}$, as in Eq.~\eqref{eq:coherent_drive_dominated_heat_current}.

\paragraph{Cooling power}
The heat current drawn from the mechanical mode follows from the
stationary heat balance. For $\Gamma_R>0$, it can be written as
\begin{equation}
\begin{split}
 \dot Q_{\mathcal M\to\mathcal C}
 &=\omega_m\gamma\,(n_m^b-n_m)\\
 &=\frac{C_R}{1+C_R}\,P_0\Big(1-\frac{n_{\mathrm{ba},R}}{n_m^b}\Big),
\end{split}
 \label{eq:cool_power}
\end{equation}
by using the mechanical population
\begin{equation}
    n_m\equiv n_{m,R} = (n_m^b + C_R n_{\mathrm{ba},R})/(1+C_R).
    \label{Eq:mech_pop}
\end{equation}
Here, $P_0 = \omega_m \gamma n_m^b$, 
$C_R=\Gamma_R/\gamma$ is the cooperativity
and $n_{\mathrm{ba},R}$ represents the backaction-induced population,
$n_{\mathrm{ba},R}=n_c^b+(2n_c^b+1)\,n^{(0)}_{\mathrm{ba},R}$, where $n^{(0)}_{\mathrm{ba},R}$ is its value at $n_c^b=0$,
given by
Eqs.~\eqref{eq:coherent_explicit_parameters} and \eqref{eq:filtered_noise_occupation} 
for coherent and filtered driving, respectively.
For coherent and filtered driving, the cavity operates as a refrigerator.
The heat current extracted from the mechanics defines its cooling power,
$P_{\mathrm{cool},R}\equiv\dot Q_{\mathcal M\to\mathcal C}$.
For unfiltered driving at $T_c<T_b$, 
$\Gamma_{\mathrm{th}}=\gamma_{\mathrm{eq}}$ and
$n_{\mathrm{ba},\mathrm{th}}=n_c^b(\omega_m)$, and
Eq.~\eqref{eq:cool_power} describes passive heat conduction
from the mechanics, thermalized at $T_m$, to the optical bath,
so cooling power cannot be defined.

In what follows, $\epsilon=\kappa/(4\omega_m)$ is the sideband parameter and,
for the filtered drive, $\zeta=\sigma/\kappa$ the relative bandwidth.
For $n_m^b\gg1$ and negligible optical thermal occupation, 
three different regimes of cooling are identified and
separated by $C_R\simeq1$ and
$C_R^*=n_m^b/(2n^{(0)}_{\mathrm{ba},R})$:
\begin{itemize}
    \item[(i)] For $C_R\ll1$, the cooling power grows as $C_RP_0$, and
    $n_m$ stays close to $n_m^b$.
    \item[(ii)] For $1\ll C_R\ll C_R^*$, the cooling power approaches
    $P_0$, while $n_m\simeq n_m^b/C_R$ decreases.
    \item[(iii)] For $C_R\gg C_R^*$, $n_m$ approaches $n_{\mathrm{ba},R}$, and the
    cooling power remains close to its saturation value.
\end{itemize}
Figure~\ref{fig:4}(a) 
compares the mechanical population for coherent and filtered driving
of Eq.~\eqref{Eq:mech_pop} with the cooling power in the three regimes,
for $n_c^b$ of the order of $n^{(0)}_{\mathrm{ba},\mathrm{opt}}=\epsilon^2$. The backaction-induced population
$n_{\mathrm{ba},R}$ is lowest for the coherent drive and increases with $\zeta$
for the filtered drive. At fixed excess occupation $\Delta n$, widening
the drive window increases both $\Gamma_\sigma$ and
$n^{(0)}_{\mathrm{ba},\sigma}$. Near the sideband limit, this competition can
minimize $n_m$ at $\zeta\sim1$, as observed in
Ref.~\cite{wang2024ground} (see Supplemental Material).

\paragraph{Entropy production}
Our framework defined in Sec.~\ref{sec:frame}
gives the entropy production of the reservoirs 
exchanging energy with the oscillator
through Eq.~\eqref{eq:band_second_law}.
The cavity energy balance,
Eqs.~\eqref{eq:coherent_pump_assisted_balance} and
\eqref{eq:filtered_cavity_balance}, 
together with the free-energy current relative to $T_c$ in
Eq.~\eqref{eq:band_work}, 
yields (see Supplemental Material and Ref.~\cite{callen_thermodynamics_2006})
\begin{equation}
\begin{aligned}
 \dot\Sigma_{\mathcal C,R} = \frac{\dot{\mathcal F}_R}{T_c}
 -\dot Q_{\mathcal M\to\mathcal C}\left(\frac{1}{T_m}-\frac{1}{T_c}\right)\geq0.
\end{aligned}
 \label{eq:cool_entropy_general}
\end{equation}
For a coherent drive, $\dot{\mathcal F}_{\mathrm{opt}}=\dot W_{d\to\mathcal C}$
is the work supplied by the mean field. For a filtered drive,
$\dot{\mathcal F}_\sigma=\dot W_{\rm av}$ is the work available
from the depleted band relative to $T_c$.
Equation~\eqref{eq:cool_entropy_general} is Eq.~\eqref{eq:band_second_law} 
for the cavity, with the band $D$ at $T_d$, the band $B$ at $T_c$ and the 
mechanics at $T_m$.
Including the heat leak $\dot Q_{\mathrm B_m\to\mathcal M}$ from $\mathrm B_m$ into the
mechanical mode, the total entropy production
is given by $\dot\Sigma_R=\dot\Sigma_{\mathcal C}+\dot\Sigma_{\mathcal M}$, with
$\dot\Sigma_{\mathcal M}=\dot Q_{\mathrm B_m\to\mathcal M}(1/T_m-1/T_b)$.

For unfiltered driving, $\dot{\mathcal F}_{\mathrm{th}}=0$, and the total
entropy production reduces to
$\dot\Sigma=\dot Q_{\mathcal M\to\mathcal C}(1/T_c-1/T_b)\geq0$,
the heat conduction from $\mathrm B_m$ to $\mathrm B_c$ through the mechanics.

For coherent driving, resolving Eq.~\eqref{eq:cool_entropy_general} by
scattering channel (see Supplemental Material) gives
\begin{align}
 \dot\Sigma_{\mathcal C,\mathrm{opt}} &=J_-\Big(\frac{\omega_c}{T_c}-\frac{\omega_m}{T_m}\Big)
 +J_+\Big(\frac{\omega_d-\omega_m}{T_c}+\frac{\omega_m}{T_m}\Big)\nonumber\\
 &\quad+\dot Q_{\mathcal C\to\mathcal M}^{\mathrm{th}}\Big(\frac{1}{T_m}-\frac{1}{T_c}\Big).
 \label{eq:cool_entropy}
\end{align}

\paragraph{Cooling efficiency}
A measure of the cooling efficiency for 
the refrigerator under coherent and filtered driving
is given by $\eta_{P,R} = P_{\mathrm{cool},R}/P_{D,R}$,
i.e.,
its cooling power per unit power drawn from the drive, $P_{D,R}$.
We also define $\eta_{W,R}=P_{\mathrm{cool},R}/\dot{\mathcal F}_R$,
the cooling power per unit free-energy current.

For coherent driving $P_{D,\mathrm{opt}}=\dot W_{d\to\mathcal C}$,
and the coefficient represents the work-based COP
\begin{equation}
 \eta_{P,\mathrm{opt}}\equiv \eta_{W,\mathrm{opt}} = 
 \dfrac{P_{\mathrm{cool},\mathrm{opt}}}{\dot W_{d\to\mathcal C}}
 \leq\eta_{C,\mathrm{opt}},
 \label{eq:cool_carnot}
\end{equation}
where $\eta_{C,\mathrm{opt}} = \eta_C = T_m/(T_c-T_m)$ is the Carnot COP between $T_m$ and $T_c$.
This bound follows from the condition $\dot\Sigma_{\mathcal C}\geq 0$
from Eq.~\eqref{eq:cool_entropy_general},
with equality only for reversible operation.

For filtered driving, the coefficient is given by the
cooling power per unit power $P_D$ drawn from the drive band,
\begin{equation}
 \eta_{P,\sigma} =\dfrac{P_{\mathrm{cool},\sigma}}{P_D}
 \leq\eta_{C,\sigma},
 \label{eq:filtered_source_carnot}
\end{equation}
where the bound $\eta_{C,\sigma} = (1 - T_c/T_d)\eta_C$
follows from $\dot\Sigma_{\mathcal C}\geq0$ and
Eq.~\eqref{eq:filtered_consumed_free_energy} (see Supplemental Material). 
This is also the bound of an absorption
refrigerator~\cite{kosloff2013quantum}, 
where the factor $1-T_c/T_d$ 
in $\eta_{C,\sigma}$ makes
the second law of the filtered refrigerator tighter per unit drive
power. For equal cooling power and equal depleted energy,
$P_D=\dot W_{d\to\mathcal C}$, as in the
narrowband limit, it follows that $\eta_{P,\sigma}=\eta_{P,\mathrm{opt}}$, while
$\dot\Sigma_{\mathcal C,\sigma}=\dot\Sigma_{\mathcal C,\mathrm{opt}}
-P_D/T_d$. This means that the entropy $P_D/T_d$ supplied by the drive band
brings the same cooling coefficient closer to its bound, which is lower, i.e.,
$\eta_{C,\sigma}<\eta_{C,\mathrm{opt}}$.

\begin{figure}[tb]
    \centering
    \includegraphics[width=\columnwidth]{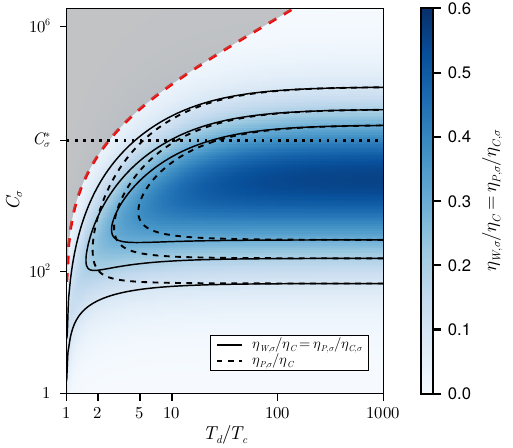}
    \caption{Cooling per unit available work over its Carnot bound,
    $\eta_{W,\sigma}/\eta_C=\eta_{P,\sigma}/\eta_{C,\sigma}$, with $\eta_C=T_m/(T_c-T_m)$ and $\eta_{C,\sigma}=(1-T_c/T_d)\,\eta_C$ (color and solid contours), and cooling
    per unit drive power, $\eta_{P,\sigma}/\eta_C$ (dashed contours), at the levels 0.1, 0.2 and
    0.3, for the filtered drive versus $T_d/T_c$ and the cooperativity $C_\sigma=\Gamma_\sigma/\gamma$. The dotted line marks
    $C_\sigma^*=n_m^b/(2n^{(0)}_{\mathrm{ba},\sigma})$, with $n^{(0)}_{\mathrm{ba},\sigma}$ the backaction-induced population at $n_c^b=0$; grey, bounded by the red dashed line: $g_0>0.1\,\kappa$.
    Parameters: sideband parameter $\epsilon=\kappa/(4\omega_m)=0.05$, relative bandwidth
    $\zeta=\sigma/\kappa=2$, $\omega_c/\omega_m=500$, $k_BT_c/\hbar\omega_c=1/4$, $T_b=T_c$ and
    mechanical quality factor $Q_m=\omega_m/\gamma=10^9$.}
    \label{fig:6}
\end{figure}

For the filtered drive, the COP per unit available work is
$\eta_{W,\sigma} = 
P_{\mathrm{cool},\sigma}/\dot W_{\rm av}=
\eta_{P,\sigma} / (1-T_c/T_d)$,
and has the same Carnot bound as the coherent drive.
For $T_d\gg T_c$, the coefficient $\eta_{P,\sigma}$ approaches the COP
$\eta_{W,\sigma}$, and 
$\eta_{C,\sigma} \to\eta_C$, 
consistent with the narrowband limit in which the filtered drive becomes
equivalent to a work source; for $T_d$ of a few $T_c$ the two coefficients differ markedly (Fig.~\ref{fig:6}).

\begin{figure*}[htb!]
    \centering
    \begin{overpic}[width=0.48\textwidth,percent]{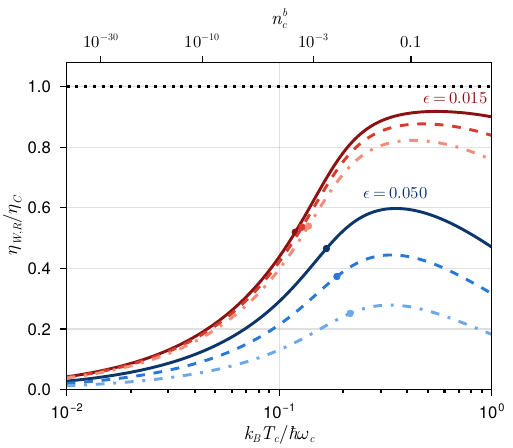}
      \put(10.95,77.75){\panellabel{(a)}}
    \end{overpic}\hfill
    \begin{overpic}[width=0.48\textwidth,percent]{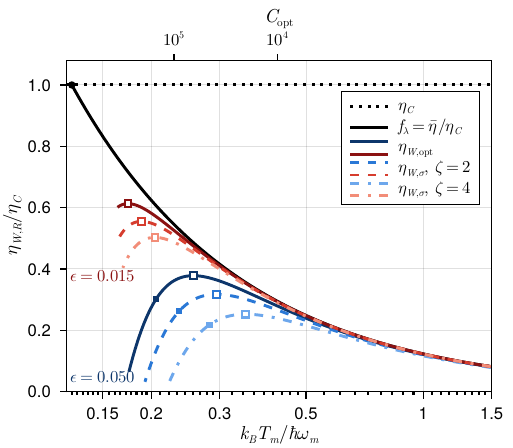}
      \put(10.95,78.15){\panellabel{(b)}}
    \end{overpic}
    \caption{Cooling per unit free-energy current over its Carnot bound, $\eta_{W,R}/\eta_C$, with $\eta_C=T_m/(T_c-T_m)$,
    for the coherent drive (solid) and the filtered drive with relative bandwidth $\zeta=\sigma/\kappa=2$ (dashed) and 4
    (dash-dotted), at sideband parameter $\epsilon=\kappa/(4\omega_m)=0.050$ (blue) and 0.015 (red); the dotted line marks the Carnot
    bound, and the legend in (b) applies to both panels.
    (a) Ratio versus $k_BT_c/\hbar\omega_c$ (top axis: $n_c^b$) at cooperativity $C_R=\Gamma_R/\gamma=10^5$; dots mark
    $n_c^b=n^{(0)}_{\mathrm{ba},R}$.
    (b) Ratio versus $k_BT_m/\hbar\omega_m$ as $C_R$ increases, at $k_BT_c/\hbar\omega_c=1/8$ (top
    axis: $C_{\mathrm{opt}}$ of the coherent drive at $\epsilon=0.050$). The black line is the
    entropy factor $f_\lambda=\bar\eta/\eta_C$, with $\bar\eta=\omega_m/\omega_d$ the ideal anti-Stokes COP, equal to one at $n_m=n_c^b$ (filled circle); filled
    squares mark $C_R=C_R^*$, with $C_R^*=n_m^b/(2n^{(0)}_{\mathrm{ba},R})$ and $n^{(0)}_{\mathrm{ba},R}$ the backaction-induced population at $n_c^b=0$, at $\epsilon=0.050$, open squares the maximum of the ratio.
    Thermal-background conduction and the drive-band correction
    $P_{\mathrm{ref},D}$ are neglected, and $T_d\gg T_c$.
    Parameters: $n_m^b=10^3$, $\omega_m/\omega_c=2\times10^{-3}$ and mechanical quality factor
    $Q_m=\omega_m/\gamma=10^8$; the curves end at $C_R=0.1\,\kappa/\gamma$, to keep
    $\gamma_\mathrm{eff}\ll\kappa$.}
    \label{fig:5}
\end{figure*}

Neglecting thermal-background conduction and $P_{\mathrm{ref},D}$ for the filtered drive, 
and
substituting the expressions of cooling power and drive energy depleted by scattering,
the coefficients in Eqs.~\eqref{eq:cool_carnot}--\eqref{eq:filtered_source_carnot} 
become (see Supplemental Material)
\begin{equation}
 \eta_{P,R}
 =\bar\eta\,\frac{n_m-n_{\mathrm{ba},R}}{n_m-n_{\mathrm{ba},R}+2n^{(0)}_{\mathrm{ba},R}\big(n_m+n_c^b+1\big)}.
 \label{eq:cool_eta}
\end{equation}
The ratio $\bar\eta=\omega_m/\omega_d$ represents the ideal COP
set by the anti-Stokes energy balance in
Eq.~\eqref{eq:coherent_ideal_energy_currents}.
From Eq.~\eqref{eq:cool_eta}, we see that Stokes scattering lowers this
ratio for both drives through the term proportional to
$n^{(0)}_{\mathrm{ba},R}$.

The coefficient $\eta_{P,R}$ is close
to $\bar\eta$ for $C_R\ll C_R^*$, and it reaches
$\eta_{P,R}\simeq\bar\eta/2$ at its own $C_R=C_R^*$ (Fig.~\ref{fig:4}(b)).
In regime (iii), further increasing the drive produces nearly
compensating increases in Stokes heating and anti-Stokes cooling.
 Since the drive energy depleted by scattering continues
to grow, the coefficient decreases as
$\eta_{P,R}\simeq\bar\eta\,C_R^*/C_R$ (Fig.~\ref{fig:4}(b)).
Since a finite bandwidth raises $n^{(0)}_{\mathrm{ba},R}$, it lowers $C_R^*=n_m^b/(2n^{(0)}_{\mathrm{ba},R})$, and
$\eta_{P,\sigma}$ drops at smaller cooperativities than for coherent driving (Fig.~\ref{fig:4}(b)).

At fixed $C_R$,
the distance of the COPs $\eta_{W,R}$ from their Carnot bound
$\eta_C$ is set by the reference temperature $T_c$ of the optical bath (Fig.~\ref{fig:5}(a)).
For coherent driving, the ratio between the COP and its Carnot bound can be
seen as the interplay of two factors,
$\eta_{W,\mathrm{opt}}/\eta_C=f_{\mathrm S,\mathrm{opt}}f_{\lambda,\mathrm{opt}}$.
The expression of the first factor, the Stokes factor
$f_{\mathrm S,R}=\eta_{P,R}/\bar\eta$, follows 
from Eq.~\eqref{eq:cool_eta}.
The second factor, the entropy factor
$f_{\lambda,R}=\bar\eta/\eta_C\simeq \lambda_m/\lambda_c$,
with $\lambda_i = \omega_i/(k_B T_i)$ as the entropy per quantum of
subsystem $i$, indicates the entropy removed from the mechanics 
per anti-Stokes event over the
entropy delivered to $\mathrm B_c$ (see Supplemental Material).
It depends on the drive only through $n_m$, and it is the same for
all drives at fixed $n_m$ (black line in Fig.~\ref{fig:5}(b)). 
Raising $T_c$ 
increases both factors,
since it increases $f_{\lambda,R}$ by lowering $\lambda_c$ towards $\lambda_m$,
and $f_{\mathrm S,R}$ grows once $n_c^b$ becomes comparable
with $n^{(0)}_{\mathrm{ba},R}$.
At the largest $T_c$, thermal photons
raise $n_{\mathrm{ba},R}$ and the ratio decreases again (see Fig.~\ref{fig:5}(a)).
For coherent driving, reversibility requires both factors to approach
unity: no Stokes scattering, and the same entropy per quantum on the two
sides of the anti-Stokes conversion, $n_m\to n_c^b$.
At the selected operating points from Refs.~\cite{teufel2011sideband,wang2024ground,chan2011laser},
the estimated Stokes factors $\eta_{P,R}/\bar\eta$ are close to one
(Fig.~\ref{fig:4}(b)), indicating small Stokes losses.
For coherent driving $\eta_{W,\mathrm{opt}}=\eta_{P,\mathrm{opt}}$.
For the noise-driven points we use the hot-source limit $T_d\gg T_c$,
in which $\eta_{W,\sigma}\simeq\eta_{P,\sigma}$.
The estimated COP per unit free-energy current remains far below $\eta_C$,
since for $k_BT_c\ll\hbar\omega_c$ each quantum delivered to $\mathrm B_c$
carries much more entropy than the phonon removed from the mechanics.

A smaller
$\epsilon$ favors both conditions and brings the refrigeration process closer to reversibility,
since it suppresses Stokes scattering and lowers
$n_{\mathrm{ba},R}$ (see Fig.~\ref{fig:5}). For filtered driving,
the same factors enter
$\eta_{W,\sigma}/\eta_C=f_{\mathrm S,\sigma}f_{\lambda,\sigma}/(1-T_c/T_d)$,
where the last factor is close to one here.
It can be shown (see Supplemental Material) that, at fixed $C_R$,
finite drive bandwidth corresponds to an effective sideband parameter
$\epsilon_\mathrm{eff}(\zeta)=\epsilon\sqrt{\zeta/\arctan\zeta}$.
Therefore, a finite bandwidth acts as a larger
effective sideband parameter, increasing $n^{(0)}_{\mathrm{ba},R}$ and
lowering the COP $\eta_{W,\sigma}$ and $C_R^*$ (see Fig.~\ref{fig:5}).
From the same figure, it can be seen that, at fixed $n_m$, 
the ratios $\eta_{W,R}/\eta_C$ decrease with
both $\epsilon$ and $\zeta$,
since both raise $n^{(0)}_{\mathrm{ba},R}$ in Eq.~\eqref{eq:cool_eta}.

At fixed $T_c$, increasing $C_R$ lowers $T_m$ and hence the Carnot bounds:
Figure~\ref{fig:5}(b) compares the ratios $\eta_{W,R}/\eta_C$ as functions of $T_m$.
At large $C_R$, Stokes scattering also lowers $\eta_{W,R}$ as $n_m$
approaches $n_{\mathrm{ba},R}$. The different dependences of $\eta_{W,R}$ and of $\eta_C$ on $C_R$ set the cooperativity that
maximizes their ratio. Approaching the Carnot COP at this optimum
requires good sideband resolution and sufficient thermal occupation of
the optical bath. In this regime, thermal-background conduction can
also matter.

\section{Conclusions
\label{sec:conclusion}}
We have developed a spectral framework for resolving the energy exchanged
with stationary physical baths, within weak coupling, into heat and available work.
This approach requires no time-dependent Hamiltonian, since it
is built on the stationary spectra of the baths,
which for propagating fields are given by measurable input and output spectra.
Decomposing such
spectra into an equilibrium KMS reference and a nonequilibrium residual
contribution separates the equilibrium background from the nonthermal
resource, while the ratio between emission and absorption
defines a spectral temperature at each frequency. The reference temperature
sets the energy assigned to the entropy current as heat. The remaining
free-energy current gives the work available relative to that reference.
The heat and free-energy currents depend on the reference temperature fixed by the KMS condition,
whereas the entropy production does not.

Applied to optomechanics, this framework describes sideband cooling
with the cavity as the working medium, the mechanics as the cold
reservoir and the optical background as the hot reservoir.
For coherent and filtered drives, the bath spectrum violates the KMS condition
set by the optical background. Coherent pump depletion supplies pure work.
For a filtered thermal drive, the source and background maintain a
temperature difference, and the drive-band temperature sets the fraction
of the depleted power available as work relative to the background.
An unfiltered and KMS-preserving 
thermal input instead produces pure heat conduction.
Spectral filtering, which creates the residual component, is therefore
essential to cooling with a source much hotter than the mechanical bath.

The power drawn from the mechanics
approaches the thermal load of the mechanical bath for small backaction-induced population.
Increasing the cooperativity yields progressively less cooling per
unit drive power, since Stokes and compensating anti-Stokes scattering
keep consuming the drive. Narrowband filtered noise reproduces the coherent drive
rates at matched intracavity population, whereas a finite bandwidth acts
as a larger effective sideband parameter and lowers the cooling
coefficient. Approaching the Carnot bound requires negligible Stokes
scattering and vanishing net entropy production per anti-Stokes event.
For a coherent drive, the optical background receives the entropy removed
from the mechanics in a reversible event. For a filtered drive, it must
also receive the entropy removed from the hot drive band.
For the filtered drive, the cooling per unit
power supplied by the drive has a bound lower than in the coherent case,
which approaches the Carnot COP per unit available work
for high temperatures of the noise source.

The physical cost of preparing the nonthermal field, which depends on the
apparatus, is not included here, since it cannot be
inferred from a change of spectral reference alone. Future work could extend the
analysis beyond weak coupling, phase-insensitive Gaussian baths, 
and separated scattering bands, and
apply it to other systems driven by engineered noise.

\begin{acknowledgments}
    This work was supported by the QuantERA projects MQsens and QM3L through
    Research Council of Norway grants 333937 and 365395, respectively. MQsens
    was funded under QuantERA II, supported by the European Union's Horizon
    2020 programme. QM3L was funded under QuantERA III, co-funded by the
    European Commission.
\end{acknowledgments}

\bibliographystyle{apsrev}
\bibliography{Draft_19_Aug2026Zotero,Draft_02_Dec2026_refs}

\begin{thebibliography}{15}%
\makeatletter
\providecommand \@ifxundefined [1]{%
 \@ifx{#1\undefined}
}%
\providecommand \@ifnum [1]{%
 \ifnum #1\expandafter \@firstoftwo
 \else \expandafter \@secondoftwo
 \fi
}%
\providecommand \@ifx [1]{%
 \ifx #1\expandafter \@firstoftwo
 \else \expandafter \@secondoftwo
 \fi
}%
\providecommand \natexlab [1]{#1}%
\providecommand \enquote  [1]{``#1''}%
\providecommand \bibnamefont  [1]{#1}%
\providecommand \bibfnamefont [1]{#1}%
\providecommand \citenamefont [1]{#1}%
\providecommand \href@noop [0]{\@secondoftwo}%
\providecommand \href [0]{\begingroup \@sanitize@url \@href}%
\providecommand \@href[1]{\@@startlink{#1}\@@href}%
\providecommand \@@href[1]{\endgroup#1\@@endlink}%
\providecommand \@sanitize@url [0]{\catcode `\\12\catcode `\$12\catcode
  `\&12\catcode `\#12\catcode `\^12\catcode `\_12\catcode `\%12\relax}%
\providecommand \@@startlink[1]{}%
\providecommand \@@endlink[0]{}%
\providecommand \url  [0]{\begingroup\@sanitize@url \@url }%
\providecommand \@url [1]{\endgroup\@href {#1}{\urlprefix }}%
\providecommand \urlprefix  [0]{URL }%
\providecommand \Eprint [0]{\href }%
\providecommand \doibase [0]{https://doi.org/}%
\providecommand \selectlanguage [0]{\@gobble}%
\providecommand \bibinfo  [0]{\@secondoftwo}%
\providecommand \bibfield  [0]{\@secondoftwo}%
\providecommand \translation [1]{[#1]}%
\providecommand \BibitemOpen [0]{}%
\providecommand \bibitemStop [0]{}%
\providecommand \bibitemNoStop [0]{.\EOS\space}%
\providecommand \EOS [0]{\spacefactor3000\relax}%
\providecommand \BibitemShut  [1]{\csname bibitem#1\endcsname}%
\let\auto@bib@innerbib\@empty
\bibitem [{\citenamefont {Breuer}\ and\ \citenamefont
  {Petruccione}(2002)}]{breuer2002theory}%
  \BibitemOpen
  \bibfield  {author} {\bibinfo {author} {\bibfnamefont {H.-P.}\ \bibnamefont
  {Breuer}}\ and\ \bibinfo {author} {\bibfnamefont {F.}~\bibnamefont
  {Petruccione}},\ }\href@noop {} {\emph {\bibinfo {title} {The Theory of Open
  Quantum Systems}}}\ (\bibinfo  {publisher} {Oxford University Press},\
  \bibinfo {year} {2002})\BibitemShut {NoStop}%
\bibitem [{\citenamefont {Schnakenberg}(1976)}]{schnakenberg_network_1976}%
  \BibitemOpen
  \bibfield  {author} {\bibinfo {author} {\bibfnamefont {J.}~\bibnamefont
  {Schnakenberg}},\ }\href {https://doi.org/10.1103/RevModPhys.48.571}
  {\bibfield  {journal} {\bibinfo  {journal} {Rev. Mod. Phys.}\ }\textbf
  {\bibinfo {volume} {48}},\ \bibinfo {pages} {571} (\bibinfo {year}
  {1976})}\BibitemShut {NoStop}%
\bibitem [{\citenamefont {Esposito}\ and\ \citenamefont {Van~den
  Broeck}(2011)}]{esposito2011second}%
  \BibitemOpen
  \bibfield  {author} {\bibinfo {author} {\bibfnamefont {M.}~\bibnamefont
  {Esposito}}\ and\ \bibinfo {author} {\bibfnamefont {C.}~\bibnamefont {Van~den
  Broeck}},\ }\href@noop {} {\bibfield  {journal} {\bibinfo  {journal} {EPL}\
  }\textbf {\bibinfo {volume} {95}},\ \bibinfo {pages} {40004} (\bibinfo {year}
  {2011})}\BibitemShut {NoStop}%
\bibitem [{\citenamefont {Skrzypczyk}\ \emph {et~al.}(2014)\citenamefont
  {Skrzypczyk}, \citenamefont {Short},\ and\ \citenamefont
  {Popescu}}]{skrzypczyk2014work}%
  \BibitemOpen
  \bibfield  {author} {\bibinfo {author} {\bibfnamefont {P.}~\bibnamefont
  {Skrzypczyk}}, \bibinfo {author} {\bibfnamefont {A.~J.}\ \bibnamefont
  {Short}},\ and\ \bibinfo {author} {\bibfnamefont {S.}~\bibnamefont
  {Popescu}},\ }\href@noop {} {\bibfield  {journal} {\bibinfo  {journal} {Nat.
  Commun.}\ }\textbf {\bibinfo {volume} {5}},\ \bibinfo {pages} {4185}
  (\bibinfo {year} {2014})}\BibitemShut {NoStop}%
\bibitem [{\citenamefont {Strasberg}\ \emph {et~al.}(2017)\citenamefont
  {Strasberg}, \citenamefont {Schaller}, \citenamefont {Brandes},\ and\
  \citenamefont {Esposito}}]{strasberg2017quantum}%
  \BibitemOpen
  \bibfield  {author} {\bibinfo {author} {\bibfnamefont {P.}~\bibnamefont
  {Strasberg}}, \bibinfo {author} {\bibfnamefont {G.}~\bibnamefont {Schaller}},
  \bibinfo {author} {\bibfnamefont {T.}~\bibnamefont {Brandes}},\ and\ \bibinfo
  {author} {\bibfnamefont {M.}~\bibnamefont {Esposito}},\ }\href@noop {}
  {\bibfield  {journal} {\bibinfo  {journal} {Phys. Rev. X}\ }\textbf {\bibinfo
  {volume} {7}},\ \bibinfo {pages} {021003} (\bibinfo {year}
  {2017})}\BibitemShut {NoStop}%
\bibitem [{\citenamefont {Clerk}\ \emph {et~al.}(2010)\citenamefont {Clerk},
  \citenamefont {Devoret}, \citenamefont {Girvin}, \citenamefont {Marquardt},\
  and\ \citenamefont {Schoelkopf}}]{clerkIntroductionQuantumNoise2010}%
  \BibitemOpen
  \bibfield  {author} {\bibinfo {author} {\bibfnamefont {A.~A.}\ \bibnamefont
  {Clerk}}, \bibinfo {author} {\bibfnamefont {M.~H.}\ \bibnamefont {Devoret}},
  \bibinfo {author} {\bibfnamefont {S.~M.}\ \bibnamefont {Girvin}}, \bibinfo
  {author} {\bibfnamefont {F.}~\bibnamefont {Marquardt}},\ and\ \bibinfo
  {author} {\bibfnamefont {R.~J.}\ \bibnamefont {Schoelkopf}},\ }\href
  {https://doi.org/10.1103/RevModPhys.82.1155} {\bibfield  {journal} {\bibinfo
  {journal} {Rev. Mod. Phys.}\ }\textbf {\bibinfo {volume} {82}},\ \bibinfo
  {pages} {1155} (\bibinfo {year} {2010})}\BibitemShut {NoStop}%
\bibitem [{\citenamefont {Marquardt}\ \emph {et~al.}(2008)\citenamefont
  {Marquardt}, \citenamefont {Clerk},\ and\ \citenamefont
  {Girvin}}]{marquardtQuantumTheoryOptomechanical2008}%
  \BibitemOpen
  \bibfield  {author} {\bibinfo {author} {\bibfnamefont {F.}~\bibnamefont
  {Marquardt}}, \bibinfo {author} {\bibfnamefont {A.}~\bibnamefont {Clerk}},\
  and\ \bibinfo {author} {\bibfnamefont {S.}~\bibnamefont {Girvin}},\ }\href
  {https://doi.org/10.1080/09500340802454971} {\bibfield  {journal} {\bibinfo
  {journal} {Journal of Modern Optics}\ }\textbf {\bibinfo {volume} {55}},\
  \bibinfo {pages} {3329} (\bibinfo {year} {2008})}\BibitemShut {NoStop}%
\bibitem [{\citenamefont {Gardiner}\ and\ \citenamefont
  {Zoller}(2004)}]{gardiner2004quantum}%
  \BibitemOpen
  \bibfield  {author} {\bibinfo {author} {\bibfnamefont {C.}~\bibnamefont
  {Gardiner}}\ and\ \bibinfo {author} {\bibfnamefont {P.}~\bibnamefont
  {Zoller}},\ }\href@noop {} {\emph {\bibinfo {title} {Quantum Noise: {A}
  Handbook of {M}arkovian and Non-{M}arkovian Quantum Stochastic Methods with
  Applications to Quantum Optics}}}\ (\bibinfo  {publisher} {Springer},\
  \bibinfo {year} {2004})\BibitemShut {NoStop}%
\bibitem [{\citenamefont {Strasberg}(2022)}]{strasberg2022quantum}%
  \BibitemOpen
  \bibfield  {author} {\bibinfo {author} {\bibfnamefont {P.}~\bibnamefont
  {Strasberg}},\ }\href@noop {} {\emph {\bibinfo {title} {Quantum Stochastic
  Thermodynamics: {F}oundations and Selected Applications}}}\ (\bibinfo
  {publisher} {Oxford University Press},\ \bibinfo {year} {2022})\BibitemShut
  {NoStop}%
\bibitem [{\citenamefont {Bowen}\ and\ \citenamefont
  {Milburn}(2015)}]{bowen2015quantum}%
  \BibitemOpen
  \bibfield  {author} {\bibinfo {author} {\bibfnamefont {W.~P.}\ \bibnamefont
  {Bowen}}\ and\ \bibinfo {author} {\bibfnamefont {G.~J.}\ \bibnamefont
  {Milburn}},\ }\href@noop {} {\emph {\bibinfo {title} {Quantum
  Optomechanics}}}\ (\bibinfo  {publisher} {CRC Press},\ \bibinfo {year}
  {2015})\BibitemShut {NoStop}%
\bibitem [{\citenamefont {Wang}\ \emph {et~al.}(2024)\citenamefont {Wang},
  \citenamefont {Banniard}, \citenamefont {B{\o}rkje}, \citenamefont {Massel},
  \citenamefont {Mercier~de L{\'e}pinay},\ and\ \citenamefont
  {Sillanp{\"a}{\"a}}}]{wang2024ground}%
  \BibitemOpen
  \bibfield  {author} {\bibinfo {author} {\bibfnamefont {C.}~\bibnamefont
  {Wang}}, \bibinfo {author} {\bibfnamefont {L.}~\bibnamefont {Banniard}},
  \bibinfo {author} {\bibfnamefont {K.}~\bibnamefont {B{\o}rkje}}, \bibinfo
  {author} {\bibfnamefont {F.}~\bibnamefont {Massel}}, \bibinfo {author}
  {\bibfnamefont {L.}~\bibnamefont {Mercier~de L{\'e}pinay}},\ and\ \bibinfo
  {author} {\bibfnamefont {M.~A.}\ \bibnamefont {Sillanp{\"a}{\"a}}},\
  }\href@noop {} {\bibfield  {journal} {\bibinfo  {journal} {Nat. Commun.}\
  }\textbf {\bibinfo {volume} {15}},\ \bibinfo {pages} {7395} (\bibinfo {year}
  {2024})}\BibitemShut {NoStop}%
\bibitem [{\citenamefont {Kosloff}(2013)}]{kosloff2013quantum}%
  \BibitemOpen
  \bibfield  {author} {\bibinfo {author} {\bibfnamefont {R.}~\bibnamefont
  {Kosloff}},\ }\href@noop {} {\bibfield  {journal} {\bibinfo  {journal}
  {Entropy}\ }\textbf {\bibinfo {volume} {15}},\ \bibinfo {pages} {2100}
  (\bibinfo {year} {2013})}\BibitemShut {NoStop}%
\bibitem [{\citenamefont {Callen}(2006)}]{callen_thermodynamics_2006}%
  \BibitemOpen
  \bibfield  {author} {\bibinfo {author} {\bibfnamefont {H.~B.}\ \bibnamefont
  {Callen}},\ }\href@noop {} {\emph {\bibinfo {title} {Thermodynamics and an
  {{Introduction}} to {{Thermostatistics}}}}}\ (\bibinfo  {publisher} {John
  Wiley \& Sons},\ \bibinfo {year} {2006})\BibitemShut {NoStop}%
\bibitem [{\citenamefont {Teufel}\ \emph {et~al.}(2011)\citenamefont {Teufel},
  \citenamefont {Donner}, \citenamefont {Li}, \citenamefont {Harlow},
  \citenamefont {Allman}, \citenamefont {Cicak}, \citenamefont {Sirois},
  \citenamefont {Whittaker}, \citenamefont {Lehnert},\ and\ \citenamefont
  {Simmonds}}]{teufel2011sideband}%
  \BibitemOpen
  \bibfield  {author} {\bibinfo {author} {\bibfnamefont {J.~D.}\ \bibnamefont
  {Teufel}}, \bibinfo {author} {\bibfnamefont {T.}~\bibnamefont {Donner}},
  \bibinfo {author} {\bibfnamefont {D.}~\bibnamefont {Li}}, \bibinfo {author}
  {\bibfnamefont {J.~W.}\ \bibnamefont {Harlow}}, \bibinfo {author}
  {\bibfnamefont {M.}~\bibnamefont {Allman}}, \bibinfo {author} {\bibfnamefont
  {K.}~\bibnamefont {Cicak}}, \bibinfo {author} {\bibfnamefont {A.~J.}\
  \bibnamefont {Sirois}}, \bibinfo {author} {\bibfnamefont {J.~D.}\
  \bibnamefont {Whittaker}}, \bibinfo {author} {\bibfnamefont {K.~W.}\
  \bibnamefont {Lehnert}},\ and\ \bibinfo {author} {\bibfnamefont {R.~W.}\
  \bibnamefont {Simmonds}},\ }\href@noop {} {\bibfield  {journal} {\bibinfo
  {journal} {Nature}\ }\textbf {\bibinfo {volume} {475}},\ \bibinfo {pages}
  {359} (\bibinfo {year} {2011})}\BibitemShut {NoStop}%
\bibitem [{\citenamefont {Chan}\ \emph {et~al.}(2011)\citenamefont {Chan},
  \citenamefont {Mayer~Alegre}, \citenamefont {Safavi-Naeini}, \citenamefont
  {Hill}, \citenamefont {Krause}, \citenamefont {Gr{\"o}blacher}, \citenamefont
  {Aspelmeyer},\ and\ \citenamefont {Painter}}]{chan2011laser}%
  \BibitemOpen
  \bibfield  {author} {\bibinfo {author} {\bibfnamefont {J.}~\bibnamefont
  {Chan}}, \bibinfo {author} {\bibfnamefont {T.~P.}\ \bibnamefont
  {Mayer~Alegre}}, \bibinfo {author} {\bibfnamefont {A.~H.}\ \bibnamefont
  {Safavi-Naeini}}, \bibinfo {author} {\bibfnamefont {J.~T.}\ \bibnamefont
  {Hill}}, \bibinfo {author} {\bibfnamefont {A.}~\bibnamefont {Krause}},
  \bibinfo {author} {\bibfnamefont {S.}~\bibnamefont {Gr{\"o}blacher}},
  \bibinfo {author} {\bibfnamefont {M.}~\bibnamefont {Aspelmeyer}},\ and\
  \bibinfo {author} {\bibfnamefont {O.}~\bibnamefont {Painter}},\ }\href
  {https://doi.org/10.1038/nature10461} {\bibfield  {journal} {\bibinfo
  {journal} {Nature}\ }\textbf {\bibinfo {volume} {478}},\ \bibinfo {pages}
  {89} (\bibinfo {year} {2011})}\BibitemShut {NoStop}%
\end{thebibliography}%


\begin{thebibliography}{44}
\expandafter\ifx\csname natexlab\endcsname\relax\def\natexlab#1{#1}\fi
\expandafter\ifx\csname bibnamefont\endcsname\relax
  \def\bibnamefont#1{#1}\fi
\expandafter\ifx\csname bibfnamefont\endcsname\relax
  \def\bibfnamefont#1{#1}\fi
\expandafter\ifx\csname citenamefont\endcsname\relax
  \def\citenamefont#1{#1}\fi
\expandafter\ifx\csname url\endcsname\relax
  \def\url#1{\texttt{#1}}\fi
\expandafter\ifx\csname urlprefix\endcsname\relax\def\urlprefix{URL }\fi
\providecommand{\bibinfo}[2]{#2}
\providecommand{\eprint}[2][]{\url{#2}}

\bibitem[{\citenamefont{Callen}(2006)}]{callen_thermodynamics_2006}
\bibinfo{author}{\bibfnamefont{H.~B.} \bibnamefont{Callen}},
  \emph{\bibinfo{title}{Thermodynamics and an {{Introduction}} to
  {{Thermostatistics}}}} (\bibinfo{publisher}{John Wiley \& Sons},
  \bibinfo{year}{2006}).

\bibitem[{\citenamefont{Batalh{\~a}o et~al.}(2018)\citenamefont{Batalh{\~a}o,
  Gherardini, Santos, Landi, and Paternostro}}]{batalhao2019characterizing}
\bibinfo{author}{\bibfnamefont{T.~B.} \bibnamefont{Batalh{\~a}o}},
  \bibinfo{author}{\bibfnamefont{S.}~\bibnamefont{Gherardini}},
  \bibinfo{author}{\bibfnamefont{J.~P.} \bibnamefont{Santos}},
  \bibinfo{author}{\bibfnamefont{G.~T.} \bibnamefont{Landi}}, \bibnamefont{and}
  \bibinfo{author}{\bibfnamefont{M.}~\bibnamefont{Paternostro}}, in
  \emph{\bibinfo{booktitle}{Thermodynamics in the Quantum Regime: Fundamental
  Aspects and New Directions}} (\bibinfo{publisher}{Springer},
  \bibinfo{year}{2018}), pp. \bibinfo{pages}{395--410}.

\bibitem[{\citenamefont{Binder et~al.}(2018)\citenamefont{Binder, Correa,
  Gogolin, Anders, and Adesso}}]{binder2018thermodynamics}
\bibinfo{editor}{\bibfnamefont{F.}~\bibnamefont{Binder}},
  \bibinfo{editor}{\bibfnamefont{L.~A.} \bibnamefont{Correa}},
  \bibinfo{editor}{\bibfnamefont{C.}~\bibnamefont{Gogolin}},
  \bibinfo{editor}{\bibfnamefont{J.}~\bibnamefont{Anders}}, \bibnamefont{and}
  \bibinfo{editor}{\bibfnamefont{G.}~\bibnamefont{Adesso}}, eds.,
  \emph{\bibinfo{title}{Thermodynamics in the Quantum Regime: {F}undamental
  Aspects and New Directions}}, vol. \bibinfo{volume}{195} of
  \emph{\bibinfo{series}{Fundamental Theories of Physics}}
  (\bibinfo{publisher}{Springer}, \bibinfo{year}{2018}).

\bibitem[{\citenamefont{Dhar}(2008)}]{dhar2008heat}
\bibinfo{author}{\bibfnamefont{A.}~\bibnamefont{Dhar}}, \bibinfo{journal}{Adv.
  Phys.} \textbf{\bibinfo{volume}{57}}, \bibinfo{pages}{457}
  (\bibinfo{year}{2008}).

\bibitem[{\citenamefont{Yang et~al.}(2020)\citenamefont{Yang, Wei, Sheng, and
  Wu}}]{yangPhononHeatTransport2020}
\bibinfo{author}{\bibfnamefont{C.}~\bibnamefont{Yang}},
  \bibinfo{author}{\bibfnamefont{X.}~\bibnamefont{Wei}},
  \bibinfo{author}{\bibfnamefont{J.}~\bibnamefont{Sheng}}, \bibnamefont{and}
  \bibinfo{author}{\bibfnamefont{H.}~\bibnamefont{Wu}}, \bibinfo{journal}{Nat.
  Commun.} \textbf{\bibinfo{volume}{11}}, \bibinfo{pages}{4656}
  (\bibinfo{year}{2020}).

\bibitem[{\citenamefont{Skrzypczyk et~al.}(2014)\citenamefont{Skrzypczyk,
  Short, and Popescu}}]{skrzypczyk2014work}
\bibinfo{author}{\bibfnamefont{P.}~\bibnamefont{Skrzypczyk}},
  \bibinfo{author}{\bibfnamefont{A.~J.} \bibnamefont{Short}}, \bibnamefont{and}
  \bibinfo{author}{\bibfnamefont{S.}~\bibnamefont{Popescu}},
  \bibinfo{journal}{Nat. Commun.} \textbf{\bibinfo{volume}{5}},
  \bibinfo{pages}{4185} (\bibinfo{year}{2014}).

\bibitem[{\citenamefont{Ahmadi et~al.}(2023)\citenamefont{Ahmadi, Salimi, and
  Khorashad}}]{ahmadi2023contribution}
\bibinfo{author}{\bibfnamefont{B.}~\bibnamefont{Ahmadi}},
  \bibinfo{author}{\bibfnamefont{S.}~\bibnamefont{Salimi}}, \bibnamefont{and}
  \bibinfo{author}{\bibfnamefont{A.}~\bibnamefont{Khorashad}},
  \bibinfo{journal}{Sci. Rep.} \textbf{\bibinfo{volume}{13}},
  \bibinfo{pages}{160} (\bibinfo{year}{2023}).

\bibitem[{\citenamefont{Talkner and H{\"a}nggi}(2020)}]{talkner2020colloquium}
\bibinfo{author}{\bibfnamefont{P.}~\bibnamefont{Talkner}} \bibnamefont{and}
  \bibinfo{author}{\bibfnamefont{P.}~\bibnamefont{H{\"a}nggi}},
  \bibinfo{journal}{Rev. Mod. Phys.} \textbf{\bibinfo{volume}{92}},
  \bibinfo{pages}{041002} (\bibinfo{year}{2020}).

\bibitem[{\citenamefont{Peliti and Pigolotti}(2021)}]{peliti2021stochastic}
\bibinfo{author}{\bibfnamefont{L.}~\bibnamefont{Peliti}} \bibnamefont{and}
  \bibinfo{author}{\bibfnamefont{S.}~\bibnamefont{Pigolotti}},
  \emph{\bibinfo{title}{Stochastic Thermodynamics: {A}n Introduction}}
  (\bibinfo{publisher}{Princeton University Press}, \bibinfo{year}{2021}).

\bibitem[{\citenamefont{Vinjanampathy and
  Anders}(2016)}]{vinjanampathy2016quantum}
\bibinfo{author}{\bibfnamefont{S.}~\bibnamefont{Vinjanampathy}}
  \bibnamefont{and} \bibinfo{author}{\bibfnamefont{J.}~\bibnamefont{Anders}},
  \bibinfo{journal}{Contemp. Phys.} \textbf{\bibinfo{volume}{57}},
  \bibinfo{pages}{545} (\bibinfo{year}{2016}).

\bibitem[{\citenamefont{Giazotto et~al.}(2006)\citenamefont{Giazotto,
  Heikkil{\"a}, Luukanen, Savin, and Pekola}}]{giazotto2006opportunities}
\bibinfo{author}{\bibfnamefont{F.}~\bibnamefont{Giazotto}},
  \bibinfo{author}{\bibfnamefont{T.~T.} \bibnamefont{Heikkil{\"a}}},
  \bibinfo{author}{\bibfnamefont{A.}~\bibnamefont{Luukanen}},
  \bibinfo{author}{\bibfnamefont{A.~M.} \bibnamefont{Savin}}, \bibnamefont{and}
  \bibinfo{author}{\bibfnamefont{J.~P.} \bibnamefont{Pekola}},
  \bibinfo{journal}{Rev. Mod. Phys.} \textbf{\bibinfo{volume}{78}},
  \bibinfo{pages}{217} (\bibinfo{year}{2006}).

\bibitem[{\citenamefont{Millen and Xuereb}(2016)}]{millen2016perspective}
\bibinfo{author}{\bibfnamefont{J.}~\bibnamefont{Millen}} \bibnamefont{and}
  \bibinfo{author}{\bibfnamefont{A.}~\bibnamefont{Xuereb}},
  \bibinfo{journal}{New J. Phys.} \textbf{\bibinfo{volume}{18}},
  \bibinfo{pages}{011002} (\bibinfo{year}{2016}).

\bibitem[{\citenamefont{Strasberg}(2022)}]{strasberg2022quantum}
\bibinfo{author}{\bibfnamefont{P.}~\bibnamefont{Strasberg}},
  \emph{\bibinfo{title}{Quantum Stochastic Thermodynamics: {F}oundations and
  Selected Applications}} (\bibinfo{publisher}{Oxford University Press},
  \bibinfo{year}{2022}).

\bibitem[{\citenamefont{Deffner and
  Campbell}(2019)}]{deffnerQuantumThermodynamicsIntroduction2019}
\bibinfo{author}{\bibfnamefont{S.}~\bibnamefont{Deffner}} \bibnamefont{and}
  \bibinfo{author}{\bibfnamefont{S.}~\bibnamefont{Campbell}},
  \emph{\bibinfo{title}{{Quantum Thermodynamics: An Introduction to the
  Thermodynamics of Quantum Information}}} (\bibinfo{year}{2019}),
  \eprint{arXiv:1907.01596}.

\bibitem[{\citenamefont{De~Chiara et~al.}(2018)\citenamefont{De~Chiara, Landi,
  Hewgill, Reid, Ferraro, Roncaglia, and Antezza}}]{de2018reconciliation}
\bibinfo{author}{\bibfnamefont{G.}~\bibnamefont{De~Chiara}},
  \bibinfo{author}{\bibfnamefont{G.}~\bibnamefont{Landi}},
  \bibinfo{author}{\bibfnamefont{A.}~\bibnamefont{Hewgill}},
  \bibinfo{author}{\bibfnamefont{B.}~\bibnamefont{Reid}},
  \bibinfo{author}{\bibfnamefont{A.}~\bibnamefont{Ferraro}},
  \bibinfo{author}{\bibfnamefont{A.~J.} \bibnamefont{Roncaglia}},
  \bibnamefont{and} \bibinfo{author}{\bibfnamefont{M.}~\bibnamefont{Antezza}},
  \bibinfo{journal}{New J. Phys.} \textbf{\bibinfo{volume}{20}},
  \bibinfo{pages}{113024} (\bibinfo{year}{2018}).

\bibitem[{\citenamefont{Vaaranta et~al.}(2026)\citenamefont{Vaaranta, Cattaneo,
  {Muratore-Ginanneschi}, and Pekola}}]{vaaranta_heat_2026}
\bibinfo{author}{\bibfnamefont{A.}~\bibnamefont{Vaaranta}},
  \bibinfo{author}{\bibfnamefont{M.}~\bibnamefont{Cattaneo}},
  \bibinfo{author}{\bibfnamefont{P.}~\bibnamefont{{Muratore-Ginanneschi}}},
  \bibnamefont{and} \bibinfo{author}{\bibfnamefont{J.}~\bibnamefont{Pekola}},
  \emph{\bibinfo{title}{{Heat Flow through the Quantum Heat Valve Coupled to
  Ohmic Baths via a Master Equation Approach}}} (\bibinfo{year}{2026}),
  \eprint{arXiv:2602.19908}.

\bibitem[{\citenamefont{Weber et~al.}(2023)\citenamefont{Weber, Huelga, and
  Plenio}}]{weber_thermodynamic_2023}
\bibinfo{author}{\bibfnamefont{R.}~\bibnamefont{Weber}},
  \bibinfo{author}{\bibfnamefont{S.~F.} \bibnamefont{Huelga}},
  \bibnamefont{and} \bibinfo{author}{\bibfnamefont{M.~B.}
  \bibnamefont{Plenio}}, \emph{\bibinfo{title}{The {{Thermodynamic Costs}} of
  {{Pure Dephasing}} in {{Quantum Heat Engines}}: {{Quasistatic Efficiency}} at
  {{Finite Power}}}} (\bibinfo{year}{2023}), \eprint{arXiv:2312.05375}.

\bibitem[{\citenamefont{Barra}(2015)}]{barra2015thermodynamic}
\bibinfo{author}{\bibfnamefont{F.}~\bibnamefont{Barra}}, \bibinfo{journal}{Sci.
  Rep.} \textbf{\bibinfo{volume}{5}}, \bibinfo{pages}{14873}
  (\bibinfo{year}{2015}).

\bibitem[{\citenamefont{Yuge et~al.}(2017)\citenamefont{Yuge, Yamaguchi, and
  Ogawa}}]{yuge2017radiation}
\bibinfo{author}{\bibfnamefont{T.}~\bibnamefont{Yuge}},
  \bibinfo{author}{\bibfnamefont{M.}~\bibnamefont{Yamaguchi}},
  \bibnamefont{and} \bibinfo{author}{\bibfnamefont{T.}~\bibnamefont{Ogawa}},
  \bibinfo{journal}{Phys. Rev. E} \textbf{\bibinfo{volume}{95}},
  \bibinfo{pages}{022119} (\bibinfo{year}{2017}).

\bibitem[{\citenamefont{Strasberg et~al.}(2017)\citenamefont{Strasberg,
  Schaller, Brandes, and Esposito}}]{strasberg2017quantum}
\bibinfo{author}{\bibfnamefont{P.}~\bibnamefont{Strasberg}},
  \bibinfo{author}{\bibfnamefont{G.}~\bibnamefont{Schaller}},
  \bibinfo{author}{\bibfnamefont{T.}~\bibnamefont{Brandes}}, \bibnamefont{and}
  \bibinfo{author}{\bibfnamefont{M.}~\bibnamefont{Esposito}},
  \bibinfo{journal}{Phys. Rev. X} \textbf{\bibinfo{volume}{7}},
  \bibinfo{pages}{021003} (\bibinfo{year}{2017}).

\bibitem[{\citenamefont{Haag et~al.}(1967)\citenamefont{Haag, Hugenholtz, and
  Winnink}}]{haag1967equilibrium}
\bibinfo{author}{\bibfnamefont{R.}~\bibnamefont{Haag}},
  \bibinfo{author}{\bibfnamefont{N.~M.} \bibnamefont{Hugenholtz}},
  \bibnamefont{and} \bibinfo{author}{\bibfnamefont{M.}~\bibnamefont{Winnink}},
  \bibinfo{journal}{Commun. Math. Phys.} \textbf{\bibinfo{volume}{5}},
  \bibinfo{pages}{215} (\bibinfo{year}{1967}).

\bibitem[{\citenamefont{Breuer and Petruccione}(2002)}]{breuer2002theory}
\bibinfo{author}{\bibfnamefont{H.-P.} \bibnamefont{Breuer}} \bibnamefont{and}
  \bibinfo{author}{\bibfnamefont{F.}~\bibnamefont{Petruccione}},
  \emph{\bibinfo{title}{The Theory of Open Quantum Systems}}
  (\bibinfo{publisher}{Oxford University Press}, \bibinfo{year}{2002}).

\bibitem[{\citenamefont{Alicki and
  Gelbwaser-Klimovsky}(2015)}]{alicki2015nonequilibrium}
\bibinfo{author}{\bibfnamefont{R.}~\bibnamefont{Alicki}} \bibnamefont{and}
  \bibinfo{author}{\bibfnamefont{D.}~\bibnamefont{Gelbwaser-Klimovsky}},
  \bibinfo{journal}{New J. Phys.} \textbf{\bibinfo{volume}{17}},
  \bibinfo{pages}{115012} (\bibinfo{year}{2015}).

\bibitem[{\citenamefont{Deghi and Bustos-Mar{\'u}n}(2020)}]{deghi2020entropy}
\bibinfo{author}{\bibfnamefont{S.~E.} \bibnamefont{Deghi}} \bibnamefont{and}
  \bibinfo{author}{\bibfnamefont{R.~A.} \bibnamefont{Bustos-Mar{\'u}n}},
  \bibinfo{journal}{Phys. Rev. B} \textbf{\bibinfo{volume}{102}},
  \bibinfo{pages}{045415} (\bibinfo{year}{2020}).

\bibitem[{\citenamefont{Walls and Milburn}(2008)}]{walls2008quantum}
\bibinfo{author}{\bibfnamefont{D.}~\bibnamefont{Walls}} \bibnamefont{and}
  \bibinfo{author}{\bibfnamefont{G.~J.} \bibnamefont{Milburn}}, in
  \emph{\bibinfo{booktitle}{Quantum Optics}} (\bibinfo{publisher}{Springer},
  \bibinfo{year}{2008}), pp. \bibinfo{pages}{307--346}.

\bibitem[{\citenamefont{Aspelmeyer et~al.}(2010)\citenamefont{Aspelmeyer,
  Gr{\"o}blacher, Hammerer, and Kiesel}}]{aspelmeyer2010quantum}
\bibinfo{author}{\bibfnamefont{M.}~\bibnamefont{Aspelmeyer}},
  \bibinfo{author}{\bibfnamefont{S.}~\bibnamefont{Gr{\"o}blacher}},
  \bibinfo{author}{\bibfnamefont{K.}~\bibnamefont{Hammerer}}, \bibnamefont{and}
  \bibinfo{author}{\bibfnamefont{N.}~\bibnamefont{Kiesel}},
  \bibinfo{journal}{J. Opt. Soc. Am. B} \textbf{\bibinfo{volume}{27}},
  \bibinfo{pages}{A189} (\bibinfo{year}{2010}).

\bibitem[{\citenamefont{Teufel et~al.}(2011)\citenamefont{Teufel, Donner, Li,
  Harlow, Allman, Cicak, Sirois, Whittaker, Lehnert, and
  Simmonds}}]{teufel2011sideband}
\bibinfo{author}{\bibfnamefont{J.~D.} \bibnamefont{Teufel}},
  \bibinfo{author}{\bibfnamefont{T.}~\bibnamefont{Donner}},
  \bibinfo{author}{\bibfnamefont{D.}~\bibnamefont{Li}},
  \bibinfo{author}{\bibfnamefont{J.~W.} \bibnamefont{Harlow}},
  \bibinfo{author}{\bibfnamefont{M.}~\bibnamefont{Allman}},
  \bibinfo{author}{\bibfnamefont{K.}~\bibnamefont{Cicak}},
  \bibinfo{author}{\bibfnamefont{A.~J.} \bibnamefont{Sirois}},
  \bibinfo{author}{\bibfnamefont{J.~D.} \bibnamefont{Whittaker}},
  \bibinfo{author}{\bibfnamefont{K.~W.} \bibnamefont{Lehnert}},
  \bibnamefont{and} \bibinfo{author}{\bibfnamefont{R.~W.}
  \bibnamefont{Simmonds}}, \bibinfo{journal}{Nature}
  \textbf{\bibinfo{volume}{475}}, \bibinfo{pages}{359} (\bibinfo{year}{2011}).

\bibitem[{\citenamefont{Genes et~al.}(2008)\citenamefont{Genes, Vitali,
  Tombesi, Gigan, and Aspelmeyer}}]{genes2008ground}
\bibinfo{author}{\bibfnamefont{C.}~\bibnamefont{Genes}},
  \bibinfo{author}{\bibfnamefont{D.}~\bibnamefont{Vitali}},
  \bibinfo{author}{\bibfnamefont{P.}~\bibnamefont{Tombesi}},
  \bibinfo{author}{\bibfnamefont{S.}~\bibnamefont{Gigan}}, \bibnamefont{and}
  \bibinfo{author}{\bibfnamefont{M.}~\bibnamefont{Aspelmeyer}},
  \bibinfo{journal}{Phys. Rev. A} \textbf{\bibinfo{volume}{77}},
  \bibinfo{pages}{033804} (\bibinfo{year}{2008}).

\bibitem[{\citenamefont{Pirkkalainen et~al.}(2015)\citenamefont{Pirkkalainen,
  Damsk{\"a}gg, Brandt, Massel, and
  Sillanp{\"a}{\"a}}}]{pirkkalainen2015squeezing}
\bibinfo{author}{\bibfnamefont{J.-M.} \bibnamefont{Pirkkalainen}},
  \bibinfo{author}{\bibfnamefont{E.}~\bibnamefont{Damsk{\"a}gg}},
  \bibinfo{author}{\bibfnamefont{M.}~\bibnamefont{Brandt}},
  \bibinfo{author}{\bibfnamefont{F.}~\bibnamefont{Massel}}, \bibnamefont{and}
  \bibinfo{author}{\bibfnamefont{M.~A.} \bibnamefont{Sillanp{\"a}{\"a}}},
  \bibinfo{journal}{Phys. Rev. Lett.} \textbf{\bibinfo{volume}{115}},
  \bibinfo{pages}{243601} (\bibinfo{year}{2015}).

\bibitem[{\citenamefont{Massel et~al.}(2011)\citenamefont{Massel, Heikkil{\"a},
  Pirkkalainen, Cho, Saloniemi, Hakonen, and
  Sillanp{\"a}{\"a}}}]{massel2011microwave}
\bibinfo{author}{\bibfnamefont{F.}~\bibnamefont{Massel}},
  \bibinfo{author}{\bibfnamefont{T.~T.} \bibnamefont{Heikkil{\"a}}},
  \bibinfo{author}{\bibfnamefont{J.-M.} \bibnamefont{Pirkkalainen}},
  \bibinfo{author}{\bibfnamefont{S.-U.} \bibnamefont{Cho}},
  \bibinfo{author}{\bibfnamefont{H.}~\bibnamefont{Saloniemi}},
  \bibinfo{author}{\bibfnamefont{P.~J.} \bibnamefont{Hakonen}},
  \bibnamefont{and} \bibinfo{author}{\bibfnamefont{M.~A.}
  \bibnamefont{Sillanp{\"a}{\"a}}}, \bibinfo{journal}{Nature}
  \textbf{\bibinfo{volume}{480}}, \bibinfo{pages}{351} (\bibinfo{year}{2011}).

\bibitem[{\citenamefont{Wang et~al.}(2014)\citenamefont{Wang, Huang, Lai, and
  Grebogi}}]{wang2014nonlinear}
\bibinfo{author}{\bibfnamefont{G.}~\bibnamefont{Wang}},
  \bibinfo{author}{\bibfnamefont{L.}~\bibnamefont{Huang}},
  \bibinfo{author}{\bibfnamefont{Y.-C.} \bibnamefont{Lai}}, \bibnamefont{and}
  \bibinfo{author}{\bibfnamefont{C.}~\bibnamefont{Grebogi}},
  \bibinfo{journal}{Phys. Rev. Lett.} \textbf{\bibinfo{volume}{112}},
  \bibinfo{pages}{110406} (\bibinfo{year}{2014}).

\bibitem[{\citenamefont{Ockeloen-Korppi
  et~al.}(2018)\citenamefont{Ockeloen-Korppi, Damsk{\"a}gg, Pirkkalainen,
  Asjad, Clerk, Massel, Woolley, and
  Sillanp{\"a}{\"a}}}]{ockeloen2018stabilized}
\bibinfo{author}{\bibfnamefont{C.}~\bibnamefont{Ockeloen-Korppi}},
  \bibinfo{author}{\bibfnamefont{E.}~\bibnamefont{Damsk{\"a}gg}},
  \bibinfo{author}{\bibfnamefont{J.-M.} \bibnamefont{Pirkkalainen}},
  \bibinfo{author}{\bibfnamefont{M.}~\bibnamefont{Asjad}},
  \bibinfo{author}{\bibfnamefont{A.}~\bibnamefont{Clerk}},
  \bibinfo{author}{\bibfnamefont{F.}~\bibnamefont{Massel}},
  \bibinfo{author}{\bibfnamefont{M.}~\bibnamefont{Woolley}}, \bibnamefont{and}
  \bibinfo{author}{\bibfnamefont{M.}~\bibnamefont{Sillanp{\"a}{\"a}}},
  \bibinfo{journal}{Nature} \textbf{\bibinfo{volume}{556}},
  \bibinfo{pages}{478} (\bibinfo{year}{2018}).

\bibitem[{\citenamefont{Marquardt et~al.}(2007)\citenamefont{Marquardt, Chen,
  Clerk, and Girvin}}]{marquardt2007quantum}
\bibinfo{author}{\bibfnamefont{F.}~\bibnamefont{Marquardt}},
  \bibinfo{author}{\bibfnamefont{J.~P.} \bibnamefont{Chen}},
  \bibinfo{author}{\bibfnamefont{A.~A.} \bibnamefont{Clerk}}, \bibnamefont{and}
  \bibinfo{author}{\bibfnamefont{S.}~\bibnamefont{Girvin}},
  \bibinfo{journal}{Phys. Rev. Lett.} \textbf{\bibinfo{volume}{99}},
  \bibinfo{pages}{093902} (\bibinfo{year}{2007}).

\bibitem[{\citenamefont{Aspelmeyer et~al.}(2014)\citenamefont{Aspelmeyer,
  Kippenberg, and Marquardt}}]{aspelmeyerCavityOptomechanics2014}
\bibinfo{author}{\bibfnamefont{M.}~\bibnamefont{Aspelmeyer}},
  \bibinfo{author}{\bibfnamefont{T.~J.} \bibnamefont{Kippenberg}},
  \bibnamefont{and}
  \bibinfo{author}{\bibfnamefont{F.}~\bibnamefont{Marquardt}},
  \bibinfo{journal}{Rev. Mod. Phys.} \textbf{\bibinfo{volume}{86}},
  \bibinfo{pages}{1391} (\bibinfo{year}{2014}).

\bibitem[{\citenamefont{Bowen and Milburn}(2015)}]{bowen2015quantum}
\bibinfo{author}{\bibfnamefont{W.~P.} \bibnamefont{Bowen}} \bibnamefont{and}
  \bibinfo{author}{\bibfnamefont{G.~J.} \bibnamefont{Milburn}},
  \emph{\bibinfo{title}{Quantum Optomechanics}} (\bibinfo{publisher}{CRC
  Press}, \bibinfo{year}{2015}).

\bibitem[{\citenamefont{Monsel et~al.}(2021)\citenamefont{Monsel, Dashti,
  Kini~Manjeshwar, Eriksson, Ernbrink, Olsson, Torneus, Wieczorek, and
  Splettstoesser}}]{monsel2021heatvalve}
\bibinfo{author}{\bibfnamefont{J.}~\bibnamefont{Monsel}},
  \bibinfo{author}{\bibfnamefont{N.}~\bibnamefont{Dashti}},
  \bibinfo{author}{\bibfnamefont{S.}~\bibnamefont{Kini~Manjeshwar}},
  \bibinfo{author}{\bibfnamefont{J.}~\bibnamefont{Eriksson}},
  \bibinfo{author}{\bibfnamefont{H.}~\bibnamefont{Ernbrink}},
  \bibinfo{author}{\bibfnamefont{E.}~\bibnamefont{Olsson}},
  \bibinfo{author}{\bibfnamefont{E.}~\bibnamefont{Torneus}},
  \bibinfo{author}{\bibfnamefont{W.}~\bibnamefont{Wieczorek}},
  \bibnamefont{and}
  \bibinfo{author}{\bibfnamefont{J.}~\bibnamefont{Splettstoesser}},
  \bibinfo{journal}{Phys. Rev. A} \textbf{\bibinfo{volume}{103}},
  \bibinfo{pages}{063519} (\bibinfo{year}{2021}).

\bibitem[{\citenamefont{Mari and Eisert}(2012)}]{mari2012cooling}
\bibinfo{author}{\bibfnamefont{A.}~\bibnamefont{Mari}} \bibnamefont{and}
  \bibinfo{author}{\bibfnamefont{J.}~\bibnamefont{Eisert}},
  \bibinfo{journal}{Phys. Rev. Lett.} \textbf{\bibinfo{volume}{108}},
  \bibinfo{pages}{120602} (\bibinfo{year}{2012}).

\bibitem[{\citenamefont{Wang et~al.}(2024)\citenamefont{Wang, Banniard,
  B{\o}rkje, Massel, Mercier~de L{\'e}pinay, and
  Sillanp{\"a}{\"a}}}]{wang2024ground}
\bibinfo{author}{\bibfnamefont{C.}~\bibnamefont{Wang}},
  \bibinfo{author}{\bibfnamefont{L.}~\bibnamefont{Banniard}},
  \bibinfo{author}{\bibfnamefont{K.}~\bibnamefont{B{\o}rkje}},
  \bibinfo{author}{\bibfnamefont{F.}~\bibnamefont{Massel}},
  \bibinfo{author}{\bibfnamefont{L.}~\bibnamefont{Mercier~de L{\'e}pinay}},
  \bibnamefont{and} \bibinfo{author}{\bibfnamefont{M.~A.}
  \bibnamefont{Sillanp{\"a}{\"a}}}, \bibinfo{journal}{Nat. Commun.}
  \textbf{\bibinfo{volume}{15}}, \bibinfo{pages}{7395} (\bibinfo{year}{2024}).

\bibitem[{\citenamefont{Kosloff}(2013)}]{kosloff2013quantum}
\bibinfo{author}{\bibfnamefont{R.}~\bibnamefont{Kosloff}},
  \bibinfo{journal}{Entropy} \textbf{\bibinfo{volume}{15}},
  \bibinfo{pages}{2100} (\bibinfo{year}{2013}).

\bibitem[{\citenamefont{Clerk et~al.}(2010)\citenamefont{Clerk, Devoret,
  Girvin, Marquardt, and Schoelkopf}}]{clerkIntroductionQuantumNoise2010}
\bibinfo{author}{\bibfnamefont{A.~A.} \bibnamefont{Clerk}},
  \bibinfo{author}{\bibfnamefont{M.~H.} \bibnamefont{Devoret}},
  \bibinfo{author}{\bibfnamefont{S.~M.} \bibnamefont{Girvin}},
  \bibinfo{author}{\bibfnamefont{F.}~\bibnamefont{Marquardt}},
  \bibnamefont{and} \bibinfo{author}{\bibfnamefont{R.~J.}
  \bibnamefont{Schoelkopf}}, \bibinfo{journal}{Rev. Mod. Phys.}
  \textbf{\bibinfo{volume}{82}}, \bibinfo{pages}{1155} (\bibinfo{year}{2010}).

\bibitem[{\citenamefont{Schnakenberg}(1976)}]{schnakenberg_network_1976}
\bibinfo{author}{\bibfnamefont{J.}~\bibnamefont{Schnakenberg}},
  \bibinfo{journal}{Rev. Mod. Phys.} \textbf{\bibinfo{volume}{48}},
  \bibinfo{pages}{571} (\bibinfo{year}{1976}).

\bibitem[{\citenamefont{Esposito and Van~den
  Broeck}(2011)}]{esposito2011second}
\bibinfo{author}{\bibfnamefont{M.}~\bibnamefont{Esposito}} \bibnamefont{and}
  \bibinfo{author}{\bibfnamefont{C.}~\bibnamefont{Van~den Broeck}},
  \bibinfo{journal}{EPL} \textbf{\bibinfo{volume}{95}}, \bibinfo{pages}{40004}
  (\bibinfo{year}{2011}).

\bibitem[{\citenamefont{Gardiner and Zoller}(2004)}]{gardiner2004quantum}
\bibinfo{author}{\bibfnamefont{C.}~\bibnamefont{Gardiner}} \bibnamefont{and}
  \bibinfo{author}{\bibfnamefont{P.}~\bibnamefont{Zoller}},
  \emph{\bibinfo{title}{Quantum Noise: {A} Handbook of {M}arkovian and
  Non-{M}arkovian Quantum Stochastic Methods with Applications to Quantum
  Optics}} (\bibinfo{publisher}{Springer}, \bibinfo{year}{2004}).

\bibitem[{\citenamefont{Chan et~al.}(2011)\citenamefont{Chan, Mayer~Alegre,
  Safavi-Naeini, Hill, Krause, Gr{\"o}blacher, Aspelmeyer, and
  Painter}}]{chan2011laser}
\bibinfo{author}{\bibfnamefont{J.}~\bibnamefont{Chan}},
  \bibinfo{author}{\bibfnamefont{T.~P.} \bibnamefont{Mayer~Alegre}},
  \bibinfo{author}{\bibfnamefont{A.~H.} \bibnamefont{Safavi-Naeini}},
  \bibinfo{author}{\bibfnamefont{J.~T.} \bibnamefont{Hill}},
  \bibinfo{author}{\bibfnamefont{A.}~\bibnamefont{Krause}},
  \bibinfo{author}{\bibfnamefont{S.}~\bibnamefont{Gr{\"o}blacher}},
  \bibinfo{author}{\bibfnamefont{M.}~\bibnamefont{Aspelmeyer}},
  \bibnamefont{and} \bibinfo{author}{\bibfnamefont{O.}~\bibnamefont{Painter}},
  \bibinfo{journal}{Nature} \textbf{\bibinfo{volume}{478}}, \bibinfo{pages}{89}
  (\bibinfo{year}{2011}).

\end{thebibliography}
\end{document}


\title{Supplemental Material for\\
``Heat and work in cavity optomechanics''}

\author{Davide Stirpe}
\affiliation{Department of Science and Industry Systems, University of South-Eastern Norway, PO Box 235, Kongsberg, Norway}
\author{Francesco Massel}
\affiliation{Department of Science and Industry Systems, University of South-Eastern Norway, PO Box 235, Kongsberg, Norway}
\affiliation{Department of Physics, University of Oslo, Oslo N-0316, Norway}
\email{francesco.massel@usn.no}
\maketitle

\tableofcontents

\section{Conventions}
We use $\hbar=1$, keep $k_B$ explicit and write $\beta_i=(k_BT_i)^{-1}$. The Fourier transform is
\begin{equation}
    A(\omega)=\int_{-\infty}^{+\infty}dt\,e^{i\omega t}A(t),\qquad
    A(t)=\int_{-\infty}^{+\infty}\frac{d\omega}{2\pi}\,e^{-i\omega t}A(\omega),
    \label{Eq:Fourier}
\end{equation}
and $A^\dagger(\omega)$ denotes the transform of $A^\dagger(t)$, so that $[A(\omega)]^\dagger=A^\dagger(-\omega)$.
For stationary operators we define the correlation functions and the unsymmetrized spectra
\begin{equation}
    C_{AB}(\tau)=\braket{A(\tau)B(0)},\qquad
    S_{AB}(\omega)=\int_{-\infty}^{+\infty}d\tau\,e^{i\omega\tau}C_{AB}(\tau).
    \label{Eq:spectrumdef}
\end{equation}
For stationary operators $A$ and $B$, the two definitions give
\begin{equation}
    \braket{A(\omega)B(\omega')} = 2\pi\,\delta(\omega+\omega')\,S_{AB}(\omega).
\end{equation}

Positive frequency corresponds to absorption of energy by the environment and negative frequency to emission. For two functions $f,g$ with transforms $\tilde f(\omega)=\int d\tau\,e^{i\omega\tau}f(\tau)$, $\tilde g(\omega)$, one has
\begin{equation}
    \int_{-\infty}^{+\infty}d\tau\,f(\tau)g(\tau)=\int_{-\infty}^{+\infty}\frac{d\omega}{2\pi}\,\tilde f(\omega)\,\tilde g(-\omega).
    \label{Eq:Parseval}
\end{equation}

\section{Framework}

\subsection{Dynamical framework \label{Sec:DynamicalFramework}}
Here, we derive the power exchanged between an oscillator and its baths from their spectra.

\paragraph{Model and approximations}
The total Hamiltonian is
\begin{equation}
    H=H_S+H_E+H_\mathrm{int},\qquad
    H_S=\omega_0a^\dagger a,\qquad
    H_\mathrm{int} = \sum_iH_{\mathrm{int},i}, \qquad
    H_{\mathrm{int},i}=-A_i(a,a^\dagger)B_i,
    \label{Eq:Hamiltonian}
\end{equation}
where $a$ and $\omega_0$ are the annihilation operator and the frequency of the oscillator, 
$H_E=\sum_iH_{E,i}$ is the Hamiltonian of the baths, $A_i(a,a^\dagger)\equiv A_i$ is a Hermitian operator of the oscillator and $B_i$ a Hermitian operator of bath $i$, so that $[A_i,B_i]=0$. 
We use the following conditions:
\begin{description}
    \item[{\raisebox{2\baselineskip}[0pt][0pt]{\hypertarget{cond:A}{}}(A)}] Weak coupling: results to second order in the bath operators $B_i$.
    \item[{\raisebox{2\baselineskip}[0pt][0pt]{\hypertarget{cond:B}{}}(B)}] Born approximation: $\rho_0=\rho_S\otimes\left[\bigotimes_i\rho_i\right]$, with each bath stationary under its own Hamiltonian, $[\rho_i,H_{E,i}]=0$, and unaffected by the oscillator.
    \item[{\raisebox{2\baselineskip}[0pt][0pt]{\hypertarget{cond:C}{}}(C)}] Independent zero-mean baths: $\braket{B_i}_0=0$ and $\braket{B_iB_k}_0=0$ for $i\neq k$.
    \item[{\raisebox{2\baselineskip}[0pt][0pt]{\hypertarget{cond:D}{}}(D)}] Secular approximation: for $A_i$ linear in $a$ and $a^\dagger$, a stationary, phase-insensitive oscillator, $\braket{a}=\braket{aa}=0$ and $\braket{a^\dagger a}=n$.
    \item[{\raisebox{2\baselineskip}[0pt][0pt]{\hypertarget{cond:E}{}}(E)}] Weak probe: the correlators of $A_i$ are taken in the stationary state of $H_0=H-H_{\mathrm{int},i}$, so that bath $i$ does not change the oscillator spectrum.

\end{description}

\paragraph{Exchanged power \label{Sec:EnergyBalance}}
Since $[H_S,H_S]=[H_E,H_S]=0$, the oscillator energy change rate is given 
by $\frac{d}{dt}\braket{H_S}=\sum_ii\braket{[H_{\mathrm{int},i},H_S]}=\sum_iP_i$, with the power that bath $i$ 
delivers to the oscillator (positive when energy flows into the oscillator)
\begin{equation}
    P_i=\braket{\dot A_iB_i},\qquad
    \dot A_i=i[H,A_i].
    \label{Eq:power}
\end{equation}
The second equality holds because the terms of $\dot A_iB_i$ due to the couplings to the other baths, $i[H_{\mathrm{int},k},A_i]B_i=-i[A_k,A_i]B_kB_i$ with $k\neq i$, are antisymmetric in $i$ and $k$ and cancel in the sum, while the remaining term, $i[H_S,A_i]B_i$, gives $i\braket{[H_{\mathrm{int},i},H_S]}$.
In a stationary state, the energy balance reads
\begin{equation}
    \sum_iP_i=0.
    \label{Eq:powercons}
\end{equation}
\paragraph{Exchanged power from the spectra \label{Sec:ExchangedPower}}
We evaluate $P_i$ to the order of condition \cond{A}. By condition \cond{E}, in the interaction picture of $H_0=H-H_{\mathrm{int},i}$, the operator $A_i$ evolves with the oscillator and its other baths, and $B_i$ with $H_{E,i}$ alone. Since $[H_E,A_i]=[H_{\mathrm{int},i},A_i]=0$, 
the time derivative of $A_i$ in this picture is the full one,
\begin{equation}
    \dot A_i=\frac{dA_i(t)}{dt}=i[H_0,A_i].
    \label{Eq:full_derivative}
\end{equation}
In what follows, we denote the operators in the interaction and Heisenberg pictures with subscripts $I$ and $H$, respectively. 
To first order, we use the Kubo formula $\braket{O_H(t)}\simeq\braket{O_I(t)}_0+i\int_{-\infty}^tdt'\,\braket{[H_I(t'),O_I(t)]}_0$, with $H_I=-A_iB_i$ and $O=\dot A_iB_i$. The zeroth order vanishes, since $\braket{B_i}_0=0$ by conditions \cond{B} and \cond{C}. At first order the averages factorize, and with $\tau=t-t'$
\begin{equation}
    \braket{\dot A_iB_i}=-i\int_0^\infty d\tau\Big[C_{A_i\dot A_i}(-\tau)\,C_{B_iB_i}(-\tau)-C_{\dot A_iA_i}(\tau)\,C_{B_iB_i}(\tau)\Big]
    =i\int_{-\infty}^{+\infty}d\tau\,C_{\dot A_iA_i}(\tau)\,C_{B_iB_i}(\tau),
    \label{Eq:first_order}
\end{equation}
where the second form uses $C_{A_i\dot A_i}(\tau)=-C_{\dot A_iA_i}(\tau)=-\partial_\tau C_{A_iA_i}(\tau)$, valid because $\dot A_i$ is the time derivative of $A_i(t)$. 
With $\dot A_i(\omega)=-i\omega A_i(\omega)$ and Parseval's theorem, the power delivered by bath $i$ is given by
\begin{equation}
    P_i = \int_{-\infty}^{+\infty}\frac{d\omega}{2\pi}\,\omega\,S_{A_iA_i}(\omega)\,S_{B_iB_i}(-\omega),
    \label{Eq:general_power}
\end{equation}
with $S_{A_iA_i}$ taken in the stationary state of $H_0$ and $S_{B_iB_i}$ 
the spectrum of the free bath. Folding the negative frequencies gives
\begin{equation}
    P_i=\int_0^\infty\frac{d\omega}{2\pi}\,\omega\,j_i(\omega),\qquad
    j_i(\omega)=S_{A_iA_i}(\omega)\,S_{B_iB_i}(-\omega)-S_{A_iA_i}(-\omega)\,S_{B_iB_i}(\omega),
    \label{Eq:exc_current}
\end{equation}
where $j_i(\omega)$ is the net rate density of the transitions in which the oscillator gains the energy $\omega>0$ from bath $i$.

\paragraph{Bath side and system operators commuting with $H_S$}
Since $B_i$ commutes with all the couplings, bath $i$ receives the power
\begin{equation}
    P_{E,i}=\frac{d}{dt}\braket{H_{E,i}}=\braket{A_i\dot B_i},\qquad
    \dot B_i=i[H_{E,i},B_i],
    \label{Eq:power_bath}
\end{equation}
and the steps leading to Eq.~\eqref{Eq:general_power} give
\begin{equation}
    P_{E,i}=\int_{-\infty}^{+\infty}\frac{d\omega}{2\pi}\,\omega\,S_{B_iB_i}(\omega)\,S_{A_iA_i}(-\omega),
    \label{Eq:bath_power}
\end{equation}
whether or not $A_i$ commutes with $H_S$. In a stationary state $\frac{d}{dt}\braket{H_{\mathrm{int},i}}=-\braket{\dot A_iB_i}-\braket{A_i\dot B_i}=0$, so that
\begin{equation}
    P_i=-P_{E,i},
    \label{Eq:power_relation}
\end{equation}
as also follows from $\omega\to-\omega$ in $P_{E,i}$.
For $[H_S,A_i]=0$, $\dot A_i$ comes only from the couplings to the other baths, and the power that leaves bath $i$ passes through the oscillator to them without changing $\braket{H_S}$.

\subsection{Thermodynamic framework \label{Sec:ThermodynamicFramework}}
Here, we identify heat and work in the exchanged power from the entropy carried by the exchange.

\paragraph{Spectral asymmetry and KMS condition \label{Sec:KMS}}
We define the spectral asymmetry ratio of bath $i$ as 
\begin{equation}
    r_i(\omega)=\frac{S_{B_iB_i}(-\omega)}{S_{B_iB_i}(\omega)}.
    \label{Eq:asymmetry}
\end{equation}
A bath in equilibrium at the temperature $T_i$ of its physical environment satisfies the KMS condition
\begin{equation}
    r_i^{\mathrm{KMS}}(\omega)=e^{-\beta_i\omega}\quad\forall\omega.
    \label{Eq:KMS}
\end{equation}
The KMS condition can be proved for 
a bath in the Gibbs state $\rho_i=e^{-\beta_iH_{E,i}}/Z_i$, 
with eigenstates $\ket{e}$ of $H_{E,i}$, 
energies $E_e$ and populations $p_e=e^{-\beta_iE_e}/Z_i$. 
Inserting complete sets of eigenstates in $C_{B_iB_i}(\tau)$ 
gives the spectral representation
\begin{equation}
    S_{B_iB_i}(\omega)=2\pi\sum_{e,f}p_e\,|\braket{f|B_i|e}|^2\,\delta(E_f-E_e-\omega),
    \label{Eq:spectral_representation}
\end{equation}
in which $\omega>0$ is the energy absorbed by the bath in the transition $e\to f$. Exchanging $e$ and $f$ in $S_{B_iB_i}(-\omega)$, with $|\braket{e|B_i|f}|=|\braket{f|B_i|e}|$ for Hermitian $B_i$, and using $p_f=e^{-\beta_i(E_f-E_e)}p_e=e^{-\beta_i\omega}p_e$ on the support of the delta function,
\begin{equation}
    S_{B_iB_i}(-\omega)=e^{-\beta_i\omega}S_{B_iB_i}(\omega),
    \label{Eq:Gibbs_KMS}
\end{equation}
i.e., the KMS condition~\cite{breuer2002theory}. 

\paragraph{Spectral temperature and reference \label{Sec:SpectralTemperature}}
A stationary bath out of equilibrium need not satisfy the KMS condition with a single temperature. We define its spectral temperature $\mathcal T_i(\omega)$ by
\begin{equation}
    r_i(\omega)\equiv e^{-\beta_i(\omega)\,\omega},\qquad
    \mathcal T_i(\omega)=\frac{1}{k_B\beta_i(\omega)}.
    \label{Eq:spectral_temperature}
\end{equation}
A bath that satisfies Eq.~\eqref{Eq:KMS} has $\mathcal T_i(\omega)=T_i$ at every frequency. 
We decompose the bath spectrum as
\begin{equation}
    S_{B_iB_i}(\omega)=S^{\mathrm{KMS}}_{B_iB_i}(\omega)+\Delta S_{B_iB_i}(\omega),
    \label{Eq:KMS_split}
\end{equation}
where the reference $S^{\mathrm{KMS}}_{B_iB_i}$ 
satisfies the KMS condition at the temperature $T$ 
of the equilibrium background that receives the exchanged heat, 
and the residual $\Delta S_{B_iB_i}$ is the nonthermal part. 

\paragraph{Entropy current \label{Sec:EntropyCurrent}}
We take $B_i=\sum_qf_q(c_q+c_q^\dagger)$ linear in the bath modes $c_q$, in a stationary, phase-insensitive Gaussian state, possibly displaced by $\bar c_q=\braket{c_q}$, with equal occupations $n_q=\braket{c_q^\dagger c_q}-|\bar c_q|^2$ for modes of equal frequency. Mode $q$ contributes $2\pi f_q^2(n_q+1)$ to $S_{B_iB_i}$ at $\omega_q$ and $2\pi f_q^2n_q$ at $-\omega_q$, and Eq.~\eqref{Eq:spectral_temperature} gives
\begin{equation}
    n_q=\frac{1}{e^{\beta_i(\omega_q)\,\omega_q}-1}.
    \label{Eq:mode_occupation}
\end{equation}
Each mode is thus in the thermal state at the spectral temperature of its frequency, displaced by $\bar c_q$. A displacement adds the same weight $2\pi f_q^2|\bar c_q|^2$ at $\pm\omega_q$, so that $\mathcal T_i\to\infty$ at its frequency. The bath state is then $\rho_i=\mathcal D_i\,\rho_i^{\mathrm{th}}\,\mathcal D_i^\dagger$, with $\mathcal D_i$ the displacement by $\bar c_q$ and $\rho_i^{\mathrm{th}}=\bigotimes_qe^{-\lambda_qc_q^\dagger c_q}/Z_q$, where $\lambda_q=\beta_i(\omega_q)\,\omega_q$. Hence $\ln\rho_i=-\sum_q\lambda_q(c_q^\dagger-\bar c_q^*)(c_q-\bar c_q)-\sum_q\ln Z_q$. Since $\mathrm{Tr}\,\delta\rho_i=0$, the von Neumann entropy $\mathcal S_i=-k_B\mathrm{Tr}\,\rho_i\ln\rho_i$ changes, to first order in the change $\delta\rho_i$ of the bath state, by
\begin{equation}
    \delta\mathcal S_i=-k_B\mathrm{Tr}\big(\delta\rho_i\ln\rho_i\big)=k_B\sum_q\lambda_q\,\delta n_q,
    \label{Eq:first_order_entropy}
\end{equation}
with $\delta n_q=\delta\braket{c_q^\dagger c_q}-\bar c_q^*\delta\braket{c_q}-\bar c_q\delta\braket{c_q^\dagger}$. The bath energy, $E_i=\sum_q\omega_q\big(n_q+|\bar c_q|^2\big)$, changes through the occupations and through the displacement, and only the former changes the entropy.

For $B_i$ linear in the modes, each transition of the bath at $\omega>0$ 
changes the occupation of a mode at $\omega$ by one quantum, and the 
bath loses $j_i(\omega)\,d\omega/2\pi$ quanta per unit time in the band $d\omega$. 
Per unit time, Eq.~\eqref{Eq:first_order_entropy} gives the rate of change of the bath entropy, $\dot{\mathcal S}_{E,i}=k_B\sum_q\lambda_q\dot n_q$, with $\sum_{\omega_q\in d\omega}\dot n_q=-j_i(\omega)\,d\omega/2\pi$ and $k_B\lambda_q=\omega_q/\mathcal T_i(\omega_q)$. The entropy carried from the bath to the oscillator, $\dot{\mathcal S}_i=-\dot{\mathcal S}_{E,i}$, is then
\begin{equation}
    \dot{\mathcal S}_i=\int_0^\infty\frac{d\omega}{2\pi}\,\dot s_i(\omega),\qquad
    \dot s_i(\omega)=\frac{\omega\,j_i(\omega)}{\mathcal T_i(\omega)},
    \label{Eq:entropy_current}
\end{equation}
which is the entropy flow of Schnakenberg~\cite{schnakenberg_network_1976}. At the frequency of a coherent displacement, the exchanged quanta change the displacement, which carries no entropy, consistent with $\mathcal T_i\to\infty$ in $\dot s_i$. The same form thus holds for a displaced thermal bath.

\paragraph{Heat, work and reservoirs \label{Sec:HeatWork}}
We define the free energy delivered per mode, relative to the reference temperature $T$, as the power minus the energy carried by the entropy current at $T$,
\begin{equation}
    \dot f_i(\omega)=p_i(\omega)-T\dot s_i(\omega)=\omega\,j_i(\omega)\Big[1-\frac{T}{\mathcal T_i(\omega)}\Big],\qquad p_i(\omega)=\omega\,j_i(\omega).
    \label{Eq:free_energy_density}
\end{equation}
Heat is the energy carried by the entropy current at $T$, and the rest of the power is the free-energy current,
\begin{equation}
    \dot{\mathcal F}_i=\int_0^\infty\frac{d\omega}{2\pi}\,\dot f_i(\omega),\qquad
    \dot Q_i=T\dot{\mathcal S}_i,\qquad
    P_i=\dot{\mathcal F}_i+\dot Q_i.
    \label{Eq:heatwork}
\end{equation}
Here, $\dot{\mathcal F}_i$ is the current of nonequilibrium free energy relative to $T$~\cite{esposito2011second}, i.e., the reversible work obtainable from the exchanged energy when an environment at $T$ is available~\cite{skrzypczyk2014work}. For a system in contact with a single bath at $T$, the work performed on it satisfies $W\geq\Delta F$, with equality for a reversible process~\cite{strasberg2017quantum}. For a coherent displacement, $\dot{\mathcal F}_i$ is the work supplied by the mean field, which carries no entropy. For a thermal band at a temperature other than $T$, it is the available work, the maximum work obtainable by reversible conversion of its energy relative to $T$. Each frequency gives the fraction $1-T/\mathcal T_i(\omega)$ of its power as free energy. A bath that satisfies the KMS condition at $T$ exchanges pure heat, a coherent displacement pure work, since $\mathcal T_i\to\infty$ at its frequency, and a frequency with $\mathcal T_i(\omega)\neq T$ both. The split depends on $T$, whereas the entropy current does not.

We distinguish a bath, an actual physical system with many degrees of freedom or a single mode, from the thermodynamic reservoirs that it contains. The free-energy channel of a bath, which exchanges $\dot{\mathcal F}_i$, forms its work reservoir, and the entropy channel, which exchanges $\dot Q_i$ at the reference temperature $T$, forms its heat reservoir. A bath has therefore at most one work and one heat reservoir, which need not be separate physical systems or input ports. Frequencies with different spectral temperatures define instead different bands, Eq.~\eqref{Eq:band_heat_work}.

If $B_i$ is quadratic in a field, the spectral temperature still fixes the ratio of the induced rates, and hence an effective occupation that governs the oscillator dynamics. A transition of the oscillator then involves two field quanta at different frequencies, and $\beta_i(\omega)\,\omega$ is not the entropy per exchanged quantum. Heat and work are then identified on the field itself, as for the optical bath of the cavity.

\subsection{Linear coupling \label{Sec:LinearCoupling}}
This section applies the framework to an oscillator coupled to its baths through its displacement, which gives the rates of the quantum-noise approach~\cite{clerkIntroductionQuantumNoise2010,marquardtQuantumTheoryOptomechanical2008}.

\paragraph{Transition rates, damping and effective occupation \label{Sec:QNAResults}}
For the linear coupling $A_i=A_0(a+a^\dagger)$, with real $A_0$ and the strength of each coupling included in $B_i$, a force coupling $-XF_i$, with $X=x_{\mathrm{zpf}}(a+a^\dagger)$ and $F_i$ the force exerted by bath $i$, has $A_0B_i=x_{\mathrm{zpf}}F_i$. By condition \cond{D}, $S_{A_iA_i}=A_0^2\big(S_{aa^\dagger}+S_{a^\dagger a}\big)$, and by the condition
\begin{description}
    \item[{\raisebox{2\baselineskip}[0pt][0pt]{\hypertarget{cond:F}{}}(F)}] Markov approximation and narrow line: the bath correlation time is short compared with the relaxation time of the oscillator, and the bath spectra are smooth over the oscillator linewidth. 
\end{description}
the oscillator spectrum can be taken as
\begin{equation}
    S_{a^\dagger a}(\omega)=2\pi\, n\,\delta(\omega+\omega_0),\qquad
    S_{aa^\dagger}(\omega)=2\pi\,(n+1)\,\delta(\omega-\omega_0),
    \label{Eq:bb}
\end{equation}
so that Eq.~\eqref{Eq:general_power} gives $P_i=\omega_0A_0^2\big[(n+1)S_{B_iB_i}(-\omega_0)-n\,S_{B_iB_i}(\omega_0)\big]$. With the downward and upward transition rates induced by bath $i$~\cite{clerkIntroductionQuantumNoise2010},
\begin{equation}
    \Gamma_\downarrow^i=A_0^2S_{B_iB_i}(\omega_0),\qquad
    \Gamma_\uparrow^i=A_0^2S_{B_iB_i}(-\omega_0),
    \label{Eq:rates}
\end{equation}
the power is
\begin{equation}
    P_i=\omega_0J_i,\qquad
    J_i=(n+1)\Gamma_\uparrow^i-n\Gamma_\downarrow^i,
    \label{Eq:powerQNA}
\end{equation}
with $J_i$ the net excitation current from bath $i$ into the oscillator. With the damping rate and the effective occupation of bath $i$,
\begin{equation}
    \Gamma_i=\Gamma_\downarrow^i-\Gamma_\uparrow^i,\qquad
    \bar n_i=\frac{\Gamma_\uparrow^i}{\Gamma_i},
    \label{Eq:dampingoccupation}
\end{equation}
the power reads
\begin{equation}
    P_i=\omega_0\Gamma_i\,(\bar n_i-n),
    \label{Eq:powercompact}
\end{equation}
and stationarity, $\sum_iP_i=0$, gives, for $\sum_i\Gamma_i>0$,
\begin{equation}
    n=\frac{\sum_i\Gamma_i\bar n_i}{\sum_i\Gamma_i}=\frac{\sum_i\Gamma_\uparrow^i}{\sum_i\Gamma_i}.
    \label{Eq:mechpopeq}
\end{equation}

\paragraph{Heat and work for linear coupling}
For a bath without coherent displacement, the rates sample the bath only at $\pm\omega_0$, where $\Gamma_\uparrow^i/\Gamma_\downarrow^i=r_i(\omega_0)$ fixes $\bar n_i=[e^{\omega_0/k_B\mathcal T_i(\omega_0)}-1]^{-1}$. With the narrow lines, Eq.~\eqref{Eq:heatwork} gives
\begin{equation}
    \dot{\mathcal S}_i=\frac{P_i}{\mathcal T_i(\omega_0)},\qquad
    \dot Q_i=\frac{T}{\mathcal T_i(\omega_0)}\,P_i,\qquad
    \dot{\mathcal F}_i=\Big[1-\frac{T}{\mathcal T_i(\omega_0)}\Big]P_i.
    \label{Eq:heatwork_linear}
\end{equation}
With the oscillator temperature $T_S$, defined by $n=[e^{\omega_0/k_BT_S}-1]^{-1}$, $P_i$ has for $\Gamma_i>0$ the sign of $\mathcal T_i(\omega_0)-T_S$, and the energy flows from the hotter to the colder system.

\subsection{Markovian bath: input--output theory
\label{Sec:markovian-bath}}
Relaxing condition \cond{E}, we let a Markovian bath act on the oscillator, as in input--output theory. The oscillator spectrum then depends on the input spectrum of the port, and the exchanged power is the incident minus the outgoing energy flux through the port.

\paragraph{Rotating-wave coupling and exchanged power}
We consider a bath of independent modes $c_q$, of frequencies $\omega_q>0$, coupled linearly, $B=\sum_qf_q(c_q+c_q^\dagger)$, through $A=A_0(a+a^\dagger)$, so that $A_0B=B_++B_+^\dagger$, with the energy-lowering operator $B_+=\sum_qg_qc_q$ and $g_q=A_0f_q$. In the interaction picture, the terms $a^\dagger B_+$ and $B_+^\dagger a$ of $-AB$ oscillate as $e^{\pm i(\omega_0-\omega_q)t}$ and are resonant at $\omega_q=\omega_0$, while $a\,B_+$ and $a^\dagger B_+^\dagger$ oscillate as $e^{\mp i(\omega_0+\omega_q)t}$ and are never resonant. The rotating-wave approximation (RWA) keeps the first pair,
\begin{equation}
    H_{\mathrm{int}}\simeq-\big(a^\dagger B_++B_+^\dagger a\big)=-\sum_qg_q\big(a^\dagger c_q+c_q^\dagger a\big),
    \label{Eq:rwa_hamiltonian}
\end{equation}
the beam-splitter coupling. It requires $\Gamma_{\mathrm{tot}}\ll\omega_0$, which is part of condition \cond{F}.

By condition \cond{D}, $S_{AA}(\omega)=A_0^2\big[S_{aa^\dagger}(\omega)+S_{a^\dagger a}(\omega)\big]$. For a stationary bath $\braket{B_+B_+}_0=0$, and, for $\omega\neq0$,
\begin{equation}
    A_0^2S_{BB}(\omega)=S_{B_+B_+^\dagger}(\omega)+S_{B_+^\dagger B_+}(\omega),
    \label{Eq:rwa_Fsplit}
\end{equation}
where $S_{B_+B_+^\dagger}$ is nonzero only at $\omega>0$, where the bath absorbs, and $S_{B_+^\dagger B_+}$ only at $\omega<0$, where it emits. Equation~\eqref{Eq:general_power} then contains four pairings. The resonant ones, in which the oscillator gains a quantum while the bath gives it, or gives one while the bath absorbs it, are
\begin{equation}
    P=\int_{-\infty}^{+\infty}\frac{d\omega}{2\pi}\,\omega\,\Big[S_{aa^\dagger}(\omega)\,S_{B_+^\dagger B_+}(-\omega)+S_{a^\dagger a}(\omega)\,S_{B_+B_+^\dagger}(-\omega)\Big],
    \label{Eq:RWA_power}
\end{equation}
with the first term at $\omega>0$ and the second at $\omega<0$.

\paragraph{Markovian bath and input--output relation \label{Sec:InputOutput}}
We eliminate the bath modes in the Markov approximation~\cite{gardiner2004quantum,clerkIntroductionQuantumNoise2010}. For a coupling density flat around $\omega_0$ (condition \cond{F}), with the damping rate of the port $\gamma=2\pi\sum_qg_q^2\,\delta(\omega_0-\omega_q)$ and the frequency shift absorbed in $\omega_0$, the oscillator obeys the quantum Langevin equation (QLE) and the input--output relation
\begin{equation}
    \dot a=i[\tilde H,a]-\frac{\gamma}{2}a+\sqrt\gamma\,a_{\mathrm{in}},\qquad
    a_{\mathrm{out}}=a_{\mathrm{in}}-\sqrt\gamma\,a,\qquad
    \sqrt\gamma\,a_{\mathrm{in}}=iB_+^{(0)},
    \label{Eq:langevin}
\end{equation}
where $\tilde H=H-H_E-H_{\mathrm{int}}$ contains $H_S$ and the couplings to the other baths, and $B_+^{(0)}(t)=\sum_qg_q\,c_q(t_0)\,e^{-i\omega_q(t-t_0)}$ is $B_+$ evolved with the bath Hamiltonian alone from an initial time $t_0$. The input is thus the free bath, independent of the oscillator by causality (condition \cond{B}).

\paragraph{Exchanged power as incident minus outgoing flux}
For a stationary bath, $\braket{c_q^\dagger c_{q'}}_0=n_q\delta_{qq'}$, and the input has the normally ordered spectrum $S_{\mathrm{in}}(\omega)=n_{\mathrm{in}}(\omega)$, the occupation of the bath modes at $\omega>0$, defined by $\braket{[a_{\mathrm{in}}(\omega)]^\dagger a_{\mathrm{in}}(\omega')}=2\pi S_{\mathrm{in}}(\omega)\,\delta(\omega-\omega')$. The bath spectra are then, for $\omega>0$,
\begin{equation}
    S_{B_+B_+^\dagger}(\omega)=\gamma\big[S_{\mathrm{in}}(\omega)+1\big],\qquad
    S_{B_+^\dagger B_+}(-\omega)=\gamma\,S_{\mathrm{in}}(\omega),
    \label{Eq:inputs}
\end{equation}
where $\gamma$, the spectrum of $[B_+,B_+^\dagger]$ at $\omega_0$, does not depend on the bath state. After $\omega\to-\omega$ in its second term, Eq.~\eqref{Eq:RWA_power} becomes
\begin{equation}
    P=\gamma\int_0^\infty\frac{d\omega}{2\pi}\,\omega\,\Big\{S_{aa^\dagger}(\omega)\,S_{\mathrm{in}}(\omega)-S_{a^\dagger a}(-\omega)\big[S_{\mathrm{in}}(\omega)+1\big]\Big\},
    \label{Eq:P_input}
\end{equation}
the absorption of incident quanta minus the stimulated and spontaneous emission into the port. It follows from Eq.~\eqref{Eq:general_power}, with the oscillator spectra of $H_0$, and we now show that it holds with the actual stationary spectra.

The output spectrum $S_{\mathrm{out}}$ is defined as $S_{\mathrm{in}}$, and the output relation gives
\begin{equation}
    \braket{[a_{\mathrm{out}}(\omega)]^\dagger a_{\mathrm{out}}(\omega')}=\braket{[a_{\mathrm{in}}(\omega)]^\dagger a_{\mathrm{in}}(\omega')}+\gamma\braket{[a(\omega)]^\dagger a(\omega')}
    -\sqrt{\gamma}\Big(\braket{[a_{\mathrm{in}}(\omega)]^\dagger a(\omega')}+\braket{[a(\omega)]^\dagger a_{\mathrm{in}}(\omega')}\Big),
    \label{Eq:output_spectrum}
\end{equation}
with $\braket{[a(\omega)]^\dagger a(\omega')}=2\pi S_{a^\dagger a}(-\omega)\,\delta(\omega-\omega')$. For bath modes in independent states diagonal in $c_q^\dagger c_q$, $\braket{c_q^\dagger O}=n_q\braket{[O,c_q^\dagger]}$ for any operator $O$, and by causality $[a(t),a_{\mathrm{in}}^\dagger(t')]=\sqrt\gamma\,\theta(t-t')[a(t),a^\dagger(t')]$~\cite{gardiner2004quantum}. Hence
\begin{equation}
    \begin{gathered}
    \braket{[a_{\mathrm{in}}(\omega)]^\dagger a(\omega')}=2\pi\sqrt\gamma\,G(\omega)\,S_{\mathrm{in}}(\omega)\,\delta(\omega-\omega'),\\
    G(\omega)=\int_0^\infty d\tau\,e^{i\omega\tau}\braket{[a(\tau),a^\dagger(0)]},\qquad
    2\,\mathrm{Re}\,G(\omega)=S_{aa^\dagger}(\omega)-S_{a^\dagger a}(-\omega),
    \end{gathered}
    \label{Eq:io_response}
\end{equation}
with $G$ the response of $a$ to the port. The two relations give the balance spectrum as a functional of the input spectrum,
\begin{equation}
    \delta S[S_\mathrm{in}](\omega)=S_{\mathrm{out}}[S_\mathrm{in}](\omega)-S_{\mathrm{in}}(\omega)
    =\gamma\Big\{S_{a^\dagger a}[S_\mathrm{in}](-\omega)\big[S_{\mathrm{in}}(\omega)+1\big]-S_{aa^\dagger}[S_\mathrm{in}](\omega)\,S_{\mathrm{in}}(\omega)\Big\}.
    \label{Eq:balance_spectrum}
\end{equation}
Comparing it with Eq.~\eqref{Eq:P_input},
\begin{align}
    &P=P_{\mathrm{in}}-P_{\mathrm{out}}=-\int_0^\infty\frac{d\omega}{2\pi}\,\omega\,\delta S(\omega),\nonumber\\
    &P_r=\int_0^\infty\frac{d\omega}{2\pi}\,\omega\,S_r(\omega),\quad r=\mathrm{in},\mathrm{out},
    \label{Eq:P_inout}
\end{align}
i.e., the power computed at the oscillator equals the incident minus the outgoing energy flux of the port at each frequency, without the narrow-line step. Since this flux is the energy lost by the bath, $-P_E$, Eq.~\eqref{Eq:power_relation} makes the result exact, and Eq.~\eqref{Eq:P_input} holds with the actual spectra of the oscillator. The result requires a port linear in the bath modes, bath modes in independent diagonal states, and stationarity.

For an oscillator coupled to several ports $i$, with rates $\gamma_i$, $\Gamma_{\mathrm{tot}}=\sum_i\gamma_i$ and smooth inputs (condition \cond{F}), the rates of Eq.~\eqref{Eq:rates} are $\Gamma_\downarrow^i=\gamma_i(n_{\mathrm{in},i}+1)$ and $\Gamma_\uparrow^i=\gamma_in_{\mathrm{in},i}$, and the power reads
\begin{equation}
    P_i=\omega_0\gamma_i\big(n_{\mathrm{in},i}-n\big),\qquad
    n_{\mathrm{in},i}=S_{\mathrm{in},i}(\omega_0),
    \label{Eq:io_power}
\end{equation}
with $n$ the stationary occupation.

\paragraph{Spectral temperature of the incident field \label{Sec:heat-work-markovian}}
For a bath of independent harmonic modes $c_q$, with $B_i=\sum_qf_q(c_q+c_q^\dagger)$, in a stationary, phase-insensitive Gaussian state with equal occupations $n_q$ for modes of equal frequency,
\begin{equation}
    S_{B_iB_i}(\omega)=2\pi\sum_qf_q^2\big[(n_q+1)\,\delta(\omega-\omega_q)+n_q\,\delta(\omega+\omega_q)\big],
    \label{Eq:harmonic_thermal_spectrum}
\end{equation}
and each mode is in the thermal state at the spectral temperature of its frequency, Eq.~\eqref{Eq:mode_occupation}. In equilibrium at $T_i$, $n_q=n_{\beta_i}(\omega_q)$, with $n_\beta(\omega)=[e^{\beta\omega}-1]^{-1}$, and the spectrum satisfies the KMS condition. A coherent displacement $\bar c_q=\braket{c_q}$ adds to the (time-averaged) spectrum the symmetric line $2\pi f_q^2|\bar c_q|^2\big[\delta(\omega-\omega_q)+\delta(\omega+\omega_q)\big]$, so that $r_i(\omega_q)=1$ and $\mathcal T_i(\omega_q)\to\infty$. For a generic stationary input, Eq.~\eqref{Eq:inputs} gives $r_{\mathrm{in}}(\omega)=n_{\mathrm{in}}(\omega)/[n_{\mathrm{in}}(\omega)+1]$, with $n_{\mathrm{in}}(\omega)=S_{\mathrm{in}}(\omega)$, and the incident occupation is a Bose occupation at the incident spectral temperature,
\begin{equation}
    n_{\mathrm{in}}(\omega)=\frac{1}{e^{\omega/k_B\mathcal T_{\mathrm{in}}(\omega)}-1}.
    \label{Eq:io_spectral_temperature}
\end{equation}
With an equilibrium background at inverse temperature $\beta$, the KMS split reads
\begin{equation}
    S_{\mathrm{in}}(\omega)=S^{\mathrm{KMS}}_{\mathrm{in}}(\omega)+\Delta S_{\mathrm{in}}(\omega),\qquad
    S^{\mathrm{KMS}}_{\mathrm{in}}(\omega)=n_\beta(\omega),
    \label{Eq:io_input_split}
\end{equation}
and fixes the temperature $T$ of the heat reservoir. A coherent amplitude adds a peak to $\Delta S_{\mathrm{in}}$, at which $\mathcal T_{\mathrm{in}}\to\infty$.

\paragraph{Entropy current of a propagating field bath \label{Sec:FieldEntropy}}
For a propagating field, the modes of Eq.~\eqref{Eq:mode_occupation} are the frequency bins. 
In a time $t_0$, the band $d\omega$ carries $t_0\,d\omega/2\pi$ 
independent modes, each in the thermal state of its occupation $n(\omega)$, 
displaced by its coherent amplitude, with the entropy $k_Bs_{\mathrm B}[n(\omega)]$, where
$s_{\mathrm B}[n]=(n+1)\ln(n+1)-n\ln n$. 
For two occupations $n$ and $m$,
\begin{equation}
    \delta s_b[n,m] = s_{\mathrm B}[n]-s_{\mathrm B}[m]=(n-m)\ln\Big(1+\frac1m\Big)-s_{\mathrm{rel}}(n\|m),\qquad
    s_{\mathrm{rel}}(n\|m)=n\ln\frac nm-(n+1)\ln\frac{n+1}{m+1}\geq0,
    \label{Eq:sB_identity}
\end{equation}
where $s_{\mathrm{rel}}$ is the relative entropy of the thermal states with occupations $n$ and $m$. 

The incident bins of the propagating field have $n_{\mathrm{in}}$, 
the outgoing bins $n_{\mathrm{out}}$, and the field loses per mode and unit time the 
quanta $j(\omega)=n_{\mathrm{in}}(\omega)-n_{\mathrm{out}}(\omega)=-\delta S(\omega)$.
Eq.~\eqref{Eq:entropy_current}, with $\mathcal T_i\to\mathcal T_{\mathrm{in}}$, gives the entropy current per mode and its total,
\begin{equation}
    \dot s(\omega)=\frac{\omega\,j(\omega)}{\mathcal T_{\mathrm{in}}(\omega)},\qquad
    \dot{\mathcal S}=\int_0^\infty\frac{d\omega}{2\pi}\,\dot s(\omega).
    \label{Eq:io_entropy}
\end{equation}
With $m=n_{\mathrm{in}}$,
$n=n_{\mathrm{out}}$ and $k_B\ln[1+1/n_{\mathrm{in}}(\omega)]=\omega/\mathcal T_{\mathrm{in}}(\omega)$, Eq.~\eqref{Eq:sB_identity} relates $\dot s$ to
the entropy lost by the field per mode and unit time,
\begin{equation}
    \dot s(\omega)=k_B\Big\{s_{\mathrm B}\big[n_{\mathrm{in}}(\omega)\big]-s_{\mathrm B}\big[n_{\mathrm{out}}(\omega)\big]\Big\}
    -k_B\,s_{\mathrm{rel}}\big(n_{\mathrm{out}}(\omega)\big\|n_{\mathrm{in}}(\omega)\big),
    \label{Eq:io_entropy_exact}
\end{equation}
where the relative entropy, $s_{\mathrm{rel}}\simeq(n_{\mathrm{out}}-n_{\mathrm{in}})^2/[2n_{\mathrm{in}}(n_{\mathrm{in}}+1)]$, is of second order in the change of the field. Only the occupations of the outgoing bins enter, and the outgoing field need not be thermal. Correlations between outgoing bins, e.g., between the Stokes and anti-Stokes bins of a linearized drive, lower the joint entropy below the sum of the bin entropies, again at second order. The expansion requires $|n_{\mathrm{out}}-n_{\mathrm{in}}|\ll n_{\mathrm{in}}$, which fails for bins close to the vacuum. A bath at $T_k$ that brings the outgoing field back to its Gibbs state receives exactly the entropy $\dot E_k/T_k$ together with the energy $\dot E_k$, and the relative entropy is the entropy produced in this relaxation.

\paragraph{Free energy of a field bath \label{Sec:FieldFreeEnergy}}
Per mode, the field loses the energy $\omega j(\omega)$ per unit time, and the displacement changes the energy and not the entropy. The free-energy current per mode of Eq.~\eqref{Eq:free_energy_density}, with $\mathcal T_i\to\mathcal T_{\mathrm{in}}$, is related by Eq.~\eqref{Eq:io_entropy_exact} to the free energy relative to $T$, $E-T\mathcal S$, lost by the field per mode and unit time,
\begin{equation}
    \dot f(\omega)=\omega j(\omega)\Big[1-\frac{T}{\mathcal T_{\mathrm{in}}(\omega)}\Big]
    =\omega j(\omega)-k_BT\Big\{s_{\mathrm B}\big[n_{\mathrm{in}}(\omega)\big]-s_{\mathrm B}\big[n_{\mathrm{out}}(\omega)\big]\Big\}
    +k_BT\,s_{\mathrm{rel}}\big(n_{\mathrm{out}}(\omega)\big\|n_{\mathrm{in}}(\omega)\big),
    \label{Eq:free_energy_identity}
\end{equation}
where the last term is of second order in the depletion of the field, while correlations between the outgoing bins add their mutual information to it, again at second order. The work is therefore the free energy lost by the field, to first order in its depletion. Its coherent part is exact, since there $\mathcal T_{\mathrm{in}}\to\infty$ and $\dot f=\omega j$.

\paragraph{Bands and reservoir currents \label{Sec:ConvertingPorts}}
Integrated over the modes, the currents per mode of Eqs.~\eqref{Eq:io_entropy} and~\eqref{Eq:free_energy_identity} give, by Eq.~\eqref{Eq:heatwork},
\begin{equation}
    \dot{\mathcal F}=\int_0^\infty\frac{d\omega}{2\pi}\,\dot f(\omega)=\int_0^\infty\frac{d\omega}{2\pi}\,\omega\,j(\omega)\Big[1-\frac{T}{\mathcal T_{\mathrm{in}}(\omega)}\Big],\qquad
    \dot Q=T\dot{\mathcal S}=T\int_0^\infty\frac{d\omega}{2\pi}\,\frac{\omega\,j(\omega)}{\mathcal T_{\mathrm{in}}(\omega)}.
    \label{Eq:delta_heat_work}
\end{equation}
Each frequency is weighted by the incident spectral temperature, whatever the origin of the outgoing excitations. If the oscillator is coupled to other degrees of freedom, as the cavity to the mechanics, it moves excitations between frequencies, and an excitation that leaves at $\omega$ is received by the reservoir corresponding to the band of its frequency. For a piecewise constant $\mathcal T_{\mathrm{in}}(\omega)$, we define the bands $D_k=\{\omega>0:\mathcal T_{\mathrm{in}}(\omega)=T_k\}$, which deliver the powers $P_k=\int_{D_k}\frac{d\omega}{2\pi}\,\omega\,j(\omega)$. Then
\begin{equation}
    \dot{\mathcal F}=\sum_k\Big(1-\frac{T}{T_k}\Big)P_k,\qquad
    \dot Q=T\sum_k\frac{P_k}{T_k},\qquad
    \dot{\mathcal S}=\sum_k\frac{P_k}{T_k}.
    \label{Eq:band_heat_work}
\end{equation}
A band at $T_k=T$ exchanges pure heat, a band with $T_k\to\infty$, as a coherent peak, pure work, and any other band both.

For the calculation, we expand the balance spectrum around the reference input, with the other degrees of freedom held in their actual stationary state,
\begin{equation}
    \delta S=\delta S^{\mathrm{KMS}}+\delta S^\Delta,\qquad
    \delta S^{\mathrm{KMS}}=\delta S\big[S^{\mathrm{KMS}}_{\mathrm{in}}\big],\qquad
    \delta S^\Delta=\delta S\big[S_{\mathrm{in}}\big]-\delta S\big[S^{\mathrm{KMS}}_{\mathrm{in}}\big].
    \label{Eq:converting_split}
\end{equation}
This expansion is used only in the calculation, and the energy is still assigned to the reservoirs band by band.

\paragraph{Entropy production \label{Sec:EntropyProduction}}
Let bath $i$ start in its Gibbs state $\rho_i^\beta$ at $T_i$, uncorrelated with the rest. Its von Neumann entropy changes by
\begin{equation}
    \Delta\mathcal S_i=\frac{\Delta E_i}{T_i}-k_B\,\mathcal S_i^{\mathrm{rel}},\qquad
    \mathcal S_i^{\mathrm{rel}}=\mathrm{Tr}\,\rho_i\big(\ln\rho_i-\ln\rho_i^\beta\big)\geq0,
    \label{Eq:vN_bath}
\end{equation}
where $\Delta E_i$ is the energy received by the bath and $\mathcal S_i^{\mathrm{rel}}$ the relative entropy of its state with respect to the Gibbs state, zero at the start. The Clausius entropy production, $\Sigma=\Delta\mathcal S_{\mathrm{sys}}+\sum_i\Delta E_i/T_i$, and the von Neumann one, $\Sigma^{\mathrm{vN}}=\Delta\mathcal S_{\mathrm{sys}}+\sum_i\Delta\mathcal S_i$, are then related by
\begin{equation}
    \Sigma=\Sigma^{\mathrm{vN}}+k_B\sum_i\mathcal S_i^{\mathrm{rel}},\qquad
    \Sigma^{\mathrm{vN}}=k_B\,\mathcal I\geq0,
    \label{Eq:vN_Clausius}
\end{equation}
where $\mathcal I$ is the total correlation between the system and the baths created by the unitary evolution from the initial product state~\cite{strasberg2022quantum}. Hence $\Sigma\geq0$, and the two productions differ at second order in the change of the bath states (Eq.~\eqref{Eq:io_entropy_exact}). The incident modes of a band $D_k$ are in a Gibbs state at $T_k$, independent of the other bands, so that each band acts as a bath at $T_k$ that receives the energy $-P_k$ per unit time, while a coherent band, with $T_k\to\infty$, carries no entropy. For a stationary oscillator, $\dot{\mathcal S}_{\mathrm{sys}}=0$, and if it also receives the heat currents $\dot Q_i$ from heat reservoirs of other baths at temperatures $T_i$,
\begin{equation}
    \dot\Sigma=-\sum_k\frac{P_k}{T_k}-\sum_i\frac{\dot Q_i}{T_i}\geq0.
    \label{Eq:band_second_law}
\end{equation}
It depends only on the band and bath temperatures, and not on the reference $T$. By Eq.~\eqref{Eq:io_entropy}, $-P_k/T_k$ is also the von Neumann entropy received by band $k$, to first order.

\paragraph{Coherent input}
An input with a coherent amplitude has a nonzero mean, which violates conditions \cond{C}--\cond{D}. The input field is $a_{\mathrm{in}}=\alpha_{\mathrm{in}}e^{-i\omega_dt}+\xi_{\mathrm{in}}$, with $\braket{\xi_{\mathrm{in}}}=0$, i.e., a phase-insensitive input displaced by $\alpha_{\mathrm{in}}$. For linear dynamics the displacement and the zero-mean part $\xi_{\mathrm{in}}$ evolve separately, the derivations above apply to $\xi_{\mathrm{in}}$, and the mean $\braket{a}=\alpha e^{-i\omega_dt}$ gives the outgoing amplitude
\begin{equation}
    \alpha_{\mathrm{out}}=\alpha_{\mathrm{in}}-\sqrt\gamma\,\alpha.
    \label{Eq:io_coherent}
\end{equation}
The coherent peaks of the input and output spectra, $2\pi|\alpha_r|^2\delta(\omega-\omega_d)$ with $r=\mathrm{in},\mathrm{out}$, form the band $\{\omega_d\}$, where $\mathcal T_{\mathrm{in}}\to\infty$, so that its power is pure work,
\begin{equation}
    \dot W_d=\omega_d\big(|\alpha_{\mathrm{in}}|^2-|\alpha_{\mathrm{out}}|^2\big),
    \label{Eq:io_coherent_work}
\end{equation}
while the rest of the input spectrum, set by $\xi_{\mathrm{in}}$, is split band by band as above.

\section{Coherent drive \label{Sec:CoherentDrive}}
The cavity is driven by a coherent field of frequency $\omega_d$, detuned by $\Delta=\omega_d-\omega_c$, on top of the thermal optical background at $T_c$. Optical frequencies are offsets from $\omega_d$ (drive frame), so that $\omega>-\omega_d$ corresponds to the photon energy $\omega_d+\omega$. The Hamiltonian is $H=\omega_cn_c+\omega_mb^\dagger b+g_0n_cx$, with $n_c=a^\dagger a$ and the dimensionless displacement $x=b+b^\dagger$. The coupling reads $-F_{\mathrm{opt}}X$, with $X=x_{\mathrm{zpf}}x$ and the radiation-pressure force $F_{\mathrm{opt}}=-(g_0/x_{\mathrm{zpf}})n_c$. The cavity is the main oscillator ($\omega_0\to\omega_c$, $\gamma\to\kappa$), with two baths, the optical field and the mechanics, and we write $n_i^b(\omega)=[e^{\beta_i\omega}-1]^{-1}$.

\paragraph{Model and linearization \label{Sec:CoherentModel}}
In the frame rotating at $\omega_d$, the quantum Langevin equations are~\cite{gardiner2004quantum}
\begin{equation}
    \dot a=\Big(i\Delta-\frac{\kappa}{2}\Big)a-ig_0\,a\,x+\sqrt\kappa\,a_{\mathrm{in}},\qquad
    \dot b=-\Big(i\omega_m+\frac{\gamma}{2}\Big)b-ig_0\,a^\dagger a+\sqrt\gamma\,b_{\mathrm{in}}.
    \label{Eq:coh_QLE}
\end{equation}
The single optical port carries all the cavity losses. Its input, normalized as a photon flux, is $a_{\mathrm{in}}=\alpha_{\mathrm{in}}+\xi_{\mathrm{in}}$, where $|\alpha_{\mathrm{in}}|^2$ is the drive photon flux and the fluctuation $\xi_{\mathrm{in}}$ has zero mean and the correlators
\begin{equation}
    \braket{[\xi_{\mathrm{in}}(\omega)]^\dagger\xi_{\mathrm{in}}(\omega')}=2\pi n_c^b(\omega_d+\omega)\,\delta(\omega-\omega'),\qquad
    \braket{\xi_{\mathrm{in}}(\omega)[\xi_{\mathrm{in}}(\omega')]^\dagger}=2\pi\big[n_c^b(\omega_d+\omega)+1\big]\delta(\omega-\omega'),
    \label{Eq:coh_input_correlators}
\end{equation}
and the mechanical input $b_{\mathrm{in}}$ has the same correlators with the flat occupation $n_m^b=n_m^b(\omega_m)$. The output is $a_{\mathrm{out}}=a_{\mathrm{in}}-\sqrt\kappa\,a=\alpha_{\mathrm{out}}+\xi_{\mathrm{out}}$, with $\alpha=\braket{a}$ and $\alpha_{\mathrm{out}}=\alpha_{\mathrm{in}}-\sqrt\kappa\,\alpha$. We write $a=\alpha+a_\delta$, absorb the static mechanical displacement in $\Delta$, and use, besides conditions \cond{A}--\cond{D} and \cond{F},
\begin{description}
    \item[{\raisebox{2\baselineskip}[0pt][0pt]{\hypertarget{cond:G}{}}(G)}] Weak optomechanical coupling and dominant displacement: $g_0,|G|\ll\kappa$ with $G=g_0\alpha$, and $|\alpha|^2\gg\braket{a_\delta^\dagger a_\delta}+1$. Terms of order $g_0^2|\alpha|^2$ (sideband scattering) and $g_0^2$ (thermal background) are kept.
    \item[{\raisebox{2\baselineskip}[0pt][0pt]{\hypertarget{cond:H}{}}(H)}] Flat optical occupation: $n_c^b(\omega_d+\omega)$ varies negligibly over the cavity line and between the two mechanical sidebands, $n_c^b\equiv n_c^b(\omega_c)\simeq n_c^b(\omega_c-2\omega_m)$.
\end{description}
Within condition \cond{G}, the fluctuations obey
\begin{equation}
    \dot a_\delta=\Big(i\Delta-\frac{\kappa}{2}\Big)a_\delta-iG\,x+\sqrt\kappa\,\xi_{\mathrm{in}},\qquad
    \dot b=-\Big(i\omega_m+\frac{\gamma}{2}\Big)b-i\big(G^*a_\delta+G\,a_\delta^\dagger\big)+\sqrt\gamma\,b_{\mathrm{in}},
    \label{Eq:coh_linearized}
\end{equation}
with the susceptibilities $\chi_c(\omega)=[\kappa/2-i(\omega+\Delta)]^{-1}$ and $\chi_m(\omega)=[\gamma/2-i(\omega-\omega_m)]^{-1}$. At $\Delta=-\omega_m$, $\chi_c(\omega_m)=2/\kappa$ and $|\chi_c(-\omega_m)|^2=(\kappa^2/4+4\omega_m^2)^{-1}$.

\paragraph{Thermal load from the intrinsic mechanical bath}
The intrinsic mechanical bath is a Markovian port with rate $\gamma$ and the Bose occupation $n_m^b$ at $T_b$. Its input satisfies the KMS condition at $T_b$, so that the bath exchanges pure heat, and Eq.~\eqref{Eq:io_power} gives
\begin{equation}
    \dot Q_{\mathrm B_m\to\mathcal M}=\omega_m\gamma(n_m^b-n_m).
    \label{Eq:intrinsic_bath}
\end{equation}

\paragraph{Thermal state of the stationary oscillator \label{Sec:ThermalState}}
The mechanics ($a\to b$, $\omega_0\to\omega_m$) couples through $x$ to two baths, the intrinsic bath and the optical environment, with the total rates $\Gamma^{\mathrm{tot}}_\downarrow=\gamma(n_m^b+1)+\Gamma_\downarrow^{\mathrm{opt}}$ and $\Gamma^{\mathrm{tot}}_\uparrow=\gamma n_m^b+\Gamma_\uparrow^{\mathrm{opt}}$, where $\Gamma_{\downarrow,\uparrow}^{\mathrm{opt}}=g_0^2S_{a^\dagger a,a^\dagger a}(\pm\omega_m)$ contain the dynamical backaction, and $S_{a^\dagger a,a^\dagger a}$ is the spectrum of the intracavity photon-number fluctuation $\delta n_c=a^\dagger a-\braket{a^\dagger a}$, given by Eq.~\eqref{Eq:coh_DeltaS} plus Eq.~\eqref{Eq:coh_SKMS} for the coherent drive and by Eq.~\eqref{Eq:th_force_spectrum} for the thermal drives. For $g_0,|G|\ll\kappa$ and $\gamma_{\mathrm{eff}}\ll\kappa$, the optical environment acts as a Markovian bath, and under conditions \cond{A}--\cond{F}, neglecting the terms rotating at $\pm2\omega_m$ and the optical spring, the reduced state of the mechanics obeys the Lindblad equation~\cite{breuer2002theory} $\dot\rho_m=\Gamma^{\mathrm{tot}}_\downarrow\mathcal D[b]\rho_m+\Gamma^{\mathrm{tot}}_\uparrow\mathcal D[b^\dagger]\rho_m$, with $\mathcal D[O]\rho=O\rho O^\dagger-\tfrac12\{O^\dagger O,\rho\}$, whose diagonal gives the rate equation for the phonon populations~\cite{bowen2015quantum}
\begin{equation}
    \dot p_k=\Gamma^{\mathrm{tot}}_\downarrow\big[(k+1)p_{k+1}-k\,p_k\big]+\Gamma^{\mathrm{tot}}_\uparrow\big[k\,p_{k-1}-(k+1)p_k\big].
    \label{Eq:mech_rate_equation}
\end{equation}
For $\Gamma^{\mathrm{tot}}_\downarrow>\Gamma^{\mathrm{tot}}_\uparrow$, i.e., $\gamma_{\mathrm{eff}}>0$, the stationary solution satisfies detailed balance and is the Gibbs state
\begin{equation}
    p_k=(1-y)\,y^k,\qquad
    y=\frac{\Gamma^{\mathrm{tot}}_\uparrow}{\Gamma^{\mathrm{tot}}_\downarrow}=\frac{n_m}{n_m+1},\qquad
    T_m=\frac{\omega_m}{k_B\ln(1+1/n_m)},
    \label{Eq:mech_gibbs}
\end{equation}
while $\braket{b}$ and $\braket{bb}$ decay to zero, as assumed in condition \cond{D}. Neither bath needs to be in equilibrium, and $T_m$ need not equal a bath temperature. Hence $S_{xx}(-\omega_m)/S_{xx}(\omega_m)=e^{-\omega_m/k_BT_m}$, i.e., on its lines $x$ satisfies the KMS condition at $T_m$. With $T=T_m$ Eq.~\eqref{Eq:heatwork} gives $\dot{\mathcal F}=0$. The power exchanged between mechanics and cavity is therefore heat, for any drive. With the cavity as the oscillator, $A=a^\dagger a$ and $B=-g_0x$, Eq.~\eqref{Eq:general_power} gives the power that leaves the mechanics,
\begin{equation}
    \dot Q_{\mathcal M\to\mathcal C}\equiv P_{\mathcal M\to\mathcal C}=g_0^2\int_{-\infty}^{+\infty}\frac{d\nu}{2\pi}\,\nu\,S_{a^\dagger a,a^\dagger a}(\nu)\,S_{xx}(-\nu),
    \label{Eq:om_cavity_side}
\end{equation}
which the balance at the optical port, Eq.~\eqref{Eq:th_energy_balance}, confirms within condition \cond{F}. The same expression follows with the mechanics as the oscillator, $A=x$ and $B=x_{\mathrm{zpf}}F_{\mathrm{opt}}$, in terms of the rates of the quantum-noise approach~\cite{clerkIntroductionQuantumNoise2010,marquardtQuantumTheoryOptomechanical2008}. We therefore use Eq.~\eqref{Eq:om_cavity_side} as the mechanics--cavity current in the following. The rates are computed with the mechanics as the oscillator, and heat and work are assigned on the cavity side, where the thermal mechanics makes the whole current heat.

\paragraph{Optical force spectrum \label{Sec:CoherentSpectrum}}
With $a=\alpha+a_\delta$ and the static part absorbed in $\Delta$, the photon-number fluctuation is
\begin{equation}
    \delta n_c=a^\dagger a-\braket{a^\dagger a}=L+q,\qquad
    L=\alpha^*a_\delta+\alpha\,a_\delta^\dagger,\qquad
    q=a_\delta^\dagger a_\delta-\braket{a_\delta^\dagger a_\delta},
    \label{Eq:coh_dn}
\end{equation}
and $S^{\mathrm{coh}}_{a^\dagger a,a^\dagger a}$ is its spectrum. By condition \cond{A}, it is evaluated at zeroth order in $g_0$, where $a_\delta(\omega)=\sqrt\kappa\,\chi_c(\omega)\xi_{\mathrm{in}}(\omega)$ is a zero-mean Gaussian field. With $C_>(\tau)=\braket{a_\delta(\tau)a_\delta^\dagger(0)}$ and $C_<(\tau)=\braket{a_\delta^\dagger(\tau)a_\delta(0)}$, Wick's theorem gives $\braket{Lq}=0$ and
\begin{equation}
    \braket{L(\tau)L(0)}=|\alpha|^2\big[C_>(\tau)+C_<(\tau)\big],\qquad
    \braket{q(\tau)q(0)}=C_<(\tau)\,C_>(\tau),
    \label{Eq:coh_wick}
\end{equation}
with the spectra
\begin{equation}
    S_>(\nu)=\kappa|\chi_c(\nu)|^2\big[n_c^b(\omega_d+\nu)+1\big],\qquad
    S_<(\nu)=\kappa|\chi_c(-\nu)|^2\,n_c^b(\omega_d-\nu).
    \label{Eq:coh_Sgl}
\end{equation}
Hence $S^{\mathrm{coh}}_{a^\dagger a,a^\dagger a}=S^{\mathrm{KMS}}_{a^\dagger a,a^\dagger a}+S^{\mathrm{sb}}_{a^\dagger a,a^\dagger a}$, with $S^{\mathrm{sb}}_{a^\dagger a,a^\dagger a}=|\alpha|^2(S_>+S_<)$ and $S^{\mathrm{KMS}}_{a^\dagger a,a^\dagger a}(\nu)=\int\frac{d\omega}{2\pi}S_<(\omega)S_>(\nu-\omega)$. With the offset $\Omega=\Delta-\omega$ from the cavity resonance (photon energy $\omega_c+\Omega$, within the physical optical band),
\begin{align}
    S^{\mathrm{KMS}}_{a^\dagger a,a^\dagger a}(\nu)&=\kappa^2\int\frac{d\Omega}{2\pi}\,\mathcal L(\Omega,\nu)\,n_c^b(\omega_c+\Omega)\big[n_c^b(\omega_c+\Omega+\nu)+1\big],\qquad
    \mathcal L(\Omega,\nu)=\frac{1}{(\Omega^2+\kappa^2/4)\big[(\Omega+\nu)^2+\kappa^2/4\big]},
    \label{Eq:coh_SKMS}\\
    S^{\mathrm{sb}}_{a^\dagger a,a^\dagger a}(\nu)&=|\alpha|^2\kappa\Big\{|\chi_c(\nu)|^2\big[n_c^b(\omega_d+\nu)+1\big]+|\chi_c(-\nu)|^2\,n_c^b(\omega_d-\nu)\Big\}.
    \label{Eq:coh_DeltaS}
\end{align}
The reference part, from the thermal photons alone, is the spectrum of the undriven cavity, while the sideband part mixes the coherent amplitude with the optical fluctuations.

\paragraph{Thermal rates and equilibrium damping $\gamma_{\mathrm{eq}}$ \label{Sec:CoherentReference}}
With the Bose identity
\begin{equation}
    n_c^b(E+\nu)\big[n_c^b(E)+1\big]=e^{-\beta_c\nu}\,n_c^b(E)\big[n_c^b(E+\nu)+1\big]
    \label{Eq:Bose_identity}
\end{equation}
and $\mathcal L(\Omega+\nu,-\nu)=\mathcal L(\Omega,\nu)$, the shift $\Omega\to\Omega+\nu$ in Eq.~\eqref{Eq:coh_SKMS} gives
\begin{equation}
    S^{\mathrm{KMS}}_{a^\dagger a,a^\dagger a}(-\nu)=e^{-\beta_c\nu}S^{\mathrm{KMS}}_{a^\dagger a,a^\dagger a}(\nu),
    \label{Eq:coh_Sth_balance}
\end{equation}
i.e., the thermal photons alone satisfy the KMS condition at $T_c$. They induce the damping
\begin{equation}
    \gamma_{\mathrm{eq}}=g_0^2\big[S^{\mathrm{KMS}}_{a^\dagger a,a^\dagger a}(\omega_m)-S^{\mathrm{KMS}}_{a^\dagger a,a^\dagger a}(-\omega_m)\big]
    =g_0^2\kappa^2\int\frac{d\Omega}{2\pi}\,\mathcal L(\Omega,\omega_m)\big[n_c^b(\omega_c+\Omega)-n_c^b(\omega_c+\Omega+\omega_m)\big],
    \label{Eq:gamma_eq}
\end{equation}
independent of $\alpha$ to the order of condition \cond{G}, and the rates
\begin{equation}
    \Gamma_\downarrow^{\mathrm{th}}=\gamma_{\mathrm{eq}}\big[n_c^b(\omega_m)+1\big],\qquad
    \Gamma_\uparrow^{\mathrm{th}}=\gamma_{\mathrm{eq}}\,n_c^b(\omega_m).
    \label{Eq:coh_reference_rates}
\end{equation}
For $\kappa\ll\omega_m$ and occupations smooth on the scale $\kappa$, the two peaks of $\mathcal L$ give
\begin{equation}
    \gamma_{\mathrm{eq}}\simeq\frac{g_0^2\kappa}{\omega_m^2}\big[n_c^b(\omega_c-\omega_m)-n_c^b(\omega_c+\omega_m)\big].
    \label{Eq:gamma_eq_resolved}
\end{equation}

\paragraph{Sideband rates and mechanical heat current \label{Sec:CoherentRates}}
With the narrow mechanical lines, Eq.~\eqref{Eq:om_cavity_side} gives
\begin{equation}
    \dot Q_{\mathcal M\to\mathcal C}=\omega_m\big[n_m\Gamma^{\mathrm{opt}}_\downarrow-(n_m+1)\Gamma^{\mathrm{opt}}_\uparrow\big],\qquad
    \Gamma^{\mathrm{opt}}_{\downarrow,\uparrow}=g_0^2S^{\mathrm{coh}}_{a^\dagger a,a^\dagger a}(\pm\omega_m)=\Gamma_{\downarrow,\uparrow}^{\mathrm{th}}+\Gamma_{\downarrow,\uparrow}^{\mathrm{sb}}.
    \label{Eq:io_optical}
\end{equation}
At $\Delta=-\omega_m$, the anti-Stokes and Stokes sidebands lie at $\omega_c$ and $\omega_c-2\omega_m$, and Eq.~\eqref{Eq:coh_DeltaS} with condition \cond{H} gives
\begin{equation}
    \Gamma_\downarrow^{\mathrm{sb}}=A_-(n_c^b+1)+A_+n_c^b,\qquad
    \Gamma_\uparrow^{\mathrm{sb}}=A_+(n_c^b+1)+A_-n_c^b,\qquad
    A_\pm=|G|^2\kappa|\chi_c(\mp\omega_m)|^2.
    \label{Eq:coh_residual_rates}
\end{equation}
Here $A_-$ ($A_+$) is the rate at which the mechanics scatters a drive photon into the anti-Stokes (Stokes) sideband, i.e., $|G|^2$ times the cavity density of states $\kappa|\chi_c|^2$ at the scattered frequency. With $\chi_c$ of Eq.~\eqref{Eq:coh_linearized}, $A_-=4|G|^2/\kappa$ and $A_+=|G|^2\kappa/(\kappa^2/4+4\omega_m^2)$. The heat current then splits into sideband heat and thermal-background conduction,
\begin{equation}
    \dot Q_{\mathcal M\to\mathcal C}=\dot Q^{\mathrm{sb}}_{\mathcal M\to\mathcal C}-\dot Q^{\mathrm{th}}_{\mathcal C\to\mathcal M},\qquad
    \dot Q^{\mathrm{sb}}_{\mathcal M\to\mathcal C}=\omega_m(J_--J_+),\qquad
    \dot Q^{\mathrm{th}}_{\mathcal C\to\mathcal M}=\omega_m\gamma_{\mathrm{eq}}\big[n_c^b(\omega_m)-n_m\big],
    \label{Eq:coh_mechanical_currents}
\end{equation}
with the net anti-Stokes and Stokes photon currents
\begin{equation}
    J_-=A_-\big[n_m(n_c^b+1)-(n_m+1)n_c^b\big]=A_-(n_m-n_c^b),\qquad
    J_+=A_+\big[(n_m+1)(n_c^b+1)-n_mn_c^b\big]=A_+(n_m+n_c^b+1).
    \label{Eq:coh_Jpm}
\end{equation}
In $J_-$, a drive photon and a phonon are converted into a photon at $\omega_c$, minus the reverse process, so that $J_-$ changes sign at $n_m=n_c^b$. $J_+$ is the net creation of phonon--photon pairs at $\omega_c-2\omega_m$, positive at all occupations. The sideband damping $\Gamma_{\mathrm{opt}}=A_--A_+$ and occupation $n_{\mathrm{ba},\mathrm{opt}}=\Gamma_\uparrow^{\mathrm{sb}}/\Gamma_{\mathrm{opt}}$ follow from $A_+/(A_--A_+)=\kappa^2/(16\omega_m^2)$,
\begin{equation}
    \Gamma_{\mathrm{opt}}=\frac{4|G|^2}{\kappa\big[1+\kappa^2/(16\omega_m^2)\big]},\qquad
    n_{\mathrm{ba},\mathrm{opt}}=n_c^b+(2n_c^b+1)\frac{\kappa^2}{16\omega_m^2},
    \label{Eq:coh_Gopt_nopt}
\end{equation}
and the stationary occupation is $n_m=[\gamma n_m^b+\Gamma_{\mathrm{opt}}n_{\mathrm{ba},\mathrm{opt}}+\gamma_{\mathrm{eq}}n_c^b(\omega_m)]/(\gamma+\Gamma_{\mathrm{opt}}+\gamma_{\mathrm{eq}})$.

\paragraph{Pump depletion \label{Sec:PumpDepletion}}
The drive loses the photons scattered out of its coherent mode. With $\alpha\braket{x}$ absorbed in $\Delta$, the stationary mean of Eq.~\eqref{Eq:coh_QLE} gives
\begin{equation}
    \alpha=\alpha_0+\delta\alpha,\qquad
    \alpha_0=\sqrt\kappa\,\chi_c(0)\,\alpha_{\mathrm{in}},\qquad
    \delta\alpha=-ig_0\chi_c(0)\braket{a_\delta\,x}.
    \label{Eq:coh_dalpha}
\end{equation}
To first order in $G=g_0\alpha_0$, Eq.~\eqref{Eq:coh_linearized}, with the input noise white by condition \cond{H}, the moments of condition \cond{D} and $\gamma\ll\kappa$, gives the stationary cross moments
\begin{equation}
    \braket{a_\delta b^\dagger}=-iG\chi_c(\omega_m)(n_m-n_c^b),\qquad
    \braket{a_\delta b}=-iG\chi_c(-\omega_m)(n_m+n_c^b+1),
    \label{Eq:coh_cross_moments}
\end{equation}
where, in the first, the optical vacuum noise cancels the mechanical one. The outgoing amplitude is $\alpha_{\mathrm{out}}=r_0\alpha_{\mathrm{in}}-\sqrt\kappa\,\delta\alpha$, with $r_0=1-\kappa\chi_c(0)$ and $|r_0|=1$, so that the cavity alone only shifts the phase of the drive. To first order in $\delta\alpha$, $r_0^*\chi_c(0)=-\chi_c^*(0)$ and $\mathrm{Re}\,\chi_c(\omega)=\frac{\kappa}{2}|\chi_c(\omega)|^2$ give the depletion
\begin{equation}
    |\alpha_{\mathrm{in}}|^2-|\alpha_{\mathrm{out}}|^2=2\sqrt\kappa\,\mathrm{Re}\big[r_0^*\alpha_{\mathrm{in}}^*\delta\alpha\big]
    =2|G|^2\,\mathrm{Re}\Big[\chi_c(\omega_m)(n_m-n_c^b)+\chi_c(-\omega_m)(n_m+n_c^b+1)\Big]=J_-+J_+,
    \label{Eq:coh_depletion}
\end{equation}
and Eq.~\eqref{Eq:io_coherent_work}, with the energy weight $\omega_d$ of the coherent peaks $2\pi|\alpha_r|^2\delta(\omega)$ ($r=\mathrm{in},\mathrm{out}$) of the input and output spectra in the drive frame, the work supplied by the drive,
\begin{equation}
    \dot W_{d\to\mathcal C}=\int\frac{d\omega}{2\pi}\,(\omega_d+\omega)\,2\pi\big(|\alpha_{\mathrm{in}}|^2-|\alpha_{\mathrm{out}}|^2\big)\delta(\omega)=\omega_d\big(|\alpha_{\mathrm{in}}|^2-|\alpha_{\mathrm{out}}|^2\big)=\omega_d(J_-+J_+),
    \label{Eq:coh_work}
\end{equation}
valid for $|\delta\alpha|\ll|\alpha_0|$.

\paragraph{Optical output fluctuations, sideband heat and cavity balance \label{Sec:CoherentOutput}}
The outgoing fluctuations carry the scattered photons, whose number gives an independent check of the depletion. They are the output of the optical port other than the coherent peak, and are received by $\mathrm B_c$: the drive gives the work $\dot W_{d\to\mathcal C}$ of Eq.~\eqref{Eq:coh_work}, and the cavity discharges it into $\mathrm B_c$ as the sideband photons, at the energies $\omega_c$ (anti-Stokes, $\omega\simeq\omega_m$) and $\omega_c-2\omega_m$ (Stokes, $\omega\simeq-\omega_m$), together with the heat drawn from the mechanics. Their spectrum gives $J_\pm$, independently of the depletion, as well as the heat received by $\mathrm B_c$ and the energy balance of the cavity. In the frequency domain, Eq.~\eqref{Eq:coh_linearized} gives $a_\delta=\chi_c[\sqrt\kappa\,\xi_{\mathrm{in}}-iG\,x]$ and
\begin{equation}
    x=\frac{\sqrt\gamma\big[\chi_m\,b_{\mathrm{in}}+\bar\chi_m\,b_{\mathrm{in}}^\dagger\big]-i\sqrt\kappa\,M\big(G^*\chi_c\,\xi_{\mathrm{in}}+G\bar\chi_c\,\xi_{\mathrm{in}}^\dagger\big)}{1+|G|^2M(\chi_c-\bar\chi_c)},\qquad
    \bar\chi_{c,m}(\omega)=\chi_{c,m}^*(-\omega),\qquad M=\chi_m-\bar\chi_m,
\end{equation}
with all functions at $\omega$. Substituting $x$ in $\xi_{\mathrm{out}}=\xi_{\mathrm{in}}-\sqrt\kappa\,a_\delta=r\,\xi_{\mathrm{in}}+i\sqrt\kappa\,G\chi_c\,x$, with $r=1-\kappa\chi_c$, gives the coefficients of the optical input, $u$ and $v$, and of the mechanical input, $t$ and $s$,
\begin{equation}
    u=r+\frac{\kappa|G|^2M\chi_c^2}{D},\qquad
    v=\frac{\kappa G^2M\chi_c\bar\chi_c}{D},\qquad
    t=\frac{i\sqrt{\kappa\gamma}\,G\chi_c\chi_m}{D},\qquad
    s=\frac{i\sqrt{\kappa\gamma}\,G\chi_c\bar\chi_m}{D},\qquad
    D=1+|G|^2M(\chi_c-\bar\chi_c),
    \label{Eq:coh_uvts}
\end{equation}
where $u$ reflects the incident fluctuations, $v$ mixes them with their conjugate, i.e., creates photon pairs, and $t$ and $s$ convert the mechanical noise into light. The outgoing fluctuation and its normally ordered spectrum are
\begin{equation}
    \xi_{\mathrm{out}}=\xi_{\mathrm{in}}-\sqrt\kappa\,a_\delta=u\,\xi_{\mathrm{in}}+v\,\xi_{\mathrm{in}}^\dagger+t\,b_{\mathrm{in}}+s\,b_{\mathrm{in}}^\dagger,\qquad
    S^{\mathrm B_c}_{\mathrm{out}}(\omega)=|u|^2n_c^b(\omega_d+\omega)+|v|^2\big[n_c^b(\omega_d-\omega)+1\big]+|t|^2n_m^b+|s|^2(n_m^b+1).
    \label{Eq:coh_output_fluct}
\end{equation}
Near the anti-Stokes ($\omega\simeq\omega_m$) and Stokes ($\omega\simeq-\omega_m$) peaks, we keep the resonant mechanical term, $M\simeq\chi_m$ or $-\bar\chi_m$, neglect the optical spring and take $\chi_c$ constant across the line ($\gamma_{\mathrm{eff}}\ll\kappa$). Then $M/D\simeq[\chi_m^{-1}+|G|^2(\chi_c-\bar\chi_c)]^{-1}$ near $\omega_m$, where $|G|^2\,\mathrm{Re}(\chi_c-\bar\chi_c)=(A_--A_+)/2$ adds the optical damping to $\gamma/2$, while the imaginary part is the optical spring, and similarly near $-\omega_m$. The line is then $\chi^\pm_{\mathrm{eff}}(\omega)=[\gamma_{\mathrm{eff}}/2-i(\omega\mp\omega_m)]^{-1}$, with $\gamma_{\mathrm{eff}}=\gamma+A_--A_+$, and, e.g., $u=r+\kappa|G|^2\chi_c^2\chi^+_{\mathrm{eff}}$, $v=\kappa G^2\chi_c\bar\chi_c\chi^+_{\mathrm{eff}}$ and $t=i\sqrt{\kappa\gamma}\,G\chi_c\chi^+_{\mathrm{eff}}$ at the anti-Stokes peak, with $r=1-\kappa\chi_c$ and $|r|=1$. Taking the squared moduli, e.g., $|u|^2=1+2\kappa|G|^2\,\mathrm{Re}[r^*\chi_c^2\chi^+_{\mathrm{eff}}]+\kappa^2|G|^4|\chi_c|^4|\chi^+_{\mathrm{eff}}|^2$, with $A_\pm$ of Eq.~\eqref{Eq:coh_residual_rates} and $|\bar\chi_c(\omega)|=|\chi_c(-\omega)|$, with $r^*\chi_c^2=-|\chi_c|^2$ and $\mathrm{Re}\,\chi^\pm_{\mathrm{eff}}=\frac{\gamma_{\mathrm{eff}}}{2}|\chi^\pm_{\mathrm{eff}}|^2$,
\begin{align}
    \omega\simeq\omega_m:&\quad |u|^2-1=A_-(A_--\gamma_{\mathrm{eff}})|\chi^+_{\mathrm{eff}}|^2,\quad |v|^2=A_-A_+|\chi^+_{\mathrm{eff}}|^2,\quad |t|^2=\gamma A_-|\chi^+_{\mathrm{eff}}|^2,\quad |s|^2\simeq0,\nonumber\\
    \omega\simeq-\omega_m:&\quad |u|^2-1=A_+(A_++\gamma_{\mathrm{eff}})|\chi^-_{\mathrm{eff}}|^2,\quad |v|^2=A_+A_-|\chi^-_{\mathrm{eff}}|^2,\quad |t|^2\simeq0,\quad |s|^2=\gamma A_+|\chi^-_{\mathrm{eff}}|^2,
    \label{Eq:coh_output_coeffs}
\end{align}
where $|u|^2-1$ includes the absorption of incident thermal photons, which is as important as the generated terms. With $\delta S^{\mathrm B_c}=S^{\mathrm B_c}_{\mathrm{out}}-S^{\mathrm{KMS}}_{\mathrm{in}}$, $S^{\mathrm{KMS}}_{\mathrm{in}}(\omega)=n_c^b(\omega_d+\omega)$, condition \cond{H}, $\int\frac{d\omega}{2\pi}|\chi^\pm_{\mathrm{eff}}|^2=1/\gamma_{\mathrm{eff}}$ and $n_m=(\gamma n_m^b+\Gamma_\uparrow^{\mathrm{sb}})/\gamma_{\mathrm{eff}}$, the excess photon fluxes in the two sidebands are
\begin{align}
    J_-=\int_{\omega\simeq\omega_m}\frac{d\omega}{2\pi}\,\delta S^{\mathrm B_c}(\omega)&=A_-\Big[\frac{\gamma n_m^b+\Gamma_\uparrow^{\mathrm{sb}}}{\gamma_{\mathrm{eff}}}-n_c^b\Big]=A_-(n_m-n_c^b),\nonumber\\
    J_+=\int_{\omega\simeq-\omega_m}\frac{d\omega}{2\pi}\,\delta S^{\mathrm B_c}(\omega)&=A_+\Big[n_c^b+\frac{\gamma(n_m^b+1)+\Gamma_\downarrow^{\mathrm{sb}}}{\gamma_{\mathrm{eff}}}\Big]=A_+(n_m+n_c^b+1),
    \label{Eq:coh_sideband_fluxes}
\end{align}
in agreement with Eq.~\eqref{Eq:coh_Jpm}. Their total, $J_-+J_+$, equals the depletion of Eq.~\eqref{Eq:coh_depletion}. The scattered photons have the energies $\omega_d\pm\omega_m$, where the incident spectral temperature is $T_c$, so that, by Eq.~\eqref{Eq:band_heat_work}, they are heat received by $\mathrm B_c$,
\begin{equation}
    \dot Q^{\mathrm{sb}}_{\mathcal C\to\mathrm B_c}=\int\frac{d\omega}{2\pi}(\omega_d+\omega)\,\delta S^{\mathrm B_c}(\omega)=\dot Q^{\mathrm{sb}-}_{\mathcal C\to\mathrm B_c}+\dot Q^{\mathrm{sb}+}_{\mathcal C\to\mathrm B_c},\qquad
    \dot Q^{\mathrm{sb}\mp}_{\mathcal C\to\mathrm B_c}=\int_{\omega\simeq\pm\omega_m}\frac{d\omega}{2\pi}(\omega_d+\omega)\,\delta S^{\mathrm B_c}(\omega)\simeq(\omega_d\pm\omega_m)J_\mp,
    \label{Eq:coh_sideband_heat}
\end{equation}
while the outgoing coherent peak $S^d_{\mathrm{out}}(\omega)=2\pi|\alpha_{\mathrm{out}}|^2\delta(\omega)$ returns to $d$. The linearized equations miss the scattering of thermal photons by $g_0a_\delta x$, of order $g_0^2$, which gives the conduction current $\dot Q^{\mathrm{th}}_{\mathrm B_c\to\mathcal C}=\dot Q^{\mathrm{th}}_{\mathcal C\to\mathcal M}$ of Eq.~\eqref{Eq:th_conduction}, i.e., minus the energy integral $\int\frac{d\omega}{2\pi}(\omega_d+\omega)\,\delta S(\omega)$ of the order-$g_0^2$ output change with $n_{\mathrm{in}}=n_c^b$, Eq.~\eqref{Eq:th_unfiltered_balance}.

Equations~\eqref{Eq:coh_work} and~\eqref{Eq:coh_sideband_heat} give $\dot Q^{\mathrm{sb}}_{\mathcal C\to\mathrm B_c}-\dot W_{d\to\mathcal C}=\omega_m(J_--J_+)=\dot Q^{\mathrm{sb}}_{\mathcal M\to\mathcal C}$, and with the conduction currents the cavity is balanced,
\begin{equation}
    \dot W_{d\to\mathcal C}+\dot Q_{\mathcal M\to\mathcal C}-\dot Q_{\mathcal C\to\mathrm B_c}=0,\qquad
    \dot Q_{\mathcal C\to\mathrm B_c}=\int\frac{d\omega}{2\pi}(\omega_d+\omega)\big[S^{\mathrm B_c}_{\mathrm{out}}(\omega)-S^{\mathrm{KMS}}_{\mathrm{in}}(\omega)\big]=\dot Q^{\mathrm{sb}}_{\mathcal C\to\mathrm B_c}-\dot Q^{\mathrm{th}}_{\mathrm B_c\to\mathcal C},
    \label{Eq:coh_balance}
\end{equation}
to order $g_0^2|\alpha|^2$ (sideband scattering and depletion) and $g_0^2$ (conduction), with terms of order $g_0^4$, $|G|^4$ and $|\delta\alpha|^2$ neglected. The mechanics is balanced by $\dot Q_{\mathrm B_m\to\mathcal M}=\omega_m\gamma(n_m^b-n_m)=\dot Q_{\mathcal M\to\mathcal C}$.

\paragraph{Neglect of thermal-background conduction \label{Sec:CoherentConduction}}
For $\kappa\ll\omega_m$ and $\beta_c\omega_m\ll1$, Eq.~\eqref{Eq:gamma_eq_resolved} gives $\gamma_{\mathrm{eq}}\simeq2(g_0^2\kappa/\omega_m)\beta_cn_c^b(n_c^b+1)$ and $n_c^b(\omega_m)\simeq(\beta_c\omega_m)^{-1}\gg n_m$, so that the conduction current is $|\dot Q^{\mathrm{th}}_{\mathcal C\to\mathcal M}|\simeq\omega_m\gamma_{\mathrm{eq}}n_c^b(\omega_m)$. With the stationary $n_m-n_{\mathrm{ba},\mathrm{opt}}=(n_m^b-n_{\mathrm{ba},\mathrm{opt}})/(1+C_{\mathrm{opt}})$, $C_{\mathrm{opt}}=\Gamma_{\mathrm{opt}}/\gamma$, its ratio to the sideband current is
\begin{equation}
    \frac{\big|\dot Q^{\mathrm{th}}_{\mathcal C\to\mathcal M}\big|}{\big|\dot Q^{\mathrm{sb}}_{\mathcal M\to\mathcal C}\big|}\simeq\frac{\gamma_{\mathrm{eq}}n_c^b(\omega_m)}{n_m^b-n_{\mathrm{ba},\mathrm{opt}}}\Big(\frac{1}{\Gamma_{\mathrm{opt}}}+\frac{1}{\gamma}\Big),\qquad
    \frac{\gamma_{\mathrm{eq}}n_c^b(\omega_m)}{\Gamma_{\mathrm{opt}}}\simeq\frac{\kappa^2}{2\omega_m^2}\,\frac{n_c^b(n_c^b+1)}{|\alpha|^2}.
    \label{Eq:coh_conduction_ratio}
\end{equation}
The first term is small for $|\alpha|^2\gg n_c^b$, $\kappa\ll\omega_m$ and $n_m^b-n_{\mathrm{ba},\mathrm{opt}}\gtrsim1$. The second does not depend on the drive and dominates for $C_{\mathrm{opt}}\gg1$, where the optical background acts as a second thermal load in parallel with $\mathrm B_m$. Conduction is therefore negligible at any cooperativity for
\begin{equation}
    \gamma_{\mathrm{eq}}n_c^b(\omega_m)\ll(n_m^b-n_{\mathrm{ba},\mathrm{opt}})\min(\gamma,\Gamma_{\mathrm{opt}}).
    \label{Eq:coh_conduction_condition}
\end{equation}

\section{Thermal drive \label{Sec:ThermalDrive}}
The cavity is now driven by a stationary, zero-mean, Gaussian, phase-insensitive field of occupation $n_{\mathrm{in}}(\omega)$, and the interaction is not linearized. The unfiltered and filtered drives are two choices of $n_{\mathrm{in}}$. Optical frequencies are offsets from $\omega_c$ (cavity frame, photon energy $\omega_c+\omega$), and $\chi_c(\omega)=(\kappa/2-i\omega)^{-1}$.

\paragraph{Model \label{Sec:ThermalModel}}
With the static radiation-pressure displacement absorbed in $\omega_c$, the quantum Langevin equations are
\begin{equation}
    \dot a=-\frac{\kappa}{2}a-ig_0\,x\,a+\sqrt\kappa\,a_{\mathrm{in}},\qquad
    \dot b=-\Big(i\omega_m+\frac{\gamma}{2}\Big)b-ig_0\,\delta n_c+\sqrt\gamma\,b_{\mathrm{in}},\qquad
    \delta n_c=a^\dagger a-\braket{a^\dagger a},
    \label{Eq:th_QLE}
\end{equation}
where $a_{\mathrm{in}}$ has the correlators of Eq.~\eqref{Eq:coh_input_correlators} with $n_c^b(\omega_d+\omega)\to n_{\mathrm{in}}(\omega)$. Integrals over optical offsets run over the physical optical band, and condition \cond{A} is applied as an expansion in $g_0$.

\paragraph{Force spectrum and rates \label{Sec:ThermalRates}}
At zeroth order in $g_0$, $a_0(\omega)=\sqrt\kappa\,\chi_c(\omega)a_{\mathrm{in}}(\omega)$, and $\delta n_0=a_0^\dagger a_0-\braket{a_0^\dagger a_0}$ has the correlation $C_<(\tau)C_>(\tau)$ of Eq.~\eqref{Eq:coh_wick}. Its spectrum is Eq.~\eqref{Eq:coh_SKMS} with $n_c^b(\omega_c+\Omega)\to n_{\mathrm{in}}(\Omega)$,
\begin{equation}
    S_{a^\dagger a,a^\dagger a}(\nu)=\kappa^2\int\frac{d\omega}{2\pi}\,\mathcal L(\omega,\nu)\,n_{\mathrm{in}}(\omega)\big[n_{\mathrm{in}}(\omega+\nu)+1\big],
    \label{Eq:th_force_spectrum}
\end{equation}
and, with the kernel $K(\Omega)=g_0^2\kappa^2\mathcal L(\Omega,\omega_m)$ and $\Omega\to\Omega+\omega_m$ in $\Gamma_\uparrow$, the rates are
\begin{equation}
    \Gamma_\downarrow=\int\frac{d\Omega}{2\pi}\,K(\Omega)\,n_{\mathrm{in}}(\Omega)\big[n_{\mathrm{in}}(\Omega+\omega_m)+1\big],\qquad
    \Gamma_\uparrow=\int\frac{d\Omega}{2\pi}\,K(\Omega)\,n_{\mathrm{in}}(\Omega+\omega_m)\big[n_{\mathrm{in}}(\Omega)+1\big].
    \label{Eq:th_rates}
\end{equation}
A transition $\downarrow$ moves a photon from $\Omega$ to $\Omega+\omega_m$ (anti-Stokes), and a transition $\uparrow$ moves it back (Stokes).

\paragraph{Output field \label{Sec:ThermalOutput}}
Expanding $a=a_0+g_0a_1+g_0^2a_2$ and $x=x_0+g_0x_1$, Eq.~\eqref{Eq:th_QLE} gives
\begin{align}
    a_1(\omega)&=-i\chi_c(\omega)\int\frac{d\nu}{2\pi}\,x_0(\nu)\,a_0(\omega-\nu),\qquad
    x_1(\nu)=-iM(\nu)\,\delta n_0(\nu),\qquad M(\nu)=\chi_m(\nu)-\chi_m^*(-\nu),\nonumber\\
    a_2(\omega)&=a_{2A}(\omega)+a_{2B}(\omega),\nonumber\\
    a_{2A}(\omega)&=-i\chi_c(\omega)\int\frac{d\nu}{2\pi}\,x_0(\nu)\,a_1(\omega-\nu),\qquad
    a_{2B}(\omega)=-i\chi_c(\omega)\int\frac{d\nu}{2\pi}\,x_1(\nu)\,a_0(\omega-\nu),
    \label{Eq:th_expansion}
\end{align}
where $a_{2A}$ describes repeated scattering and $a_{2B}$ the response of the mechanics to $\delta n_0$. The bare correlations are $\braket{[a_0(\omega)]^\dagger a_0(\omega')}=2\pi\kappa|\chi_c(\omega)|^2n_{\mathrm{in}}(\omega)\,\delta(\omega-\omega')$ and $\braket{x_0(\nu)x_0(\nu')}=2\pi S^{(0)}_{xx}(\nu)\,\delta(\nu+\nu')$, with
\begin{equation}
    S^{(0)}_{xx}(\nu)=\gamma\big[(n_m^b+1)|\chi_m(\nu)|^2+n_m^b|\chi_m(-\nu)|^2\big],\qquad
    S^{(0)}_{xx}(\nu)-S^{(0)}_{xx}(-\nu)=2\,\mathrm{Re}\,M(\nu).
    \label{Eq:th_bare_mechanics}
\end{equation}
With $a_{\mathrm{out}}=a_{\mathrm{in}}-\sqrt\kappa\,a=r\,a_{\mathrm{in}}-\sqrt\kappa(g_0a_1+g_0^2a_2)$, $r=1-\kappa\chi_c$, $|r|=1$ and $\braket{a^\dagger_{\mathrm{in}}a_1}=0$, the output spectrum differs from $n_{\mathrm{in}}$, to order $g_0^2$, by the balance spectrum
\begin{align}
    &\delta S\equiv S_{\mathrm{out}}-n_{\mathrm{in}}=g_0^2\kappa\,s_{11}-2g_0^2\sqrt\kappa\,\mathrm{Re}\big[r^*s_{02}\big],\nonumber\\
    &\braket{[a_1(\omega)]^\dagger a_1(\omega')}=2\pi s_{11}(\omega)\delta(\omega-\omega'),\qquad
    \braket{[a_{\mathrm{in}}(\omega)]^\dagger a_2(\omega')}=2\pi s_{02}(\omega)\delta(\omega-\omega').
    \label{Eq:th_balance_spectrum}
\end{align}
The optical and mechanical averages factorize at this order, and
\begin{align}
    s_{02A}(\omega)&=-\sqrt\kappa\,\chi_c^2(\omega)\,n_{\mathrm{in}}(\omega)\int\frac{d\nu}{2\pi}\chi_c(\omega-\nu)S^{(0)}_{xx}(\nu),\nonumber\\
    s_{02B}(\omega)&=-\kappa^{3/2}\chi_c^2(\omega)\,n_{\mathrm{in}}(\omega)\int\frac{d\nu}{2\pi}M(\nu)|\chi_c(\omega-\nu)|^2n_{\mathrm{in}}(\omega-\nu),
    \label{Eq:th_s02}
\end{align}
where, in $s_{02B}$, the disconnected pairing cancels against the subtraction in $\delta n_0$. With $H(\omega,\omega')=g_0^2\kappa^2|\chi_c(\omega)|^2|\chi_c(\omega')|^2$, $r^*\chi_c=-\chi_c^*$, $2\,\mathrm{Re}\,\chi_c=\kappa|\chi_c|^2$ and Eq.~\eqref{Eq:th_bare_mechanics}, the three contributions to $\delta S$ are
\begin{align}
    g_0^2\kappa\,s_{11}(\omega)&=\int\frac{d\omega'}{2\pi}H(\omega,\omega')\,n_{\mathrm{in}}(\omega')\,S^{(0)}_{xx}(\omega'-\omega),\nonumber\\
    -2g_0^2\sqrt\kappa\,\mathrm{Re}\big[r^*s_{02A}\big]&=-\int\frac{d\omega'}{2\pi}H(\omega,\omega')\,n_{\mathrm{in}}(\omega)\,S^{(0)}_{xx}(\omega-\omega'),\nonumber\\
    -2g_0^2\sqrt\kappa\,\mathrm{Re}\big[r^*s_{02B}\big]&=\int\frac{d\omega'}{2\pi}H(\omega,\omega')\,n_{\mathrm{in}}(\omega)\,n_{\mathrm{in}}(\omega')\big[S^{(0)}_{xx}(\omega'-\omega)-S^{(0)}_{xx}(\omega-\omega')\big].
    \label{Eq:th_three_terms}
\end{align}
In the stationary state, $S^{(0)}_{xx}$ is replaced, in the noise and in the response terms, by the dressed spectrum
\begin{equation}
    S_{xx}(\nu)=\gamma_{\mathrm{eff}}\big[(n_m+1)|\chi_{\mathrm{eff}}(\nu)|^2+n_m|\chi_{\mathrm{eff}}(-\nu)|^2\big],\qquad
    \chi_{\mathrm{eff}}(\nu)=\big[\gamma_{\mathrm{eff}}/2-i(\nu-\omega_m)\big]^{-1},\qquad
    \gamma_{\mathrm{eff}}=\gamma+\Gamma_\downarrow-\Gamma_\uparrow,
    \label{Eq:th_dressed_mechanics}
\end{equation}
with the stationary $n_m$, which tends to $2\pi[(n_m+1)\delta(\nu-\omega_m)+n_m\delta(\nu+\omega_m)]$ in the narrow-line limit, condition \cond{F}. The sum of Eq.~\eqref{Eq:th_three_terms} is then the gain-minus-loss form
\begin{equation}
    \delta S(\omega)=\int\frac{d\omega'}{2\pi}H(\omega,\omega')\Big\{n_{\mathrm{in}}(\omega')\big[n_{\mathrm{in}}(\omega)+1\big]S_{xx}(\omega'-\omega)-n_{\mathrm{in}}(\omega)\big[n_{\mathrm{in}}(\omega')+1\big]S_{xx}(\omega-\omega')\Big\},
    \label{Eq:th_output_change}
\end{equation}
i.e., a photon is scattered from $\omega'$ to $\omega$ while the mechanics gives the energy $\omega-\omega'$, and back while it absorbs it. We write $\delta S[n_{\mathrm{in}}]$ when the dependence on the input matters.

\paragraph{Photon number and energy balance \label{Sec:ThermalBalance}}
Since $H(\omega,\omega')=H(\omega',\omega)$, exchanging $\omega$ and $\omega'$ turns the gain term of Eq.~\eqref{Eq:th_output_change} into the loss term, so that $\int\frac{d\omega}{2\pi}\,\delta S(\omega)=0$. Weighted by the photon energy, the carrier $\omega_c$ drops out, and with $\nu=\omega'-\omega$, Eq.~\eqref{Eq:th_force_spectrum} and the narrow lines of $S_{xx}(-\nu)$ at $\nu=\pm\omega_m$,
\begin{equation}
    P_{\mathrm{out}}-P_{\mathrm{in}}\equiv\int\frac{d\omega}{2\pi}(\omega_c+\omega)\,\delta S(\omega)
    =g_0^2\int\frac{d\nu}{2\pi}\,\nu\,S_{xx}(-\nu)\,S_{a^\dagger a,a^\dagger a}(\nu)
    =\omega_m\big[n_m\Gamma_\downarrow-(n_m+1)\Gamma_\uparrow\big]=\dot Q_{\mathcal M\to\mathcal C},
    \label{Eq:th_energy_balance}
\end{equation}
where the last equality uses the thermal state of the mechanics. This is Eq.~\eqref{Eq:io_optical}, obtained from the output field.

\paragraph{Narrow-line form of the output \label{Sec:ThermalSpectralCurrent}}
In the narrow-line limit, Eq.~\eqref{Eq:th_output_change} becomes
\begin{equation}
    \delta S(\omega)=\phi[n_{\mathrm{in}}](\omega-\omega_m)-\phi[n_{\mathrm{in}}](\omega),\qquad
    \phi[n](\Omega)=K(\Omega)\Big\{n_m\,n(\Omega)\big[n(\Omega+\omega_m)+1\big]-(n_m+1)\,n(\Omega+\omega_m)\big[n(\Omega)+1\big]\Big\},
    \label{Eq:th_spectral_current}
\end{equation}
where $\phi[n](\Omega)$ is the net photon current from $\Omega$ to $\Omega+\omega_m$, and $\int\frac{d\Omega}{2\pi}\,\phi[n_{\mathrm{in}}](\Omega)=n_m\Gamma_\downarrow-(n_m+1)\Gamma_\uparrow$ by Eq.~\eqref{Eq:th_rates}.

\subsection{Unfiltered thermal drive \label{Sec:UnfilteredThermalDrive}}
The input is the thermal optical background alone, $n_{\mathrm{in}}(\omega)=n_{\mathrm{bg}}(\omega)$, with $n_{\mathrm{bg}}(\omega)=n_c^b(\omega_c+\omega)$, i.e., the coherent drive at $\alpha=0$, or a thermal drive with $T_d=T_c$.

\paragraph{Force spectrum, rates and stationary state}
The photon-number spectrum is $S^{\mathrm{KMS}}_{a^\dagger a,a^\dagger a}$, which satisfies the KMS condition at $T_c$, Eq.~\eqref{Eq:coh_Sth_balance}, so that the whole optical bath is a heat reservoir. The rates are those of Eq.~\eqref{Eq:coh_reference_rates}, with $\Gamma_{\mathrm{th}}=\gamma_{\mathrm{eq}}$, $n_{\mathrm{ba},\mathrm{th}}=n_c^b(\omega_m)$ and $n_m=[\gamma\,n_m^b+\gamma_{\mathrm{eq}}\,n_c^b(\omega_m)]/(\gamma+\gamma_{\mathrm{eq}})$, so that the mechanics is cooled for $T_c<T_b$ and heated for $T_c>T_b$.

\paragraph{Optical energy balance}
With $n_{\mathrm{in}}=n_c^b$, pairing $\nu$ with $-\nu$ in Eq.~\eqref{Eq:th_energy_balance} and using Eq.~\eqref{Eq:coh_Sth_balance},
\begin{equation}
    P_{\mathrm{out}}-P_{\mathrm{in}}=g_0^2\int_0^\infty\frac{d\nu}{2\pi}\,\nu\,S^{\mathrm{KMS}}_{a^\dagger a,a^\dagger a}(\nu)\big[S_{xx}(-\nu)-e^{-\beta_c\nu}S_{xx}(\nu)\big]=\omega_m\gamma_{\mathrm{eq}}\big[n_m-n_c^b(\omega_m)\big],
    \label{Eq:th_unfiltered_balance}
\end{equation}
which vanishes when the mechanics is thermal at $T_c$, although the output field need not satisfy the KMS condition. The whole input belongs to $\mathrm B_c$, so that the energy it delivers to the cavity is heat,
\begin{equation}
    \dot Q^{\mathrm{th}}_{\mathrm B_c\to\mathcal C}=P_{\mathrm{in}}-P_{\mathrm{out}}=\omega_m\gamma_{\mathrm{eq}}\big[n_c^b(\omega_m)-n_m\big]=\dot Q^{\mathrm{th}}_{\mathcal C\to\mathcal M},
    \label{Eq:th_conduction}
\end{equation}
and the optical and mechanical currents are the two legs of one conduction channel. For the coherent drive, the output terms of order $g_0^2$ without $\alpha$ follow from the same expansion with $n_{\mathrm{in}}=n_c^b$, while those of order $g_0^2|\alpha|^2$ give Eqs.~\eqref{Eq:coh_sideband_heat} and~\eqref{Eq:coh_depletion}. Equation~\eqref{Eq:th_conduction} is therefore also the optical leg of the coherent drive, to order $g_0^2$.

\paragraph{Conduction regimes}
With the stationary $n_m$, $n_c^b(\omega_m)-n_m=\gamma[n_c^b(\omega_m)-n_m^b]/(\gamma+\gamma_{\mathrm{eq}})$, and Eq.~\eqref{Eq:th_conduction} becomes a series conduction between $\mathrm B_c$ and $\mathrm B_m$ through the cavity and the mechanics,
\begin{equation}
    \dot Q^{\mathrm{th}}_{\mathrm B_c\to\mathcal C}=\dot Q^{\mathrm{th}}_{\mathcal C\to\mathcal M}=-\dot Q_{\mathrm B_m\to\mathcal M}=\frac{\omega_m\gamma\gamma_{\mathrm{eq}}}{\gamma+\gamma_{\mathrm{eq}}}\big[n_c^b(\omega_m)-n_m^b\big],
    \label{Eq:th_series_conduction}
\end{equation}
where both occupations are taken at $\omega_m$, so that the sign is that of $T_c-T_b$. For $T_c<T_b$, heat flows from $\mathrm B_m$ through the mechanics and the cavity into $\mathrm B_c$, and the mechanics is cooled, $n_c^b(\omega_m)<n_m<n_m^b$. For $T_c>T_b$, the flow is reversed and the mechanics is heated, $n_m^b<n_m<n_c^b(\omega_m)$. For $T_c=T_b$, all currents vanish and $n_m=n_m^b$. In each case $n_m$ lies between the two bath occupations, so that the mechanics is never cooled below the colder bath, and $\dot\Sigma=\dot Q_{\mathcal M\to\mathcal C}(1/T_c-1/T_b)\geq0$. The current is limited by the weaker link: for $\gamma_{\mathrm{eq}}\ll\gamma$, $n_m\simeq n_m^b$ and the current is $\omega_m\gamma_{\mathrm{eq}}[n_c^b(\omega_m)-n_m^b]$, while for $\gamma_{\mathrm{eq}}\gg\gamma$, $n_m\to n_c^b(\omega_m)$ and the current saturates at $\omega_m\gamma[n_c^b(\omega_m)-n_m^b]$.

\subsection{Filtered thermal drive \label{Sec:FilteredThermalDrive}}
The input now adds a band-limited excess to the thermal optical background at $T_c$. The excess is prepared by filtering a thermal source at $T_d$ around $\omega_d=\omega_c-\omega_m$.

\paragraph{Filtered input field}
In the cavity frame, the incident occupation is
\begin{equation}
    n_{\mathrm{in}}(\omega)=n_{\mathrm{bg}}(\omega)+h(\omega),\qquad
    h(\omega)=W_\sigma(\omega)\big[n_d(\omega)-n_{\mathrm{bg}}(\omega)\big],
    \label{Eq:filt_input}
\end{equation}
with $n_{\mathrm{bg}}(\omega)=n_c^b(\omega_c+\omega)$, $n_d(\omega)=[e^{\beta_d(\omega_c+\omega)}-1]^{-1}$ and the window $W_\sigma(\omega)=\Theta(\sigma/2-|\omega+\omega_m|)$ of full width $\sigma<\omega_m$ around $\omega=-\omega_m$. We call $D$ the window, $B$ the rest of the optical band, $\bar D=(D+\omega_m)\cup(D-\omega_m)$, and $\Delta n=n_d-n_{\mathrm{bg}}$ on $D$. Since $\sigma<\omega_m$, $\bar D\subset B$ and $h(\Omega)h(\Omega\pm\omega_m)=0$. The dressed mechanical spectrum requires $\gamma_{\mathrm{eff}}\ll\sigma,\kappa,\omega_m-\sigma$, with $\gamma_{\mathrm{eff}}=\gamma+\Gamma_\sigma$. $D$ is a band at $T_d$ and $B$ a band at the reference $T_c$, so that, by Eq.~\eqref{Eq:band_heat_work}, $D$ supplies work and heat. The work defines the work reservoir $d$, and the heat is counted in the heat reservoir $\mathrm B_c$ at the reference $T_c$, while $B$ exchanges pure heat with $\mathrm B_c$.

\paragraph{Transition rates and mechanical heat}
With $n_{\mathrm{in}}$ of Eq.~\eqref{Eq:filt_input}, Eq.~\eqref{Eq:th_force_spectrum} reads
\begin{equation}
    S^{\sigma}_{a^\dagger a,a^\dagger a}(\nu)=S^{\mathrm{KMS}}_{a^\dagger a,a^\dagger a}(\nu)+\kappa^2\int\frac{d\Omega}{2\pi}\,\mathcal L(\Omega,\nu)\Big\{h(\Omega)\big[n_{\mathrm{bg}}(\Omega+\nu)+1\big]+n_{\mathrm{bg}}(\Omega)\,h(\Omega+\nu)+h(\Omega)\,h(\Omega+\nu)\Big\},
    \label{Eq:filt_force_spectrum}
\end{equation}
where $S^{\mathrm{KMS}}_{a^\dagger a,a^\dagger a}$ is the spectrum of the background alone. The term quadratic in $h$ vanishes at $\nu=\pm\omega_m$, and, after $\Omega\to\Omega-\omega_m$ in the terms with $h(\Omega+\omega_m)$, the rates $\Gamma_{\downarrow,\uparrow}^{\sigma}=g_0^2S^{\sigma}_{a^\dagger a,a^\dagger a}(\pm\omega_m)$ are
\begin{align}
    \Gamma_\downarrow^{\sigma}&=\gamma_{\mathrm{eq}}\big[n_c^b(\omega_m)+1\big]+\int_D\frac{d\Omega}{2\pi}\,\Delta n(\Omega)\Big\{K(\Omega)\big[n_{\mathrm{bg}}(\Omega+\omega_m)+1\big]+K(\Omega-\omega_m)\,n_{\mathrm{bg}}(\Omega-\omega_m)\Big\},\nonumber\\
    \Gamma_\uparrow^{\sigma}&=\gamma_{\mathrm{eq}}\,n_c^b(\omega_m)+\int_D\frac{d\Omega}{2\pi}\,\Delta n(\Omega)\Big\{K(\Omega)\,n_{\mathrm{bg}}(\Omega+\omega_m)+K(\Omega-\omega_m)\big[n_{\mathrm{bg}}(\Omega-\omega_m)+1\big]\Big\},
    \label{Eq:filt_rates}
\end{align}
where the terms with $K(\Omega)$ describe anti-Stokes scattering from $D$ to $D+\omega_m$, near the cavity resonance, and those with $K(\Omega-\omega_m)$ Stokes scattering from $D$ to $D-\omega_m$. With $\Gamma_\sigma=\Gamma_\downarrow^{\sigma}-\Gamma_\uparrow^{\sigma}$, $n_{\mathrm{ba},\sigma}=\Gamma_\uparrow^{\sigma}/\Gamma_\sigma$ and $n_m=(\gamma n_m^b+\Gamma_\sigma n_{\mathrm{ba},\sigma})/(\gamma+\Gamma_\sigma)$, the heat drawn from the mechanics, $\dot Q^{\sigma}_{\mathcal M\to\mathcal C}=\omega_m\Gamma_\sigma(n_m-n_{\mathrm{ba},\sigma})$, splits as for the coherent drive,
\begin{equation}
    \dot Q^{\sigma}_{\mathcal M\to\mathcal C}=\dot Q^{\mathrm{sb},\sigma}_{\mathcal M\to\mathcal C}-\dot Q^{\mathrm{th},\sigma}_{\mathcal C\to\mathcal M},\qquad
    \dot Q^{\mathrm{th},\sigma}_{\mathcal C\to\mathcal M}=\omega_m\gamma_{\mathrm{eq}}\big[n_c^b(\omega_m)-n_m\big],\qquad
    \dot Q^{\mathrm{sb},\sigma}_{\mathcal M\to\mathcal C}=\omega_m\big(J_-^{\sigma}-J_+^{\sigma}\big),
    \label{Eq:filt_heat_split}
\end{equation}
where the $\gamma_{\mathrm{eq}}$ terms give the conduction, and the terms linear in $\Delta n$ the net anti-Stokes and Stokes photon currents
\begin{equation}
    J_-^{\sigma}=\int_D\frac{d\Omega}{2\pi}\,K(\Omega)\,\Delta n(\Omega)\big[n_m-n_{\mathrm{bg}}(\Omega+\omega_m)\big],\qquad
    J_+^{\sigma}=\int_D\frac{d\Omega}{2\pi}\,K(\Omega-\omega_m)\,\Delta n(\Omega)\big[n_m+n_{\mathrm{bg}}(\Omega-\omega_m)+1\big].
    \label{Eq:filt_Jpm}
\end{equation}

\paragraph{Constant excess occupation}
For an excess nearly constant in $D$, $\sigma|\partial_\Omega\Delta n|\ll|\Delta n|$, we take $\Delta n=n_d(-\omega_m)-n_{\mathrm{bg}}(-\omega_m)$, at $\omega_d$. With condition \cond{H}, $n_{\mathrm{bg}}(\Omega\pm\omega_m)\simeq n_c^b$, and Eq.~\eqref{Eq:filt_rates} contains the anti-Stokes and Stokes overlaps
\begin{equation}
    I_{\mathrm{AS}}=\int_D\frac{d\Omega}{2\pi}\,K(\Omega),\qquad
    I_{\mathrm S}=\int_D\frac{d\Omega}{2\pi}\,K(\Omega-\omega_m),
    \label{Eq:filt_overlaps}
\end{equation}
so that
\begin{align}
    &\Gamma_\sigma=\gamma_{\mathrm{eq}}+\Delta n\,(I_{\mathrm{AS}}-I_{\mathrm S}),\qquad
    n_{\mathrm{ba},\sigma}=\frac{\gamma_{\mathrm{eq}}\,n_c^b(\omega_m)+\Delta n\big[n_c^bI_{\mathrm{AS}}+(n_c^b+1)I_{\mathrm S}\big]}{\Gamma_\sigma},\nonumber\\
    &J_-^{\sigma}=\Delta n\,I_{\mathrm{AS}}(n_m-n_c^b),\qquad
    J_+^{\sigma}=\Delta n\,I_{\mathrm S}(n_m+n_c^b+1).
    \label{Eq:filt_Gamma_nbar}
\end{align}

\paragraph{Scattering integrals}
Since $K(\Omega)=g_0^2\kappa^2\mathcal L(\Omega,\omega_m)$, the overlaps follow from the primitive
\begin{equation}
    \mathcal F(z)=\frac{1}{\omega_m^2+\kappa^2}\bigg\{\frac{2}{\kappa}\Big[\arctan\frac{2z}{\kappa}+\arctan\frac{2(z+\omega_m)}{\kappa}\Big]+\frac{1}{\omega_m}\ln\frac{(z+\omega_m)^2+\kappa^2/4}{z^2+\kappa^2/4}\bigg\},\qquad
    \mathcal F'(z)=\mathcal L(z,\omega_m).
    \label{Eq:filt_primitive}
\end{equation}
With $z_\pm=-\omega_m\pm\sigma/2$, $I_{\mathrm{AS}}=(g_0^2\kappa^2/2\pi)[\mathcal F(z_+)-\mathcal F(z_-)]$ and $I_{\mathrm S}=(g_0^2\kappa^2/2\pi)[\mathcal F(z_+-\omega_m)-\mathcal F(z_--\omega_m)]$, exactly, for any $\kappa/\omega_m$ and $\sigma<\omega_m$.

\paragraph{Resolved sideband limit}
For $\kappa,\sigma\ll\omega_m$, on $D$, $|\chi_c(\Omega)|^2\simeq\omega_m^{-2}$, $|\chi_c(\Omega-\omega_m)|^2\simeq(4\omega_m^2)^{-1}$ and $\int_Dd\Omega\,|\chi_c(\Omega+\omega_m)|^2=(4/\kappa)\arctan(\sigma/\kappa)$, so that
\begin{equation}
    I_{\mathrm{AS}}\simeq\frac{2g_0^2\kappa}{\pi\omega_m^2}\arctan\frac{\sigma}{\kappa},\qquad
    I_{\mathrm S}\simeq\frac{g_0^2\kappa^2\sigma}{8\pi\omega_m^4}.
    \label{Eq:filt_overlaps_resolved}
\end{equation}
With the incident excess flux $F_0=\sigma\Delta n/2\pi$, $\Gamma_\sigma\simeq\gamma_{\mathrm{eq}}+(4g_0^2F_0/\omega_m^2)(\kappa/\sigma)\arctan(\sigma/\kappa)$, the noise-induced damping of Ref.~\cite{wang2024ground}, which decreases with $\sigma$ at fixed $F_0$. For $n_c^b\to0$, Eq.~\eqref{Eq:filt_Gamma_nbar} gives
\begin{equation}
    n^{(0)}_{\mathrm{ba},\sigma}=\frac{I_{\mathrm S}}{I_{\mathrm{AS}}-I_{\mathrm S}}\simeq\frac{\kappa\sigma}{16\omega_m^2\arctan(\sigma/\kappa)},
    \label{Eq:filt_nbar}
\end{equation}
which tends to the coherent value $(\kappa/4\omega_m)^2$ for $\sigma\ll\kappa$.

\paragraph{Validity of the approximations}
The resolved forms require a constant excess, $\sigma\beta_d(n_d+1)\ll1$ for $n_{\mathrm{bg}}\ll n_d$, a flat background across $D\pm\omega_m$, condition \cond{H} with $\sigma\beta_c(n_c^b+1)\ll1$, and $\kappa,\sigma\ll\omega_m$. The first two apply only to the excess terms, since a flat background would give $\gamma_{\mathrm{eq}}=0$. Against a quadrature of Eq.~\eqref{Eq:filt_rates} with full Bose occupations ($\kappa/\omega_m=0.05$--$0.2$, $\sigma\leq0.1\,\omega_m$), the constant-excess rates with the exact overlaps give $\Gamma_\sigma$ and $n_{\mathrm{ba},\sigma}$ within $10^{-4}$, and the resolved forms within $1\%$. The stationary current does not suffer from the cancellation at $n_m=n_{\mathrm{ba},\sigma}$, since $n_m-n_{\mathrm{ba},\sigma}=(n_m^b-n_{\mathrm{ba},\sigma})/(1+C_\sigma)$, $C_\sigma=\Gamma_\sigma/\gamma$.

\paragraph{Reference and excess components of the balance spectrum}
We split the input as in Eq.~\eqref{Eq:converting_split}, into $S_{\mathrm{in}}^{\mathrm{KMS}}=n_{\mathrm{bg}}$ and $\Delta S_{\mathrm{in}}=h$, with the mechanics at its stationary $n_m$. By Eq.~\eqref{Eq:th_spectral_current} and $h(\Omega)h(\Omega+\omega_m)=0$,
\begin{align}
    &\delta S^{\mathrm{KMS}}=\delta S[n_{\mathrm{bg}}],\qquad
    \delta S^\Delta=\delta S[n_{\mathrm{bg}}+h]-\delta S[n_{\mathrm{bg}}],\qquad
    \delta S^{\mathrm{KMS},\Delta}(\omega)=\phi_\sigma^{\mathrm{KMS},\Delta}(\omega-\omega_m)-\phi_\sigma^{\mathrm{KMS},\Delta}(\omega),\nonumber\\
    &\phi_\sigma^{\mathrm{KMS}}=\phi[n_{\mathrm{bg}}],\qquad
    \phi_\sigma^\Delta(\Omega)=K(\Omega)\,\Delta n(\Omega)\big[n_m-n_{\mathrm{bg}}(\Omega+\omega_m)\big]-K(\Omega)\,\Delta n(\Omega+\omega_m)\big[n_m+n_{\mathrm{bg}}(\Omega)+1\big],
    \label{Eq:filt_components}
\end{align}
where the first term of $\phi_\sigma^\Delta$ is nonzero for $\Omega\in D$ (anti-Stokes), and the second for $\Omega+\omega_m\in D$ (Stokes). The excess balance spectrum is therefore confined to $D\cup\bar D$,
\begin{equation}
    \delta S^\Delta(\omega)=
    \begin{cases}
        -\Delta n(\omega)\Big\{K(\omega)\big[n_m-n_{\mathrm{bg}}(\omega+\omega_m)\big]+K(\omega-\omega_m)\big[n_m+n_{\mathrm{bg}}(\omega-\omega_m)+1\big]\Big\}, & \omega\in D,\\[1mm]
        K(\omega-\omega_m)\,\Delta n(\omega-\omega_m)\big[n_m-n_{\mathrm{bg}}(\omega)\big], & \omega\in D+\omega_m,\\[1mm]
        K(\omega)\,\Delta n(\omega+\omega_m)\big[n_m+n_{\mathrm{bg}}(\omega)+1\big], & \omega\in D-\omega_m,
    \end{cases}
    \label{Eq:filt_dSDelta}
\end{equation}
i.e., the depletion of the window and the photons added near the cavity resonance and in the Stokes band, while $\delta S^{\mathrm{KMS}}$ extends over the whole band. The bands outside $D$ arise because, with narrow mechanical lines, each scattering event shifts a photon by exactly $\pm\omega_m$, the energy taken from or given to the mechanics. An excess photon removed from $D$ thus reappears in $D+\omega_m$ (anti-Stokes) or $D-\omega_m$ (Stokes). Since $h(\Omega)h(\Omega\pm\omega_m)=0$, $\delta S^\Delta$ is linear in $h$. Each of its terms contains $h$ at either the incident or the scattered frequency, so that it vanishes outside $D\cup\bar D$. In $D+\omega_m$, e.g., excess photons arrive from $D$ at the rate $K\,n_m\,h\,[n_{\mathrm{bg}}(\omega)+1]$, while the reverse process, stimulated by the excess in $D$, removes $K\,(n_m+1)\,n_{\mathrm{bg}}(\omega)\,h$, with the net $K\,h\,[n_m-n_{\mathrm{bg}}(\omega)]$ of the second line of Eq.~\eqref{Eq:filt_dSDelta}, and the Stokes band follows in the same way.

\paragraph{Reservoir currents}
The band $D$ supplies the energy removed from the field in $D$, and $\mathrm B_c$ receives the energy added in $B$,
\begin{equation}
    P_D=-\int_D\frac{d\omega}{2\pi}(\omega_c+\omega)\,\delta S(\omega)=P_D^{\Delta,\sigma}+P_{\mathrm{ref},D},\qquad
    P_{\mathrm{ref},D}=-\int_D\frac{d\omega}{2\pi}(\omega_c+\omega)\,\delta S^{\mathrm{KMS}}(\omega),
    \label{Eq:filt_source_heat}
\end{equation}
\begin{equation}
    \dot Q^{\sigma}_{\mathcal C\to\mathrm B_c}=\int_B\frac{d\omega}{2\pi}(\omega_c+\omega)\,\delta S(\omega)
    =\dot Q^{\mathrm{sb},\sigma}_{\mathcal C\to\mathrm B_c}-\dot Q^{\mathrm{th},\sigma}_{\mathrm B_c\to\mathcal C}+P_{\mathrm{ref},D},
    \label{Eq:filt_Bc_heat}
\end{equation}
where $P_D^{\Delta,\sigma}=-\int_D\frac{d\omega}{2\pi}(\omega_c+\omega)\,\delta S^\Delta(\omega)$ is the depletion of the excess, and $P_{\mathrm{ref},D}$ belongs to $D$, since the incident modes in $D$ are thermal at $T_d$ as a whole. In Eq.~\eqref{Eq:filt_Bc_heat}, $P_{\mathrm{ref},D}$ removes the part of the reference current that falls in $D$, and
\begin{align}
    \dot Q^{\mathrm{sb},\sigma}_{\mathcal C\to\mathrm B_c}&=\int_{\bar D}\frac{d\omega}{2\pi}(\omega_c+\omega)\,\delta S^\Delta(\omega)\simeq(\omega_d+\omega_m)J_-^{\sigma}+(\omega_d-\omega_m)J_+^{\sigma},\nonumber\\
    \dot Q^{\mathrm{th},\sigma}_{\mathrm B_c\to\mathcal C}&=-\int\frac{d\omega}{2\pi}(\omega_c+\omega)\,\delta S^{\mathrm{KMS}}(\omega)=\omega_m\gamma_{\mathrm{eq}}\big[n_c^b(\omega_m)-n_m\big]=\dot Q^{\mathrm{th},\sigma}_{\mathcal C\to\mathcal M},
    \label{Eq:filt_currents}
\end{align}
by Eqs.~\eqref{Eq:filt_dSDelta}, \eqref{Eq:filt_Jpm} and~\eqref{Eq:th_conduction}, with the photon energies of $\bar D$ replaced by the band centres. In $B$, $\delta S^\Delta$ contains only excess photons scattered from $D$ into $\bar D$, hence the label sb. From Eq.~\eqref{Eq:filt_dSDelta}, and then for constant occupations and $\kappa,\sigma\ll\omega_m$,
\begin{equation}
    P_D^{\Delta,\sigma}=\int_D\frac{d\Omega}{2\pi}(\omega_c+\Omega)\,\Delta n(\Omega)\Big\{K(\Omega)\big[n_m-n_{\mathrm{bg}}(\Omega+\omega_m)\big]+K(\Omega-\omega_m)\big[n_m+n_{\mathrm{bg}}(\Omega-\omega_m)+1\big]\Big\},
    \label{Eq:filt_work}
\end{equation}
\begin{equation}
    P_D^{\Delta,\sigma}\simeq\omega_d\Delta n\big[(n_m-n_c^b)I_{\mathrm{AS}}+(n_m+n_c^b+1)I_{\mathrm S}\big]
    \simeq\frac{2\omega_dg_0^2\kappa\Delta n}{\pi\omega_m^2}\Big[(n_m-n_c^b)\arctan\frac{\sigma}{\kappa}+(n_m+n_c^b+1)\frac{\kappa\sigma}{16\omega_m^2}\Big].
    \label{Eq:filt_work_resolved}
\end{equation}

\paragraph{Reference current in the drive window}
In the narrow-line limit, Eq.~\eqref{Eq:Bose_identity} gives the reference current
\begin{equation}
    \phi[n_{\mathrm{bg}}](\Omega)=-K(\Omega)\,n_{\mathrm{bg}}(\Omega)\big[n_{\mathrm{bg}}(\Omega+\omega_m)+1\big]\,\frac{n_c^b(\omega_m)-n_m}{n_c^b(\omega_m)+1},
    \label{Eq:filt_phi_ref}
\end{equation}
a net flow of background photons from $\Omega+\omega_m$ down to $\Omega$ for $n_m<n_c^b(\omega_m)$. In $D$, $K(\Omega)$ dominates, and condition \cond{H} gives
\begin{equation}
    P_{\mathrm{ref},D}\simeq-\omega_d\,n_c^b\big(n_c^b+1\big)\,I_{\mathrm{AS}}\,\frac{n_c^b(\omega_m)-n_m}{n_c^b(\omega_m)+1},
    \label{Eq:filt_Pref}
\end{equation}
i.e., thermal photons near the cavity resonance scattered into $D$ by Stokes processes. A quadrature with full Bose occupations ($\epsilon=0.05$, $\zeta=2$, $\omega_m/\omega_c=2\times10^{-3}$, $\omega_c/k_BT_c=1$--$8$, $n_m=0.05$--$1$) agrees with Eq.~\eqref{Eq:filt_Pref} within $0.5\%$. By Eq.~\eqref{Eq:filt_work_resolved}, $P_D\simeq P_D^{\Delta,\sigma}$ for
\begin{equation}
    n_c^b\big(n_c^b+1\big)\,I_{\mathrm{AS}}\ll\Delta n\,\big|(n_m-n_c^b)\,I_{\mathrm{AS}}+(n_m+n_c^b+1)\,I_{\mathrm S}\big|,
    \label{Eq:filt_Pref_condition}
\end{equation}
i.e., $\Delta n\,(n_m-n_c^b)\gg n_c^b(n_c^b+1)$ for $n_m>n_c^b$ and $I_{\mathrm S}\ll I_{\mathrm{AS}}$. Near $T_d=T_c$, $\Delta n\to0$, and $P_{\mathrm{ref},D}$ must be kept, with the full Bose occupations.

\paragraph{Work and heat of the drive band \label{Sec:HotBand}}
In $D$, $n_{\mathrm{in}}=n_d$, with $k_B\ln[1+1/n_d(\omega)]=(\omega_c+\omega)/T_d$, and $n_{\mathrm{out}}=n_d+\delta S$. Integrated over $D$, Eqs.~\eqref{Eq:io_entropy_exact} and~\eqref{Eq:free_energy_identity}, with $T=T_c$, give the entropy and the free energy supplied by the band,
\begin{align}
    \dot{\mathcal S}^D_{\mathrm B_c\to\mathcal C}&=k_B\int_D\frac{d\omega}{2\pi}\Big\{s_{\mathrm B}\big[n_d(\omega)\big]-s_{\mathrm B}\big[n_{\mathrm{out}}(\omega)\big]\Big\}
    =\frac{P_D}{T_d}+k_B\int_D\frac{d\omega}{2\pi}\,s_{\mathrm{rel}}\big(n_{\mathrm{out}}(\omega)\big\|n_d(\omega)\big),
    \label{Eq:hot_band_entropy}\\
    \dot{\mathcal F}^{\sigma}_{d\to\mathcal C}&=\Big(1-\frac{T_c}{T_d}\Big)P_D-k_BT_c\int_D\frac{d\omega}{2\pi}\,s_{\mathrm{rel}}\big(n_{\mathrm{out}}(\omega)\big\|n_d(\omega)\big),
    \label{Eq:hot_band_free_energy}
\end{align}
for any $n_d$ and $n_{\mathrm{bg}}$. Since $s_{\mathrm{rel}}\simeq\delta S^2/[2n_d(n_d+1)]$ is of second order in the depletion, to first order the band supplies
\begin{equation}
    \dot{\mathcal S}^D_{\mathrm B_c\to\mathcal C}\simeq\frac{P_D}{T_d},\qquad
    \dot W_{\mathrm{av}}\equiv\dot{\mathcal F}^{\sigma}_{d\to\mathcal C}=\Big(1-\frac{T_c}{T_d}\Big)P_D,\qquad
    \dot Q^{D}_{\mathrm B_c\to\mathcal C}\equiv T_c\dot{\mathcal S}^{D}_{\mathrm B_c\to\mathcal C}=\frac{T_c}{T_d}P_D,
    \label{Eq:hot_band_currents}
\end{equation}
which contain $P_{\mathrm{ref},D}$, negligible only under Eq.~\eqref{Eq:filt_Pref_condition}.

\paragraph{Cavity balance}
The exact energy weights in Eqs.~\eqref{Eq:filt_work} and~\eqref{Eq:filt_currents} differ by $\pm\omega_m$ between $D$ and $\bar D$, so that, without approximation and with $\dot Q^{\sigma}_{\mathcal M\to\mathcal C}=\omega_m\int\frac{d\Omega}{2\pi}\phi_\sigma(\Omega)$,
\begin{equation}
    \dot Q^{\mathrm{sb},\sigma}_{\mathcal C\to\mathrm B_c}-P_D^{\Delta,\sigma}=\omega_m\big(J_-^{\sigma}-J_+^{\sigma}\big)=\dot Q^{\mathrm{sb},\sigma}_{\mathcal M\to\mathcal C},\qquad
    P_D+\dot Q^{\sigma}_{\mathcal M\to\mathcal C}-\dot Q^{\sigma}_{\mathcal C\to\mathrm B_c}=0,
    \label{Eq:filt_balance}
\end{equation}
where $P_{\mathrm{ref},D}$ cancels, and the band-centre replacement must be made consistently in both currents. With $P_D=\dot W_{\mathrm{av}}+\dot Q^{D}_{\mathrm B_c\to\mathcal C}$, the work reservoir $d$ supplies the available work, and the heat carried by $D$ leaves the cavity, with the heat drawn from the mechanics, as $\dot Q^{\sigma}_{\mathcal C\to\mathrm B_c}$. Read with the band temperature $T_d$, the same currents describe an absorption refrigerator between $T_m$, $T_c$ and $T_d$~\cite{kosloff2013quantum}.

\paragraph{Narrowband limit and coherent drive}
For $\gamma_{\mathrm{eff}}\ll\sigma\ll\kappa,\omega_m$, $\arctan(\sigma/\kappa)\simeq\sigma/\kappa$, and the excess adds the intracavity population $n_{c,\mathrm{drive}}=\kappa\int_D\frac{d\Omega}{2\pi}|\chi_c(\Omega)|^2\Delta n(\Omega)\simeq\kappa F_0/\omega_m^2$. Eq.~\eqref{Eq:filt_overlaps_resolved} then gives
\begin{equation}
    \Delta n\,I_{\mathrm{AS}}\simeq\frac{4g_0^2n_{c,\mathrm{drive}}}{\kappa},\qquad
    \Delta n\,I_{\mathrm S}\simeq\frac{g_0^2n_{c,\mathrm{drive}}\kappa}{4\omega_m^2},
    \label{Eq:filt_narrowband}
\end{equation}
i.e., $A_-$ and $A_+$ of Eq.~\eqref{Eq:coh_residual_rates} in the resolved limit, with $|G|^2=g_0^2n_{c,\mathrm{drive}}$: at a fixed intracavity drive population, the rates and $J_\pm^{\sigma}$ coincide with those of the coherent drive. The condition $\gamma_{\mathrm{eff}}\ll\sigma$ keeps the excess noise fast on the mechanical time scale. At fixed $n_{c,\mathrm{drive}}$, $\Delta n\propto1/\sigma$, so that $T_d\to\infty$. For $n_d\gg1$, $T_c/T_d\simeq1/(\lambda_cn_d)$, with $\lambda_c=\omega_c/k_BT_c$, and the work fraction $1-T_c/T_d$ of $P_D$ approaches unity already for $n_d\gg1/\lambda_c$.

\section{Cooling power, entropy production and efficiency \label{Sec:CoolingPowerAndEfficiency}}
This section evaluates the cooling power, the entropy production and the coefficient of performance for the coherent ($R=\mathrm{opt}$), filtered ($R=\sigma$) and unfiltered ($R=\mathrm{th}$) drives.

\paragraph{Cooling power \label{Sec:CoolingPower}}
For the coherent and filtered drives we neglect the thermal-background conduction, Eq.~\eqref{Eq:coh_conduction_condition}, so that $\Gamma_R$ and $n_{\mathrm{ba},R}$ are the sideband parts of Eqs.~\eqref{Eq:coh_Gopt_nopt} and~\eqref{Eq:filt_Gamma_nbar}, the latter at $\gamma_{\mathrm{eq}}=0$. For the unfiltered drive, $\Gamma_{\mathrm{th}}=\gamma_{\mathrm{eq}}$ and $n_{\mathrm{ba},\mathrm{th}}=n_c^b(\omega_m)$. With Eq.~\eqref{Eq:intrinsic_bath},
\begin{equation}
    \dot Q_{\mathcal M\to\mathcal C}=\dot Q_{\mathrm B_m\to\mathcal M}=\omega_m\gamma\big(n_m^b-n_m\big)
    =\frac{C_R}{1+C_R}\,P_0\Big(1-\frac{n_{\mathrm{ba},R}}{n_m^b}\Big),\qquad
    n_m\equiv n_{m,R}=\frac{n_m^b+C_Rn_{\mathrm{ba},R}}{1+C_R},
    \label{Eq:cool_power}
\end{equation}
with $C_R=\Gamma_R/\gamma$ and $P_0=\omega_m\gamma n_m^b$. For $\Gamma_R>0$, the mechanics is cooled if and only if $n_{\mathrm{ba},R}<n_m^b$. For $n_m^b\gg1$ and $n_c^b\to0$, the current grows as $C_RP_0$ for $C_R\ll1$, approaches $P_0$ with $n_m\simeq n_m^b/C_R$ for $1\ll C_R\ll C_R^*$, and saturates with $n_m\to n_{\mathrm{ba},R}$ for $C_R\gg C_R^*=n_m^b/(2n^{(0)}_{\mathrm{ba},R})$, with $n^{(0)}_{\mathrm{ba},R}$ of Eq.~\eqref{Eq:cool_n0}. For the coherent and filtered drives, $P_{\mathrm{cool},R}\equiv\dot Q_{\mathcal M\to\mathcal C}$ is the cooling power of the cavity refrigerator. For the unfiltered drive, the same current is passive conduction, from $\mathrm B_m$ to $\mathrm B_c$ for $T_c<T_b$.

\paragraph{Entropy production \label{Sec:CoolingEntropy}}
With the mechanics in a Gibbs state at $T_m$, Eq.~\eqref{Eq:band_second_law} for the cavity, with the band $B$ at $T_c$, the mechanics at $T_m$ and, for the filtered drive, the band $D$ at $T_d$, gives
\begin{equation}
    \dot\Sigma_{\mathcal C,R}=\frac{\dot Q_{\mathcal C\to\mathrm B_c}}{T_c}-\frac{\dot Q_{\mathcal M\to\mathcal C}}{T_m}-\delta_{R\sigma}\frac{P_D}{T_d}\geq0,
    \label{Eq:cool_entropy}
\end{equation}
since the coherent band carries no entropy. With the stationary balance $\dot Q_{\mathcal C\to\mathrm B_c}=P_{D,R}+\dot Q_{\mathcal M\to\mathcal C}$, Eqs.~\eqref{Eq:coh_balance} and~\eqref{Eq:filt_balance}, where $P_{D,\mathrm{opt}}=\dot W_{d\to\mathcal C}$, $P_{D,\sigma}=P_D$ and $P_{D,\mathrm{th}}=0$,
\begin{equation}
    \dot\Sigma_{\mathcal C,R}=\frac{\dot{\mathcal F}_R}{T_c}-\dot Q_{\mathcal M\to\mathcal C}\Big(\frac{1}{T_m}-\frac{1}{T_c}\Big)\geq0,\qquad
    \dot{\mathcal F}_{\mathrm{opt}}=\dot W_{d\to\mathcal C},\quad
    \dot{\mathcal F}_\sigma=\Big(1-\frac{T_c}{T_d}\Big)P_D,\quad
    \dot{\mathcal F}_{\mathrm{th}}=0,
    \label{Eq:cool_entropy_general}
\end{equation}
where $\dot{\mathcal F}_R$ is the free-energy current supplied to the cavity relative to $T_c$, and $T_c\dot\Sigma_{\mathcal C,R}$ the work dissipated in it. The total production is $\dot\Sigma_R=\dot\Sigma_{\mathcal C,R}+\dot\Sigma_{\mathcal M}$, with $\dot\Sigma_{\mathcal M}=\dot Q_{\mathrm B_m\to\mathcal M}(1/T_m-1/T_b)\geq0$, and $\dot\Sigma=\dot Q_{\mathcal M\to\mathcal C}(1/T_c-1/T_b)$ for the unfiltered drive.

For the coherent drive, the sideband and conduction currents resolve Eq.~\eqref{Eq:cool_entropy} by channel,
\begin{equation}
    \dot\Sigma_{\mathcal C,\mathrm{opt}}=J_-\Big(\frac{\omega_c}{T_c}-\frac{\omega_m}{T_m}\Big)+J_+\Big(\frac{\omega_d-\omega_m}{T_c}+\frac{\omega_m}{T_m}\Big)+\dot Q^{\mathrm{th}}_{\mathcal C\to\mathcal M}\Big(\frac{1}{T_m}-\frac{1}{T_c}\Big),
    \label{Eq:cool_entropy_channels}
\end{equation}
where each term is nonnegative. With the entropy per quantum $\lambda_i=\omega_i/k_BT_i$, i.e., $\lambda_m=\ln(1+1/n_m)$ and $\lambda_c=\ln(1+1/n_c^b)$, $J_-\propto n_m-n_c^b$ has the sign of $k_B(\lambda_c-\lambda_m)$, $J_+>0$, and $\dot Q^{\mathrm{th}}_{\mathcal C\to\mathcal M}$ has the sign of $T_c-T_m$. For the filtered drive, with $\mathcal T_{\mathrm{in}}(\Omega)=T_d$ in $D$ and $T_c$ elsewhere, the net photon current $\phi(\Omega)$ from $\Omega$ to $\Omega+\omega_m$ has the sign of the affinity
\begin{equation}
    a(\Omega)=\frac{\omega_c+\Omega+\omega_m}{\mathcal T_{\mathrm{in}}(\Omega+\omega_m)}-\frac{\omega_c+\Omega}{\mathcal T_{\mathrm{in}}(\Omega)}-\frac{\omega_m}{T_m},
    \label{Eq:cool_affinity}
\end{equation}
so that $\dot\Sigma_{\mathcal C}=\int\frac{d\Omega}{2\pi}\,\phi\,a\geq0$, which is Eq.~\eqref{Eq:cool_entropy} with the currents of Eqs.~\eqref{Eq:filt_source_heat} and~\eqref{Eq:filt_Bc_heat}.

\paragraph{Von Neumann entropy production}
By Eq.~\eqref{Eq:io_entropy_exact}, a field bath $i$ whose outgoing bins are thermal at their occupations receives the von Neumann entropy current $\dot{\mathcal S}_i=\dot E_i/T_i-k_B\dot{\mathcal S}_i^{\mathrm{rel}}$, with $\dot{\mathcal S}_i^{\mathrm{rel}}=\int\frac{d\omega}{2\pi}\,s_{\mathrm{rel}}(n_{\mathrm{out},i}\|n_{\mathrm{in},i})$ and the received energy $\dot E_{\mathrm{opt}}=\dot Q_{\mathcal C\to\mathrm B_c}$, $\dot E_{\mathrm B_m}=-\dot Q_{\mathcal M\to\mathcal C}$. For the linearized coherent drive, the output is Gaussian, with phase-sensitive correlations only between the bins at $\omega_d\pm\omega$. Since the scattering is unitary and the cavity and the mechanics are stationary, subadditivity gives $\dot\Sigma^{\mathrm{vN}}=\sum_i\dot{\mathcal S}_i\geq0$, the rate at which correlations between the outgoing bins are created, and
\begin{equation}
    \dot\Sigma^{\mathrm{vN}}=\dot\Sigma-k_B\big(\dot{\mathcal S}_{\mathrm{opt}}^{\mathrm{rel}}+\dot{\mathcal S}_{\mathrm B_m}^{\mathrm{rel}}\big),
    \label{Eq:vN_coherent}
\end{equation}
with $\dot\Sigma=\dot\Sigma_{\mathcal C}+\dot\Sigma_{\mathcal M}$. The relative-entropy terms, produced when the baths bring the outgoing fields back to their Gibbs states, are of second order in the change of the fields, so that the von Neumann balance reduces to Eq.~\eqref{Eq:cool_entropy}.

For the unfiltered drive, the output change is of the conduction type, proportional to $n_{\mathrm{bg}}$, and $n_m^b-n_m\ll n_m^b$ for $\gamma_{\mathrm{eq}}\ll\gamma$, so that both relative-entropy terms are of second order and $\dot\Sigma^{\mathrm{vN}}=\dot\Sigma=\dot Q_{\mathcal M\to\mathcal C}(1/T_c-1/T_b)$ to leading order. For the filtered drive, Eq.~\eqref{Eq:hot_band_entropy} and its counterpart in $B$, bin by bin, give
\begin{equation}
    \dot{\mathcal S}_{\mathrm{opt}}=\frac{\dot Q^{\sigma}_{\mathcal C\to\mathrm B_c}}{T_c}-\frac{P_D}{T_d}-k_B\dot{\mathcal S}^{\mathrm{rel}}_{\mathrm{opt}},\qquad
    \dot\Sigma^{\mathrm{vN}}=\dot\Sigma_{\mathcal C}+\dot\Sigma_{\mathcal M}-k_B\big(\dot{\mathcal S}^{\mathrm{rel}}_{\mathrm{opt}}+\dot{\mathcal S}^{\mathrm{rel}}_{\mathrm B_m}\big),
    \label{Eq:vN_filtered}
\end{equation}
with $\dot\Sigma_{\mathcal C}$ of Eq.~\eqref{Eq:cool_entropy}, where $\dot{\mathcal S}^{\mathrm{rel}}_{\mathrm{opt}}$ requires the narrow-line output across the window and is not evaluated here.

\paragraph{Second-law bounds \label{Sec:CoolingBounds}}
For $T_m<T_c$, $\dot\Sigma_{\mathcal C}\geq0$ in Eq.~\eqref{Eq:cool_entropy_general} bounds the coherent drive by the Carnot COP between the mechanics and $\mathrm B_c$~\cite{callen_thermodynamics_2006},
\begin{equation}
    \eta_{W,\mathrm{opt}}\equiv\eta_{P,\mathrm{opt}}=\frac{P_{\mathrm{cool},\mathrm{opt}}}{\dot W_{d\to\mathcal C}}\leq\eta_{C,\mathrm{opt}}\equiv\eta_C,\qquad\eta_C=\frac{T_m}{T_c-T_m},
    \label{Eq:cool_carnot}
\end{equation}
and the filtered drive by the COP of an absorption refrigerator driven by heat at $T_d$~\cite{kosloff2013quantum},
\begin{equation}
    \eta_{P,\sigma}=\frac{P_{\mathrm{cool},\sigma}}{P_D}\leq\eta_{C,\sigma}=\Big(1-\frac{T_c}{T_d}\Big)\eta_C,\qquad
    \eta_{W,\sigma}=\frac{P_{\mathrm{cool},\sigma}}{\dot W_{\mathrm{av}}}=\frac{\eta_{P,\sigma}}{1-T_c/T_d}\leq\eta_C,
    \label{Eq:cool_absorption}
\end{equation}
with equality only for $\dot\Sigma_{\mathcal C}=0$. Without a drive, $\dot{\mathcal F}_{\mathrm{th}}=0$, and cooling below $T_c$ is forbidden. At equal cooling power and $P_D=\dot W_{d\to\mathcal C}$, Eq.~\eqref{Eq:cool_entropy} gives
\begin{equation}
    \dot\Sigma_{\mathcal C,\sigma}=\dot\Sigma_{\mathcal C,\mathrm{opt}}-\frac{P_D}{T_d},
    \label{Eq:cool_comparison}
\end{equation}
so that, at equal $\eta_{P,R}$, the filtered refrigerator is closer to its own bound. The first of Eqs.~\eqref{Eq:cool_absorption} requires $T_d\geq T_c/(1-\eta_{P,\sigma}/\eta_C)$, and the two bounds coincide for $n_d\gg1/\lambda_c$, where $T_c/T_d\simeq1/(\lambda_cn_d)$. The ratio of the COP to its Carnot bound factorizes as
\begin{equation}
    \frac{\eta_{W,R}}{\eta_C}=\frac{f_{\mathrm S,R}f_{\lambda,R}}{1-\delta_{R\sigma}T_c/T_d},\qquad
    f_{\mathrm S,R}=\frac{\eta_{P,R}}{\bar\eta},\qquad
    f_{\lambda,R}=\frac{\bar\eta}{\eta_C},\qquad
    \bar\eta=\frac{\omega_m}{\omega_d},
    \label{Eq:cool_carnot_ratio}
\end{equation}
where the Stokes factor $f_{\mathrm S,R}\leq1$ by Eq.~\eqref{Eq:cool_COP}. Since $\omega_c=\omega_d+\omega_m$, $f_{\lambda,R}=(\omega_m/\omega_d)(T_c/T_m-1)$ depends on the drive only through $T_m$, hence through $n_m$, and equals $1$ exactly at $\lambda_m=\lambda_c$. For $\omega_m\ll\omega_d$ and $T_m\ll T_c$, the entropy factor $f_{\lambda,R}\simeq\lambda_m/\lambda_c$ is the entropy removed from the mechanics per anti-Stokes event over that delivered to $\mathrm B_c$. It reaches $1$ at $n_m=n_c^b$, at a finite cooling power only for $\epsilon\to0$ and $C_R\to\infty$, where the anti-Stokes channel becomes reversible and $\dot\Sigma$ reduces to $\dot\Sigma_{\mathcal M}$.

\paragraph{Coefficient of performance}
The cooling coefficient $\eta_{P,R}=P_{\mathrm{cool},R}/P_{D,R}$ follows from the drive powers, Eqs.~\eqref{Eq:coh_work} and~\eqref{Eq:filt_source_heat}, and the mechanical currents, Eqs.~\eqref{Eq:coh_mechanical_currents} and~\eqref{Eq:filt_heat_split},
\begin{equation}
    P_{D,R}=\omega_d\big(J_{-,R}+J_{+,R}\big)+\delta_{R\sigma}P_{\mathrm{ref},D},\qquad
    P_{\mathrm{cool},R}=\omega_m\big(J_{-,R}-J_{+,R}\big)-\dot Q^{\mathrm{th}}_{\mathcal C\to\mathcal M},
    \label{Eq:cool_COP_def}
\end{equation}
with $J_{\pm,\mathrm{opt}}\equiv J_\pm$, $J_{\pm,\sigma}\equiv J_\pm^{\sigma}$ and the photon energies of the filtered drive at their band centres. With condition \cond{H} and constant occupations, Eqs.~\eqref{Eq:coh_Jpm} and~\eqref{Eq:filt_Gamma_nbar} give $J_{-,R}=A_{-,R}(n_m-n_c^b)$ and $J_{+,R}=A_{+,R}(n_m+n_c^b+1)$, with $A_{\pm,\mathrm{opt}}=A_\pm$, $A_{-,\sigma}=\Delta n\,I_{\mathrm{AS}}$ and $A_{+,\sigma}=\Delta n\,I_{\mathrm S}$. The sideband-limited occupation
\begin{equation}
    n^{(0)}_{\mathrm{ba},R}=\frac{A_{+,R}}{A_{-,R}-A_{+,R}}
    \label{Eq:cool_n0}
\end{equation}
is $\epsilon^2$, with $\epsilon=\kappa/(4\omega_m)$, for the coherent drive, and Eq.~\eqref{Eq:filt_nbar} for the filtered drive. Neglecting the conduction and $P_{\mathrm{ref},D}$, $n_{\mathrm{ba},R}=n_c^b+(2n_c^b+1)n^{(0)}_{\mathrm{ba},R}$ and
\begin{equation}
    \eta_{P,R}=\bar\eta\,\frac{n_m-n_{\mathrm{ba},R}}{n_m-n_{\mathrm{ba},R}+2n^{(0)}_{\mathrm{ba},R}\big(n_m+n_c^b+1\big)},
    \label{Eq:cool_COP}
\end{equation}
where the factor 2 arises because a Stokes photon depletes the drive like an anti-Stokes photon, but adds a phonon instead of removing one.

\paragraph{Parameter dependence}
Neglecting the conduction, we use $\epsilon$, $C_R$ and, for the filtered drive, $\zeta=\sigma/\kappa<1/(4\epsilon)$. With $w=(\Omega+\omega_m)/\kappa$, the overlaps of Eq.~\eqref{Eq:filt_overlaps} read
\begin{equation}
    \begin{gathered}
    I_{\mathrm{AS}}=\frac{32g_0^2\epsilon^2}{\pi\kappa}\,f_{\mathrm{AS}},\qquad
    f_{\mathrm{AS}}=\frac{1}{4}\int_{-\zeta/2}^{\zeta/2}\frac{dw}{\big(w^2+1/4\big)\big[(1-4\epsilon w)^2+4\epsilon^2\big]},\\
    I_{\mathrm S}=\frac{32g_0^2\epsilon^4}{\pi\kappa}\,f_{\mathrm S},\qquad
    f_{\mathrm S}=\int_{-\zeta/2}^{\zeta/2}\frac{dw}{\big[(1-4\epsilon w)^2+4\epsilon^2\big]\big[(1-2\epsilon w)^2+\epsilon^2\big]},
    \end{gathered}
    \label{Eq:cool_sideband_integrals}
\end{equation}
with $f_{\mathrm{AS}}\to\arctan\zeta$ and $f_{\mathrm S}\to\zeta$ for $\epsilon\to0$. For $\sigma\to0$ at a fixed excess flux $F_0=\sigma\Delta n/(2\pi)$, $\Delta n\,I_{\mathrm{AS}}$ and $\Delta n\,I_{\mathrm S}$ become the coherent $A_\pm$ with $|\alpha_{\mathrm{in}}|^2=F_0$, for any $\epsilon$. Hence
\begin{equation}
    n^{(0)}_{\mathrm{ba},\mathrm{opt}}=\epsilon^2,\qquad
    n^{(0)}_{\mathrm{ba},\sigma}=\frac{\epsilon^2f_{\mathrm S}}{f_{\mathrm{AS}}-\epsilon^2f_{\mathrm S}}\simeq\epsilon^2\,\frac{\zeta}{\arctan\zeta},\qquad
    C_{\mathrm{opt}}=\frac{4|G|^2}{\kappa\gamma(1+\epsilon^2)},\qquad
    C_\sigma=\frac{32g_0^2\epsilon^2\Delta n}{\pi\kappa\gamma}\big(f_{\mathrm{AS}}-\epsilon^2f_{\mathrm S}\big),
    \label{Eq:cool_n0_eps}
\end{equation}
with $n^{(0)}_{\mathrm{ba},\sigma}$ up to corrections of order $(\sigma/\omega_m)^2$.
At fixed $C_R$, the bandwidth enters only through $n^{(0)}_{\mathrm{ba},\sigma}\simeq\epsilon_{\mathrm{eff}}^2$, with
\begin{equation}
    \epsilon_{\mathrm{eff}}(\sigma)=\epsilon\sqrt{\frac{\zeta}{\arctan\zeta}}=\frac{\kappa}{4\omega_m}\sqrt{\frac{\sigma/\kappa}{\arctan(\sigma/\kappa)}}\geq\epsilon,
    \label{Eq:cool_eps_eff}
\end{equation}
so that the filtered drive acts as a coherent drive with a larger sideband parameter, which lowers the COP and $C_R^*$.

At fixed $\Delta n$, $C_\sigma\propto\arctan\zeta$ saturates for $\zeta\gg1$, while $n^{(0)}_{\mathrm{ba},\sigma}$ keeps growing. For $n_c^b=0$ and $\epsilon\ll1$, with $C_1=32g_0^2\epsilon^2\Delta n/(\pi\kappa\gamma)$ and $C^*=n_m^b/(2\epsilon^2)$,
\begin{equation}
    n_m\simeq\frac{n_m^b+C_1\epsilon^2\zeta}{1+C_1\arctan\zeta}\quad\text{is lowest at}\quad(1+\zeta^2)\arctan\zeta-\zeta=\frac{2C^*}{C_1},
    \label{Eq:cool_optimal_zeta}
\end{equation}
i.e., at $\zeta=1$ for $C_1\simeq3.5\,C^*$, where $n_m\simeq2\epsilon^2$, as observed in Ref.~\cite{wang2024ground}.

With $n_m-n_{\mathrm{ba},R}=(n_m^b-n_{\mathrm{ba},R})/(1+C_R)$, Eq.~\eqref{Eq:cool_COP} reads
\begin{equation}
    \eta_{P,R}=\bar\eta\bigg[1+2n^{(0)}_{\mathrm{ba},R}\,\frac{(1+C_R)\big(n_m+n_c^b+1\big)}{n_m^b-n_{\mathrm{ba},R}}\bigg]^{-1}
    \simeq\bar\eta\bigg[1+2n^{(0)}_{\mathrm{ba},R}\Big(1+\frac{C_R}{n_m^b}\Big)\bigg]^{-1},
    \label{Eq:cool_COP_C}
\end{equation}
where the second form holds for $n_c^b,n_{\mathrm{ba},R}\ll1\ll n_m^b$. The COP tends to $\bar\eta$ for $\epsilon\to0$, where each scattered drive photon removes one phonon, is $\bar\eta/2$ at $C_R=C_R^*$, and falls as $\bar\eta\,C_R^*/C_R$ for $C_R\gg C_R^*$, so that the cooling power and the COP are both close to their maxima for $1\ll C_R\ll C_R^*$. Since $n^{(0)}_{\mathrm{ba},\sigma}/n^{(0)}_{\mathrm{ba},\mathrm{opt}}\simeq\zeta/\arctan\zeta\geq1$, the filtered drive has the lower COP at equal $n_m$. The neglected conduction lowers the COP further for $T_c>T_m$.

\paragraph{Experimental operating points \label{Sec:ExpPoints}}
The stars of Fig.~4 of the main text place two operating points of each experiment of Refs.~\cite{teufel2011sideband,wang2024ground,chan2011laser} on the curves of Eqs.~\eqref{Eq:cool_power} and~\eqref{Eq:cool_COP}, with the parameters of Table~\ref{Tab:exp_points}. The cooperativity is taken from an independent calibration, not from $n_m$: $C_{\mathrm{opt}}=n_d/75$ for Ref.~\cite{teufel2011sideband}, with $n_d$ the intracavity drive photons and $\Gamma_{\mathrm{opt}}=\gamma$ at about $75$ photons, $C_\sigma=\gamma_{\mathrm{eff}}/\gamma-1$ from the measured linewidth for Ref.~\cite{wang2024ground}, and $C_{\mathrm{opt}}=4g_0^2n_c/(\kappa\gamma)$, with $n_c$ the intracavity photons, for Ref.~\cite{chan2011laser}. Panel (a) shows the measured $n_m/n_m^b$ and $P_{\mathrm{cool},R}/P_0=1-n_m/n_m^b$. Panel (b) shows $\eta_{P,R}/\bar\eta$ from Eq.~\eqref{Eq:cool_COP} at the measured $n_m$, with $n_c^b\simeq0$ and $n^{(0)}_{\mathrm{ba},R}$ of Eq.~\eqref{Eq:cool_n0_eps}, i.e., $\epsilon^2$ for the coherent drives and Eq.~\eqref{Eq:filt_nbar} for the filtered one. For Ref.~\cite{wang2024ground}, it equals $\eta_{W,\sigma}/\bar\eta$ only in the hot-source limit $T_d\gg T_c$. Since $n^{(0)}_{\mathrm{ba},R}\leq1.2\times10^{-3}$ and $n_m\geq2.8$, the Stokes term of Eq.~\eqref{Eq:cool_COP} is at most $3.1\times10^{-3}$.
\begin{table}[htb]
\caption{Parameters of the experimental points of Fig.~4 of the main text. Frequencies are given as $\omega/2\pi$. The values of $n_m$ are printed in Fig.~3 of Ref.~\cite{teufel2011sideband} and digitized from Fig.~2 of Ref.~\cite{wang2024ground} and Fig.~4(b) of Ref.~\cite{chan2011laser}. For Ref.~\cite{wang2024ground}, $\gamma/2\pi=256$~Hz and $n_m^b$ are the limit of vanishing noise photon number of the theory curves of that reference, and include the damping by the probe cavity. For Ref.~\cite{chan2011laser}, $n_m^b=n_m(1+C_{\mathrm{opt}})$ with $n_m=78$ at $C_{\mathrm{opt}}=0.27$.}
\label{Tab:exp_points}
\begin{ruledtabular}
\begin{tabular}{lcccccccc}
Ref. & Drive & $\omega_m$ & $\kappa$ & $\sigma$ & $n_m^b$ & $n^{(0)}_{\mathrm{ba},R}$ & $(C_R,\,n_m)$ & $\eta_{P,R}/\bar\eta$\\
\hline
\cite{teufel2011sideband} & coherent & $10.56$~MHz & $0.2$~MHz & -- & $40$ & $2.2\times10^{-5}$ & $(0.95,\,22)$, $(14.7,\,2.9)$ & $>0.9999$, $>0.9999$\\
\cite{wang2024ground} & filtered & $9.22$~MHz & $1.06$~MHz & $200$~kHz & $12.8$ & $8.4\times10^{-4}$ & $(0.19,\,11.3)$, $(3.97,\,2.77)$ & $0.998$, $0.998$\\
\cite{chan2011laser} & coherent & $3.68$~GHz & $500$~MHz & -- & $98.7$ & $1.2\times10^{-3}$ & $(2.14,\,30.0)$, $(42.9,\,2.8)$ & $0.998$, $0.997$\\
\end{tabular}
\end{ruledtabular}
\end{table}

\bibliographystyle{apsrev4-2}
\bibliography{Draft_19_Aug2026Zotero}